%% file: main.tex
\documentclass[aps, prd, preprintnumbers, twocolumn, superscriptaddress, floatfix, longbibliography, nofootinbib, bibnotes]{revtex4-2}

\pdfoutput=1
\usepackage{amsmath}
\usepackage{amssymb}
\usepackage{graphicx}
\usepackage{booktabs}
\usepackage{multirow}
\usepackage{placeins}

\usepackage[colorlinks=true,breaklinks=true]{hyperref}
\usepackage[dvipsnames]{xcolor}
\definecolor{darkred}{rgb}{0.5,0,0}
\definecolor{darkblue}{rgb}{0,0,0.5}
\definecolor{firebrick}{rgb}{0.75,0.125,0.125}
\definecolor{darkgreen}{rgb}{0,0.5,0}
\hypersetup{urlcolor=darkblue,
	    citecolor=darkgreen,
	    linkcolor=firebrick}

\usepackage{orcidlink}
\usepackage{fontawesome5}
\newcommand{\repourl}{https://github.com/mbustama/nu-new-interactions-cosmic}

\newcommand{\ie}{{\it i.e.}}

\newcommand{\eg}{{\it e.g.}}

\newcommand{\eq}{Eq.}

\newcommand{\fig}{Fig.}

\providecommand{\Ref}{}
\AtBeginDocument{\renewcommand{\Ref}{Ref.}}
\newcommand{\Refs}{Refs.}
\newcommand{\Tab}{Table}

\newcommand{\equ}[1]{\eq~(\ref{equ:#1})}
\newcommand{\figu}[1]{\fig~\ref{fig:#1}}
\newcommand{\tabl}[1]{\Tab~\ref{tab:#1}}

\usepackage{array}
\begin{document}

\preprint{IOP/BBSR/2026-14}

\title{New interactions of high-energy cosmic neutrinos: From the Hubble scale to Earth\,\href{\repourl}{\faGithub}}

\author{Mauricio Bustamante\,\orcidlink{0000-0001-6923-0865}}
\email{mbustamante@nbi.ku.dk}
\affiliation{Niels Bohr International Academy, Niels Bohr Institute,\\University of Copenhagen, 2100 Copenhagen, Denmark}

\author{Maria Petropavlova\,\orcidlink{0000-0002-0416-0795}}
\email{mariia.petropavlova@cvut.cz}
\affiliation{Faculty of Mathematics and Physics, Charles University, Ke Karlovu 3, 121 16 Prague 2, Czech Republic}
\affiliation{Institute of Experimental and Applied Physics, Czech Technical University in Prague,\\Husova 240/5, 110 00 Prague 1, Czech Republic}

\author{Sudipta Das\,\orcidlink{0000-0002-5508-7751}}
\email{sudipta-das@uiowa.edu}
\affiliation{Department of Physics and Astronomy, University of Iowa, Iowa City, IA 52242, USA}

\author{Sanjib Kumar Agarwalla\,\orcidlink{0000-0002-9714-8866}}
\email{sanjib@iopb.res.in}
\affiliation{Institute of Physics, Sachivalaya Marg, Sainik School Post, Bhubaneswar 751005, India}
\affiliation{Homi Bhabha National Institute, Training School Complex, Anushakti Nagar, Mumbai 400094, India}

\date{December 10, 2026}

\begin{abstract}
High-energy astrophysical neutrinos reach the Earth with TeV--PeV energies after trips of up to gigaparsecs, over which the effects of new neutrino interactions can build up.
A new mediator acts on these neutrinos through the potential of ordinary matter, through its decays and those of neutrinos, and through collisions with relic neutrinos.
Since these effects depend on where they occur, we transport the neutrinos, for the first time, through extragalactic space, the Milky Way, past the Sun, and through the Earth, with all three processes together.
We do so for mediator masses from $10^{-30}$~eV to 1~GeV, in three classes of models: the lepton-number symmetries $L_e - L_\mu$ and $L_e - L_\tau$, a dark portal, and secret neutrino interactions.
We compare our predictions with the flavor composition and spectrum measured by IceCube to find limits on these models that are up to 10 orders of magnitude weaker than previous ones, which did not compute the full transport.
Future telescopes could strengthen them by factors of 2--70, but will not alter this conclusion.
\end{abstract}

\maketitle

\section{Introduction}
\label{sec:introduction}

Do neutrinos have interactions beyond the weak one?
Many extensions of the Standard Model contain a new mediator of such interactions; \eg, the gauge boson of a difference between lepton numbers ($L_e - L_\alpha$, with $\alpha = \mu, \tau$)~\cite{He:1990pn, Foot:1990mn, He:1991qd}, a dark gauge boson that reaches the neutrinos through their mixing with a dark neutrino~\cite{Bertuzzo:2018itn, Jana:2026pwx}, or a scalar or vector through which neutrinos interact among themselves~\cite{Berryman:2022hds}.
How the mediator affects neutrinos depends on its mass, $M$.
If it also couples to ordinary matter, as for $L_e - L_\alpha$, matter acts on neutrinos through a potential of range $1/M$, which changes their flavor.
If $M$ is below the mass difference of two neutrinos, the heavier one can decay by emitting the mediator.
For $M$ between about a keV and tens of MeV, TeV--PeV neutrinos can produce it resonantly in collisions with relic neutrinos left over from the early Universe.
Decays and collisions become more likely the farther neutrinos travel.

Laboratory experiments, neutrino oscillations, and cosmology constrain these mediators strongly over wide ranges of mass and coupling~\cite{Bauer:2018onh, Coloma:2020gfv, Blinov:2019gcj, Escudero:2019gfk, Dror:2020fbh}.
These probes work over terrestrial or solar distances, or in the early Universe, where their reach depends on assumptions about its history.
They cannot test effects that build up over cosmological distances at high energies.

\begin{figure*}[t!]
 \centering
 \includegraphics[width=\textwidth]{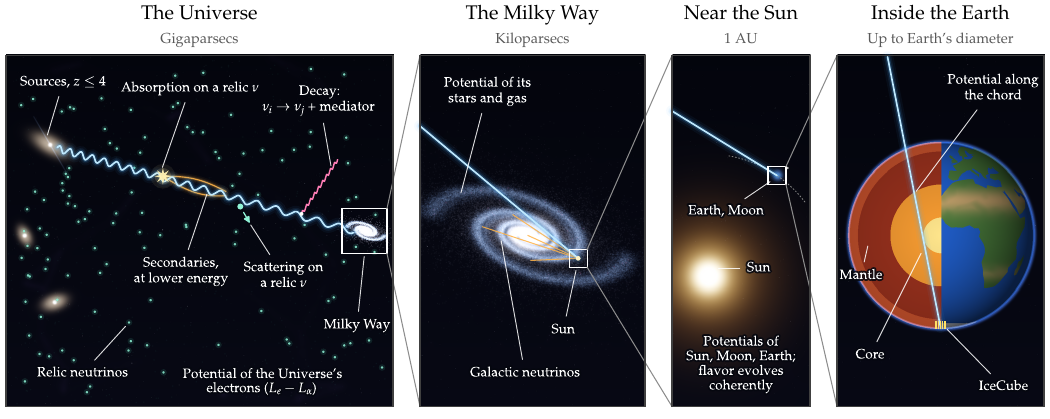}
 \caption{\textbf{\textit{The trip of high-energy astrophysical neutrinos, and what happens along it.}} An artist's rendition, not to scale. The panels follow the stages of our calculation: the Universe [\equ{transport}], the Milky Way [\equ{galactic}], and, from the Sun on, the coherent evolution of the flavor [\equ{coherent}]. Which processes act depends on the model and on the mass of the mediator (Sec.~\ref{sec:models}). How strongly they act depends on the coupling. The potentials act only for $L_e - L_\alpha$. See Sec.~\ref{sec:trip} for details.}
 \label{fig:schematic}
\end{figure*}

High-energy astrophysical neutrinos can probe such effects~\cite{Ackermann:2022rqc, Arguelles:2022tki}.
Discovered by IceCube~\cite{IceCube:2013low}, they reach the Earth with TeV--PeV energies, after traveling up to gigaparsecs.
IceCube now measures their arrival distribution, energy spectrum, and flavor composition, \ie, the fraction of $\nu_e$, $\nu_\mu$, and $\nu_\tau$~\cite{IceCube:2025tgp, IceCube:2025ewu, IceCube:2025ole}.
If neutrinos come from the decays of pions, they leave their sources with about one $\nu_e$ for every two $\nu_\mu$ and no $\nu_\tau$.
Over the trip to Earth, neutrino flavors oscillate; without a new interaction, neutrinos arrive with nearly equal shares of the three flavors.

Earlier works on high-energy astrophysical neutrinos treated these processes one at a time.
References~\cite{Bustamante:2018mzu, Agarwalla:2023sng} studied the potential, evaluated at the detector and applied along the whole trip.
References~\cite{Beacom:2002vi, Shoemaker:2015qul, Bustamante:2016ciw, Denton:2018aml, Bustamante:2020niz} studied decays.
References~\cite{Ng:2014pca, Ioka:2014kca, Bustamante:2020mep, Esteban:2021tub} studied collisions with the relic neutrinos, taken at rest.

We compute the full transport of high-energy neutrinos along their whole trip, through the Universe and the Milky Way, past the Sun, and through the Earth, with the potential, the decays, and the collisions acting together.
We apply it to the three families of mediators above---$L_e - L_\alpha$, the dark portal, and secret interactions---and fit the resulting fluxes to IceCube's measurements of the flavor composition and energy spectrum.
\textbf{Because a mediator's effect on the flux at Earth depends on where along the trip and through which process it acts, we compute limits with the full transport.}

Figure~\ref{fig:schematic} shows the trip to Earth.
In extragalactic space, on their way from the sources, the neutrinos can decay, collide with the relic neutrinos, and cross the potential of the Universe's electrons.
In the Milky Way, they cross the potential of its stars and gas, joined by the neutrinos that the Galaxy emits.
Near the Sun, the flavor evolves in the potentials of the Sun, the Moon, and the Earth.
Inside the Earth, the neutrinos cross its layers on their way to IceCube, at the South Pole.
Of the mediators above, only the $L_e - L_\alpha$ gauge boson couples to ordinary matter, which sources these potentials.
Every mediator acts through collisions with the relic neutrinos.

Notably, our limits on $L_e - L_\alpha$ differ from those of the earlier estimate of \Refs~\cite{Bustamante:2018mzu, Agarwalla:2023sng}.
Above $M \approx 10^{-24}$~eV, they are weaker by up to 10 orders of magnitude, demonstrating the importance of modeling the full transport.
While \Refs~\cite{Bustamante:2018mzu, Agarwalla:2023sng} claimed that IceCube's flavor measurements could surpass existing astrophysical and laboratory bounds on the $L_e - L_\alpha$ bosons, we find that \textbf{with present IceCube data, our limits are weaker than these bounds}.
With multiple future telescopes combined, the limits would improve by factors of 2--70, depending on the model, but would remain weaker than existing bounds at most masses.
Future limits would improve on existing ones only in narrow cases.

Section~\ref{sec:models} introduces the mediators and the processes through which they act.
Section~\ref{sec:trip} describes the trip and how the new interactions change the flavor composition and the spectrum, Sec.~\ref{sec:data} the data and the statistical method, and Sec.~\ref{sec:results} our limits.
Section~\ref{sec:conclusions} summarizes.
The appendices give the interaction vertices, the transport in full, thermal rates, decays in a medium, collision terms, existing bounds, and how our limits differ from an earlier estimate of them.
Files containing our limits and the code to produce  figures are in \Ref~\cite{NuNewInteractionsCosmicRepo}.

\section{New mediators}
\label{sec:models}

We consider three families of mediators, which act on high-energy neutrinos in different ways.
\begin{description}
 \item[{\boldmath$L_e - L_\alpha$}] The gauge boson of lepton-number symmetries $L_e - L_\alpha$~\cite{He:1990pn, Foot:1990mn, He:1991qd} couples to electrons, so the electrons in ordinary matter source a potential that changes the flavor of the neutrinos.
 We take the neutrinos to be Majorana, as in the main analysis of \Ref~\cite{Dror:2020fbh}, since for Dirac neutrinos the couplings of the mediator would depend on the charges of the right-handed neutrinos, which the model leaves free.
 Also, for Dirac neutrinos, helicity-flipping decays would yield an undetectable right-handed neutrino instead of an antineutrino.
 \item[Dark portal] A dark gauge boson couples only to a dark neutrino, so it reaches the known neutrinos through their mixing with it~\cite{Bertuzzo:2018itn, Jana:2026pwx}.
 The neutrinos are Majorana, since the model generates their masses through an inverse seesaw, which breaks lepton number~\cite{Bertuzzo:2018ftf, Jana:2026pwx}.
 \item[Secret interactions] A scalar or vector mediator couples to neutrinos alone~\cite{Berryman:2022hds}.
 We consider both Majorana and Dirac neutrinos, since it is unknown which they are~\cite{Barenboim:2026mvn} and the two give different fluxes of high-energy neutrinos~\cite{Esteban:2021tub}.
\end{description}
All three can act through neutrino decays~\cite{Beacom:2002vi, Shoemaker:2015qul, Bustamante:2016ciw, Denton:2018aml, Bustamante:2020niz} and through collisions with relic neutrinos.
\begin{figure*}[t!]
 \centering
 \includegraphics[width=\textwidth]{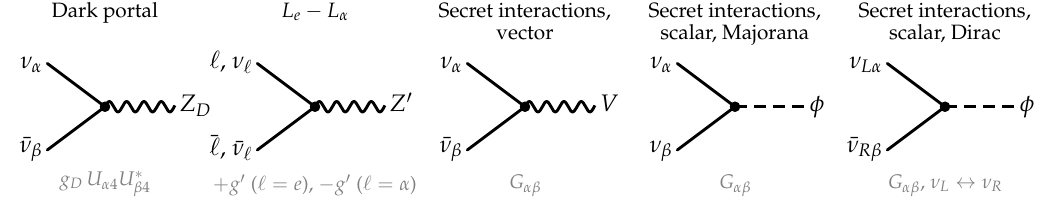}
 \caption{\textbf{\textit{How the mediator of each model couples to neutrinos.}} Each vertex carries the coupling of Eqs.~(\ref{equ:lag_le}) and (\ref{equ:g_dp})--(\ref{equ:lag_v}), written under it. The vectors couple to left-handed neutrinos. In $L_e - L_\alpha$, $\alpha$ is $\mu$ or $\tau$. Unlike in \figu{processes}, the lines carry no fermion-flow arrows. For Majorana neutrinos, a scalar vertex joins two neutrinos, so in the fermion-flow convention of \figu{processes} the scalar's absorption in (b) starts from a relic neutrino, not an antineutrino. Both helicities of a relic at rest contribute to it. See Appendix~\ref{app:vertices} for details.}
 \label{fig:vertices}
 \vspace{0.8em}
 \includegraphics[width=\textwidth]{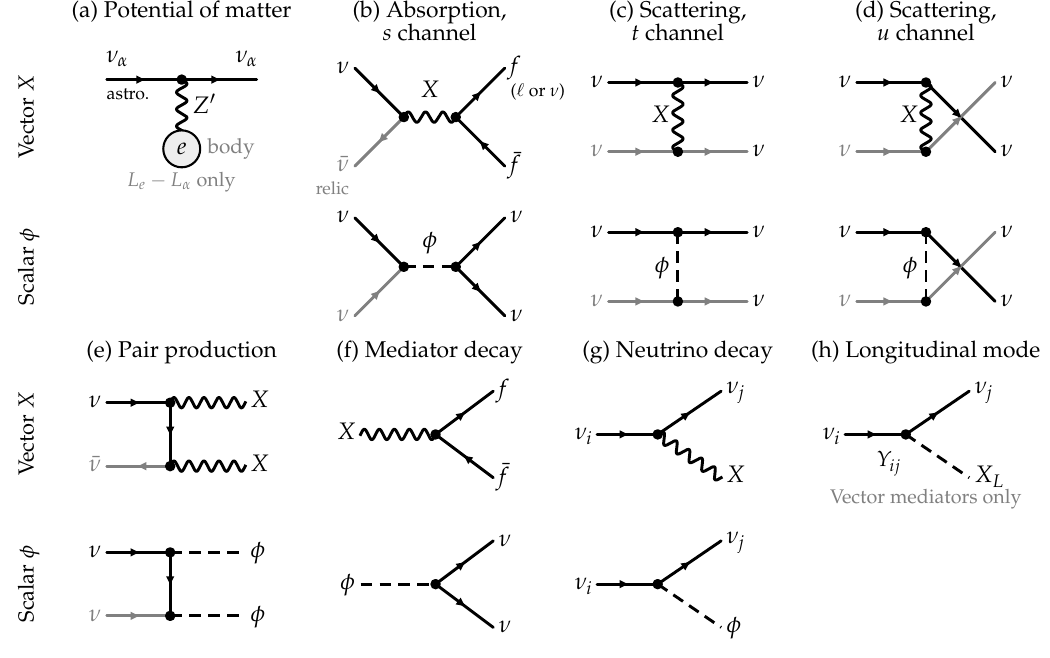}
 \caption{\textbf{\textit{The processes of the trip.}} Every process that our calculation includes, (a)--(g), built from the vertices of \figu{vertices}. The vector mediator $X$ is $Z'$ for $L_e - L_\alpha$, $Z_D$ for the dark portal, and $V$ for secret interactions; the scalar $\phi$ is that of secret interactions, drawn for Majorana neutrinos. For Dirac neutrinos, its diagrams follow from the vertex of \figu{vertices}, which changes chirality. Gray lines are relic neutrinos. Pair production, (e), proceeds also through the diagram with the two mediators exchanged. The rates of the collisions include the interferences among the $s$, $t$, and $u$ channels (Appendix~\ref{app:si}). Only the potential, (a), needs ordinary matter; the collisions, (b)--(e), need the relic neutrinos; the decays, (f) and (g), need neither. Panel (h) is not a process: it is the coupling $Y_{ij}$ of the longitudinal mode of a vector [\equ{goldstone}], which enters the processes above whenever the vector is longitudinal. See Sec.~\ref{sec:models} for details.}
 \label{fig:processes}
\end{figure*}

Figure~\ref{fig:vertices} shows the vertex through which each mediator couples to neutrinos, with the coupling defined in Eqs.~(\ref{equ:lag_le}) and (\ref{equ:g_dp})--(\ref{equ:lag_v}).
For Majorana neutrinos, the vertex of a scalar joins two neutrinos.
For Dirac neutrinos, it turns a left-handed neutrino into a right-handed one.

Figure~\ref{fig:processes} shows every process that our calculation includes, built from these vertices, with a vector mediator and, below it, with a scalar one: (a) the potential of ordinary matter; (b) resonant absorption on a relic neutrino; (c, d) scattering on a relic, through the $t$ and $u$ channels; (e) the production of a pair of mediators; (f) the decay of the mediator; and (g) the decay of a neutrino into a lighter one and the mediator.
Panel~(h) shows the coupling of the longitudinal mode of a vector mediator to neutrinos.
At energies far above $M$, this mode acts on neutrinos like a scalar [\equ{goldstone}].

\subsubsection{Long-range neutrino-electron interactions via \texorpdfstring{$L_e - L_\alpha$}{Le - Lalpha}}

Long-range forces coupled to conserved charges were first proposed for baryon number~\cite{Lee:1955vk} and later for the lepton-flavor numbers~\cite{Okun:1995dn}.
In the Standard Model, gauging a difference between lepton-flavor numbers is free of anomalies~\cite{He:1990pn, He:1991qd, Foot:1990mn, Foot:1990uf, Foot:1994vd} and adds a neutral gauge boson.
If that boson is light, matter far from the neutrinos sources a potential that changes their oscillations~\cite{Joshipura:2003jh, Bandyopadhyay:2006uh}.
Searches and forecasts for this potential use neutrinos from the Sun and from reactors~\cite{Grifols:2003gy, Bandyopadhyay:2006uh, Gonzalez-Garcia:2006vic}, atmospheric neutrinos~\cite{Joshipura:2003jh, Samanta:2010zh, Khatun:2018lzs, Garg:2026gwx, Garg:2026rmy, Cardenas:2026vop}, accelerator neutrinos~\cite{Heeck:2010pg, Davoudiasl:2011sz, Chatterjee:2015gta, Singh:2023nek, Agarwalla:2024ylc, Giarnetti:2024mdt, ESSnuSB:2025shd}, supernova neutrinos~\cite{Dighe:2026mxk}, high-energy astrophysical neutrinos~\cite{Bustamante:2018mzu, Agarwalla:2023sng}, and global fits to oscillation data~\cite{Coloma:2020gfv}.
References~\cite{Wise:2018rnb, Smirnov:2019cae} computed the potential inside the Earth, where it changes along each path.
Reference~\cite{Cardenas:2026vop} fit this changing potential to IceCube DeepCore data.

Under the symmetry $L_e - L_\alpha$, with $\alpha = \mu$ or $\tau$, the new boson $Z'$, of mass $M$, couples with strength $g'$ to the electron and the $\nu_e$, and with the opposite sign to the charged lepton $\ell_\alpha$ and its $\nu_\alpha$:
\begin{equation}
 \label{equ:lag_le}
 \begin{split}
 \mathcal{L}_{L_e - L_\alpha} = -g' Z'_\mu \big( & \bar e \gamma^\mu e + \bar\nu_e \gamma^\mu P_L \nu_e \\
  & - \bar\ell_\alpha \gamma^\mu \ell_\alpha - \bar\nu_\alpha \gamma^\mu P_L \nu_\alpha \big) \;,
 \end{split}
\end{equation}
where $P_L$ projects onto left-handed states.
Above twice the electron mass, the boson decays into pairs of charged leptons and into pairs of neutrinos [\figu{processes}(f)].
Following \Refs~\cite{Bustamante:2018mzu, Agarwalla:2023sng, Singh:2023nek, Agarwalla:2024ylc, Cardenas:2026vop}, the potential [\figu{processes}(a)] that a neutrino at position $\mathbf{r}$ feels comes from the electrons within about $1/M$, the range of the interaction.
These electrons, each weighted by the Yukawa factor of its distance to the neutrino, add up to
\begin{equation}
 \label{equ:phi_e}
 \Phi_e(\mathbf{r}) = \int d^3 r'\, n_e(\mathbf{r}')\, \frac{e^{-M |\mathbf{r} - \mathbf{r}'|}}{4\pi |\mathbf{r} - \mathbf{r}'|} \;,
\end{equation}
where $n_e$ is the electron number density.
The potential,
\begin{equation}
 \label{equ:potential}
 \mathbf{V}(\mathbf{r}) = g'^2\, \Phi_e(\mathbf{r})\, \mathbf{S}_\alpha \;,
\end{equation}
is written in the flavor basis, with $\mathbf{S}_\mu = {\rm diag}(1, -1, 0)$ and $\mathbf{S}_\tau = {\rm diag}(1, 0, -1)$.
Antineutrinos feel $-\mathbf{V}$.
The electrons of the Universe, the Milky Way, the Sun, the Moon, and the Earth all contribute~\cite{Bustamante:2018mzu, Agarwalla:2023sng, Singh:2023nek, Agarwalla:2024ylc}.
Each body contributes once the range reaches it, so the lighter the mediator, the farther the matter that contributes.

Earlier works with high-energy astrophysical neutrinos~\cite{Bustamante:2018mzu, Agarwalla:2023sng} took the value of the potential at the detector everywhere along the trip.
We evaluate it at every point of the trip, from the sources to the detector (Sec.~\ref{sec:trip}).

\subsubsection{Dark neutrino portal}

The dark neutrino portal was proposed to generate the neutrino masses~\cite{Bertuzzo:2018ftf} and to explain the excess of electron-like events at MiniBooNE~\cite{Bertuzzo:2018itn, Ballett:2018ynz}.
Related models produce sizable neutrino self-interactions~\cite{Berbig:2020wve} and mediate long-range forces~\cite{Jana:2026pwx}.

In the dark portal, no Standard-Model particle carries charge under the new gauge symmetry, $U(1)_D$.
A dark neutrino carries it and mixes with the known neutrinos.
The dark gauge boson, $Z_D$, has mass $M$ and coupling $g_D$.
It reaches the known neutrinos through the mixing of the dark neutrino with each flavor $\alpha$, $U_{\alpha 4}$~\cite{Bertuzzo:2018itn, Jana:2026pwx}.
Through this mixing, $Z_D$ couples to the flavors $\alpha$ and $\beta$ with strength
\begin{equation}
 \label{equ:g_dp}
 G_{\alpha\beta} = g_D\, U_{\alpha 4} U^*_{\beta 4} \;,
\end{equation}
in the interaction
\begin{equation}
 \label{equ:lag_dp}
 \mathcal{L}_{\rm DP} = -Z_{D\mu} \sum_{\alpha\beta} G_{\alpha\beta}\, \bar\nu_\alpha \gamma^\mu P_L \nu_\beta \;.
\end{equation}
We let the dark neutrino mix with one flavor at a time, so that the interaction has strength $g_D |U_{\alpha 4}|^2$ on $\nu_\alpha$.

In the model of \Ref~\cite{Jana:2026pwx}, $Z_D$ also mixes with the $Z$ boson, which lets matter source a potential and gives $Z_D$ an equal coupling to every neutrino flavor.
Keeping the top Yukawa coupling perturbative bounds this mixing far below what present data could detect (Appendix~\ref{app:vertices}).
We set the mixing to zero, so our dark-portal limits hold for the model without it.

\subsubsection{Secret neutrino interactions}

Interactions among neutrinos alone arise, for example, through the Majoron, the Goldstone boson of a spontaneously broken lepton number~\cite{Chikashige:1980ui, Gelmini:1980re}.
Reference~\cite{Berryman:2022hds} reviews their motivations and the bounds on them.
They could reduce the Hubble tension~\cite{Kreisch:2019yzn, Berbig:2020wve}, although Big-Bang nucleosynthesis and laboratory measurements constrain them~\cite{Blinov:2019gcj, Brdar:2020nbj}.
Astrophysical neutrinos test them through collisions with the relic neutrinos: the neutrinos of supernovae~\cite{Kolb:1987qy, Shalgar:2019rqe, Wang:2025qap}, high-energy neutrinos~\cite{Ng:2014pca, Ioka:2014kca, Ibe:2014pja, Blum:2014ewa, DiFranzo:2015qea, Shoemaker:2015qul, Kelly:2018tyg, Murase:2019xqi, Bustamante:2020mep, Creque-Sarbinowski:2020qhz, Mazumdar:2020ibx, Esteban:2021tub, Carpio:2021jhu, Hyde:2023eph, Doring:2023vmk, Franklin:2024amy}, and ultra-high-energy neutrinos~\cite{Machado:2025ltu}.

In secret interactions, a new mediator couples to neutrinos alone, with a flavor structure set by a matrix $G$.
A scalar, $\phi$, couples as
\begin{equation}
 \label{equ:lag_phi}
 \mathcal{L}_\phi = -\kappa\, \phi \sum_{\alpha\beta} G_{\alpha\beta}\, \bar\nu_\alpha \nu_\beta \;,
\end{equation}
with $\kappa = 1/2$ for Majorana neutrinos and $\kappa = 1$ for Dirac neutrinos.
A vector, $V$, couples as
\begin{equation}
 \label{equ:lag_v}
 \mathcal{L}_V = -V_\mu \sum_{\alpha\beta} G_{\alpha\beta}\, \bar\nu_\alpha \gamma^\mu P_L \nu_\beta \;.
\end{equation}
We take $G$ equal to $g$ times ${\rm diag}(1, 0, 0)$, ${\rm diag}(0, 1, 0)$, ${\rm diag}(0, 0, 1)$, or the identity, so that the mediator couples with strength $g$ to one flavor or to all of them equally.
With two mediators and two kinds of neutrino, these choices give 16 models, all of which we explore.

For Dirac neutrinos, the right-handed neutrinos and left-handed antineutrinos that the scalar produces (\figu{vertices}) do not interact weakly, so its collisions turn part of the flux into undetectable neutrinos.
Dirac relics keep the helicity they had at decoupling, which changes their collision rates (Appendix~\ref{app:thermal}).

Relic neutrinos and antineutrinos both source the scalar, with the same sign, so the relics create a classical scalar field throughout the Universe.
This field shifts the neutrino masses and mixing in proportion to $(g/M)^2$ and, if strong enough, makes the relics clump.
Our transport assumes a uniform relic gas, so we leave out the masses and couplings where this field matters (Sec.~\ref{sec:limits}).

Equations~(\ref{equ:lag_phi}) and (\ref{equ:lag_v}) couple the mediator to neutrinos but not to the charged leptons in their $SU(2)_L$ doublets: they describe, below the electroweak scale, heavier physics that respects this symmetry~\cite{Berryman:2022hds}.
For example, the interaction $(LH)(LH)\phi$, with $L$ the lepton doublet and $H$ the Higgs doublet, couples the scalar to neutrinos alone once $H$ takes its vacuum expectation value~\cite{Berryman:2022hds}.
The mediator has no direct coupling to charged leptons, so the laboratory bounds (\tabl{bounds}) come from decays of mesons, $\tau$ leptons, $Z$ bosons, and nuclei in which the neutrinos emit the mediator or exchange it in a loop~\cite{Blinov:2019gcj, Brdar:2020nbj}.

\subsubsection{Mediator-mass regimes}

The mass of the mediator decides which of the processes in \figu{processes} matter.
Relic neutrinos are in the mass states $\nu_1$, $\nu_2$, and $\nu_3$, of masses $m_1 < m_2 < m_3$ (under normal mass ordering; Sec.~\ref{sec:mass_ordering}).
We take their squared-mass differences, $\Delta m^2_{ij} \equiv m_i^2 - m_j^2$, from the global fit NuFIT~6.1 to oscillation data~\cite{Esteban:2024eli, NuFIT61} (Table~\ref{tab:params}).
A neutrino of energy $E$ is at resonance with a relic of mass $m_r$ at rest when $E = M^2/(2 m_r)$.
From about a keV to tens of MeV, this resonance falls inside IceCube's energy range for at least one relic.
There, absorption makes dips in the spectrum [\figu{processes}(b)], while the decays of the mediator return neutrinos of lower energy [\figu{processes}(f)].
Below 1~keV, scatterings on the relics with small momentum transfer move neutrinos between mass states [\figu{processes}(c, d)].
When the mediator is lighter than the difference of two neutrino masses, the heavier neutrino also decays into the lighter one and the mediator [\figu{processes}(g)].
For vectors, the longitudinal mode makes these decay rates grow as $M$ decreases.

The same decays act on the relic neutrinos in the early Universe.
Those that decay before recombination would change the cosmic microwave background (CMB), which bounds their lifetime~\cite{Chen:2022idm}.
These decays are possible only if the mediator is lighter than the largest difference between two neutrino masses, $m_3 - m_1 \approx \sqrt{\Delta m^2_{31}} \approx 0.05$~eV for a nearly massless $\nu_1$.
Our decay rates grow with the coupling divided by the mediator mass, $g'/M$ for $L_e - L_\alpha$ and $g_D |U_{\alpha 4}|^2/M$ for the dark portal, so the CMB bound excludes this ratio above a fixed value (see also \Ref~\cite{Dror:2020fbh}).
The CMB bound assumes that the relic neutrinos are present at recombination, as in the standard cosmology.
Our limits instead test the same decays in high-energy neutrinos, over gigaparsecs of the late Universe, independently of the relics' early history.

\subsubsection{Perturbative unitarity}

A massive vector has a longitudinal polarization besides its two transverse ones.
At energies far above $M$, this longitudinal mode couples to neutrinos like a scalar, with a strength proportional to the neutrino masses~\cite{Dror:2020fbh}.
Between the mass states $\nu_i$ and $\nu_j$, this coupling is
\begin{equation}
 \label{equ:goldstone}
 Y_{ij} = \frac{i}{M} \left( G'_{ij}\, m_i + G'_{ji}\, m_j \right) \;,
\end{equation}
where $G'$ is the coupling matrix of Eqs.~(\ref{equ:lag_le}) and (\ref{equ:g_dp})--(\ref{equ:lag_v}), in the basis of the mass states [\figu{processes}(h)].
Since it grows as $1/M$, it becomes large for a light mediator with a large coupling.
Perturbation theory fails.
In Figs.~\ref{fig:lelalpha}, \ref{fig:dp}, and~\ref{fig:si_vector}, we place this failure where the largest partial-wave amplitude of the scatterings among neutrinos and the longitudinal mode exceeds 1/2 in magnitude, the condition of tree-level perturbative unitarity~\cite{Allwicher:2021rtd}.
A heavier lightest neutrino moves this boundary to smaller couplings.
We mark the region above it in our figures and draw no conclusions from it.
The scalar of secret interactions has no longitudinal mode, so it has no such region.


\section{Neutrino propagation}
\label{sec:trip}

\subsubsection{Neutrino states}

Each flavor state, $\nu_e$, $\nu_\mu$, or $\nu_\tau$, is a superposition of three states of definite mass, the mass states $\nu_1$, $\nu_2$, and $\nu_3$.
As a neutrino travels, the phases of its mass states grow at different rates, so its flavor changes: it oscillates.
We follow neutrinos and antineutrinos separately, from their astrophysical sources to the detector (\figu{schematic}).
Since their oscillations average out early in the trip, we describe the flux by the number of neutrinos in each eigenstate $|a\rangle$, with $a = 1, 2, 3$, of the Hamiltonian
\begin{equation}
 \label{equ:hamiltonian}
 H(E, z) = \frac{U\, {\rm diag}(m_1^2, m_2^2, m_3^2)\, U^\dagger}{2E(1+z)} + \mathbf{V}(z) \;,
\end{equation}
where $U$ is the lepton mixing matrix, $E$ is the energy observed today, $z$ is the redshift, and $\mathbf{V}$ is the potential; for antineutrinos, $U \to U^*$ and $\mathbf{V} \to -\mathbf{V}^*$.
Without a potential, the eigenstates are the mass states, $\nu_i$; where the potential dominates, they are nearly flavor states, $\nu_\alpha$.
The cosmological potential changes far more slowly than neutrinos oscillate, so each neutrino stays in its eigenstate as the potential evolves.
Until neutrinos reach the Sun, where we switch to a coherent description (Sec.~\ref{sec:sun}), only collisions and decays move them between states.

\subsubsection{Sources}

In their sources, the neutrinos are made when cosmic-ray protons collide with gas, in proton-proton ($pp$) collisions~\cite{Stecker:1978ah, Kelner:2006tc}, or with photons, in proton-photon ($p\gamma$) collisions~\cite{Stecker:1978ah, Kelner:2008ke, Hummer:2010vx}.
Both make charged pions.
The pions decay as $\pi^+ \to \mu^+ + \nu_\mu$, followed by $\mu^+ \to e^+ + \nu_e + \bar\nu_\mu$, and their charge-conjugated processes.
Counting neutrinos and antineutrinos together, each chain gives the flavor fractions $(f_{e,{\rm S}}, f_{\mu,{\rm S}}, f_{\tau,{\rm S}}) = (1/3, 2/3, 0)$~\cite{Learned:1994wg, Lipari:2007su}, where $f_{\alpha,{\rm S}}$ is the share of $\nu_\alpha + \bar\nu_\alpha$ in the flux at the sources.
Since the production mechanism is unknown, we give this flavor composition to both the neutrinos and the antineutrinos.
The ratio of antineutrinos to neutrinos, $\xi$, is 1, as for $pp$ collisions~\cite{Kelner:2006tc}, except in the forecasts, where it varies from 1/2, as for $p\gamma$ collisions, to 1 (\tabl{params}).
Since the origin of the bulk of the diffuse high-energy astrophysical neutrinos is unknown, we do not model the sources in detail, nor neutrino interactions inside them.

The extragalactic sources lie at redshifts up to $z = 4$, with a density that follows the star-formation rate~\cite{Yuksel:2008cu}.
Sources beyond $z = 4$ would add less than 2\% to the flux.
We take the matter around them to have the cosmic mean density, so they emit in the cosmological potential.
At every energy, they emit the composition of pion decay, split incoherently over the eigenstates of \equ{hamiltonian} at the source.
In Sec.~\ref{sec:data}, we also fit this composition.

IceCube's measured spectrum is softer above a break at 24.5~TeV than below it~\cite{IceCube:2025ewu}.
Without a new interaction, we take the flux at Earth, per flavor of $\nu + \bar\nu$, to be
\begin{equation}
 \label{equ:bpl}
  \Phi(E) = \Phi_{\rm astro}
 \begin{cases}
 (E/E_0)^{-\gamma}, & E \geq E_{\rm b}, \\
 (E_0/E_{\rm b})^{\gamma} (E/E_{\rm b})^{-\gamma_{\rm low}}, & E < E_{\rm b},
 \end{cases}
\end{equation}
with $E_0 = 100$~TeV, the break at $E_{\rm b} = 24.5$~TeV, the normalization $\Phi_{\rm astro}$, and the spectral indices $\gamma$ above the break and $\gamma_{\rm low}$ below it.
We reproduce it with two populations of sources, $j = {\rm up}$ and ${\rm low}$, which supply the neutrinos that arrive above and below the break, each with a power law of its own index, $\gamma_{\rm up} = \gamma$ and $\gamma_{\rm low}$.
Per unit energy observed today, they inject neutrinos into state $a$ at the rate
\begin{align}
 \mathcal{S}_a(E, z) = \; & w_\nu\, R(z)\, (1+z) \sum_j K_j\, [E(1+z)]^{-\gamma_j}\, \Theta_j(E) \notag \\
 & \times \sum_\alpha f_{\alpha,{\rm S}}\, |\langle\nu_\alpha|a\rangle|^2 \;,
 \label{equ:source}
\end{align}
where $R(z)$ is the comoving density of sources, $w_\nu = 1/(1+\xi)$ and $w_{\bar\nu} = \xi/(1+\xi)$ weight neutrinos and antineutrinos, $(1+z)$ converts the energy at the source into that observed today, and $\Theta_{\rm up}(E) = \Theta(E - E_{\rm b})$ and $\Theta_{\rm low}(E) = \Theta(E_{\rm b} - E)$ select the energies of each population.
The constants $K_j$ make the two populations add up at Earth to \equ{bpl} without a new interaction.

An alternative is a single source population with the break in its emitted spectrum.
With sources at $z \leq 4$, it would spread the break over a factor of 5 in energy, instead of placing it at $E_{\rm b}$.
It would affect only the flux over that range, not the processes along the trip, so we do not expect it to change our main conclusions.

\subsubsection{Mass ordering}
\label{sec:mass_ordering}

In our main results, we take the neutrino masses in normal ordering, $m_1 < m_2 < m_3$, rather than in inverted ordering, $m_3 < m_1 < m_2$.
Global fits to oscillation data~\cite{Esteban:2024eli, NuFIT61} and cosmology~\cite{DESI:2025zgx} both prefer it.

Without a new interaction, the oscillations average out on the way, so the flavor composition at Earth, the shares $f_{\alpha,\oplus}$ of $\nu_\alpha + \bar\nu_\alpha$ in the flux, is
\begin{equation}
 \label{equ:f_earth}
 f_{\alpha,\oplus} = \sum_{\beta, i} |U_{\alpha i}|^2 |U_{\beta i}|^2 f_{\beta,{\rm S}} \;.
\end{equation}
The mass ordering barely changes it, whatever the composition at the sources~\cite{Bustamante:2015waa}.
With a new interaction, the ordering matters, because the decays and the absorption on the relics depend on the masses.
Decays end in the lightest state, $\nu_1$ in normal ordering and $\nu_3$ in inverted ordering.
If every neutrino decays, the composition at Earth is that of $\nu_1$, rich in $\nu_e$, or of $\nu_3$, poor in $\nu_e$, respectively~\cite{Bustamante:2015waa, Song:2020nfh}.
This affects the dark portal and secret interactions wherever decays are possible, and $L_e - L_\alpha$ where its potential makes them possible.

To estimate these effects, we recomputed some of our limits in inverted ordering, for pion-decay sources and present data, in the mass regimes where decays and resonant absorption set them (Sec.~\ref{sec:setlimits}).
Below $M \approx 0.05$~eV, where decays set the limits, the decay rates grow with the mass of the decaying neutrino (\equ{goldstone} and Appendix~\ref{app:decay}).
In inverted ordering, both heavier states, $\nu_1$ and $\nu_2$, have masses of about 0.05~eV and decay quickly.
In normal ordering, $\nu_2$ has a mass of only about 0.009~eV and decays more slowly than $\nu_3$.
As a result, inverted ordering tightens these limits by about a factor of 10 in the coupling.
Where the mediator is too heavy for $\nu_2$ to decay in normal ordering, \ie, for $m_2 - m_1 < M < m_3 - m_1$, it tightens them by about a factor of 100.

For mediators from about a keV to tens of MeV, where resonant absorption sets the limits, inverted ordering merges the resonances on the two heavier relics into one, since these relics have nearly equal masses~\cite{Esteban:2021tub}.
Depending on the mass of the mediator and on the flavors that it couples to, this weakens our limits by a factor $\lesssim 10$, removes them, or leaves them nearly unchanged.

\subsubsection{The transport equation}

From the sources to today, the number $F_a(E, z)$ of neutrinos per unit energy in state $a$ evolves as
\begin{equation}
 \label{equ:transport}
 \begin{split}
 \frac{\partial F_a}{\partial t} = \; & \mathcal{S}_a - \Gamma^{\rm abs}_a F_a + \mathcal{R}_a + \sum_{b \neq a} \left( R_{ab} F_b - R_{ba} F_a \right) \\
 & + \frac{\partial}{\partial E} \left( b_a F_a \right) - \Gamma^{\rm dec}_a F_a + \mathcal{D}_a + \mathcal{M}_a \;,
 \end{split}
\end{equation}
with $dt = -dz / [(1+z) H(z)]$ and the Hubble parameter $H(z)$ of the Planck $\Lambda$CDM cosmology~\cite{Planck:2018vyg} (\tabl{params}).
The number $\bar F_a$ of antineutrinos obeys \equ{transport}, with each quantity replaced by its counterpart for antineutrinos.
The terms of \equ{transport} are, in order:
the sources, \equ{source};
absorption on the relics, at the rate $\Gamma^{\rm abs}_a$ [\figu{processes}(b)];
the neutrinos $\mathcal{R}_a$ that absorption returns when the mediator decays [\figu{processes}(f)];
scatterings on the relics with small momentum transfer, at the rate $R_{ab}$ from state $b$ to state $a$, which move neutrinos between states without changing their number [\figu{processes}(c, d)];
the energy that neutrinos lose, at the rate $b_a$, in those scatterings when the relic changes its mass state;
the decay of state $a$ into lighter ones by emitting the mediator, at the rate $\Gamma^{\rm dec}_a$, and the daughters $\mathcal{D}_a$ that decays feed into it [\figu{processes}(g)];
and the neutrinos $\mathcal{M}_a$ that the emitted mediators return when they decay in turn [\figu{processes}(f)].

The emitted mediators form a third population, besides neutrinos and antineutrinos.
Their number $N_h(E, z)$ per unit energy, in helicity $h$, evolves as
\begin{equation}
 \label{equ:mediators}
 \frac{\partial N_h}{\partial t} = \mathcal{P}_h - \frac{\Gamma_{\rm med}\, M}{E(1+z)}\, N_h \;,
\end{equation}
where $\mathcal{P}_h$ is the rate at which they are emitted and $\Gamma_{\rm med}$ is their width at rest into neutrino pairs.
A vector mediator has three helicities, a scalar mediator only one.
The rate $\mathcal{P}_h$ comes from the decay term $\Gamma^{\rm dec}_a F_a$ of \equ{transport}:
\begin{align}
 \mathcal{P}_h(E, z) = \; & \sum_{a,b} \int_E^\infty \frac{dE'}{E'} \left. \frac{d\Gamma^h_{a \to b}}{dx} \right|_{x = 1 - E/E'} \notag \\
 & \times F_a(E', z) \;,
 \label{equ:med_production}
\end{align}
where $d\Gamma^h_{a \to b}/dx$ is the rate at which state $a$ decays into state $b$ and a mediator of helicity $h$, with $b$ taking the fraction $x$ of the energy of $a$ (Appendix~\ref{app:decay}).
Antineutrinos that decay add the corresponding sum, with $\bar F_a$.
Conversely, the decay term of \equ{mediators} returns neutrinos to \equ{transport} through
\begin{align}
 \mathcal{M}_a(E, z) = \; & \sum_h \int_E^\infty \frac{dE'}{E'} \left. \frac{dn_{h \to a}}{dx} \right|_{x = E/E'} \notag \\
 & \times \frac{\Gamma_{\rm med}\, M}{E'(1+z)}\, N_h(E', z) \;,
 \label{equ:med_return}
\end{align}
where $dn_{h \to a}/dx$ is the number of daughters in state $a$, per unit fraction $x$ of the mediator's energy, from the decay of a mediator of helicity $h$ (Appendix~\ref{app:decay}).
Absorption, the decays of Majorana neutrinos that flip their helicity, and the decays of the mediators all link the equations of neutrinos and antineutrinos.

\tabl{terms} lists, for each model, the terms that we include and where they act; Appendix~\ref{app:transport} gives them in full.

\begin{table*}[t!]
 \caption{\label{tab:terms}\textbf{\textit{The terms of the transport that each model includes, and where they act.}} The terms are those of Eqs.~(\ref{equ:hamiltonian}) and (\ref{equ:transport})--(\ref{equ:med_return}); $m_r$ is the mass of the relic, $m_i - m_j$ the difference between two neutrino masses, and $m_k + m_l$ the sum of two. See Sec.~\ref{sec:trip} and Appendix~\ref{app:transport} for details.}
 \begin{ruledtabular}
 \begin{tabular}{>{\raggedright\arraybackslash}p{0.23\textwidth}>{\raggedright\arraybackslash}p{0.2\textwidth}>{\raggedright\arraybackslash}p{0.165\textwidth}>{\raggedright\arraybackslash}p{0.165\textwidth}>{\raggedright\arraybackslash}p{0.165\textwidth}}
 Term & $L_e - L_\alpha$ ($Z'$) & Dark portal ($Z_D$) & Secret, vector ($V$) & Secret, scalar ($\phi$) \\
 \hline \noalign{\vspace{4pt}}
 Potential, $\mathbf{V}$ & Below 1~keV$^{\rm a}$ & None$^{\rm b}$ & Negligible$^{\rm c}$ & Not modeled$^{\rm d}$ \\ \noalign{\vspace{4pt}}
 Absorption, $\Gamma^{\rm abs}_a$, and its secondaries, $\mathcal{R}_a$ & $M \approx 1$~keV--50~MeV$^{\rm e}$ & Same & Same & Same, on relic neutrinos \\ \noalign{\vspace{4pt}}
 Scatterings with small momentum transfer, $R_{ab}$ & Below 1~keV & Below 1~keV & Below 1~keV & Below 1~keV \\ \noalign{\vspace{4pt}}
 Scatterings with large momentum transfer and pair production & Above 1~keV$^{\rm f}$ & Same & All masses & All masses \\ \noalign{\vspace{4pt}}
 Energy loss, $b_a$ & Below 1~keV & Below 1~keV & Below 1~keV & None \\ \noalign{\vspace{4pt}}
 Decays, $\Gamma^{\rm dec}_a$ and $\mathcal{D}_a$ & $M < m_i - m_j$ & Same & Same & Same \\ \noalign{\vspace{4pt}}
 Decays of the emitted mediators, $\mathcal{P}_h$, $N_h$, and $\mathcal{M}_a$ & $m_k + m_l < M < m_i - m_j$ & Same & Same & Same \\ \noalign{\vspace{4pt}}
 Longitudinal mode & In the decays and, below 1~keV, in the scatterings & In the decays$^{\rm g}$ & In the decays$^{\rm g}$ & None \\
 \end{tabular}
 \end{ruledtabular}
 \par\vspace{3pt}
 {\footnotesize\raggedright
 $^{\rm a}$From the electrons of the Universe, the Milky Way, the Sun, the Moon, and the Earth. \\
 $^{\rm b}$There is no mixing with the $Z$ boson (Sec.~\ref{sec:models}). \\
 $^{\rm c}$Without a relic lepton asymmetry, only a thermal part remains, at least three orders of magnitude below the vacuum term of \equ{hamiltonian}. \\
 $^{\rm d}$The field that the relics source shifts the masses instead (Sec.~\ref{sec:models}); the region where it matters is not used. \\
 $^{\rm e}$Where $M^2/(2 m_r)$ falls among the measured energies. \\
 $^{\rm f}$Also below 1~keV, for couplings above $10^{-4}$. \\
 $^{\rm g}$Its scatterings are left out.\par}
\end{table*}

\begin{figure*}[t!]
 \centering
 \includegraphics[width=\textwidth]{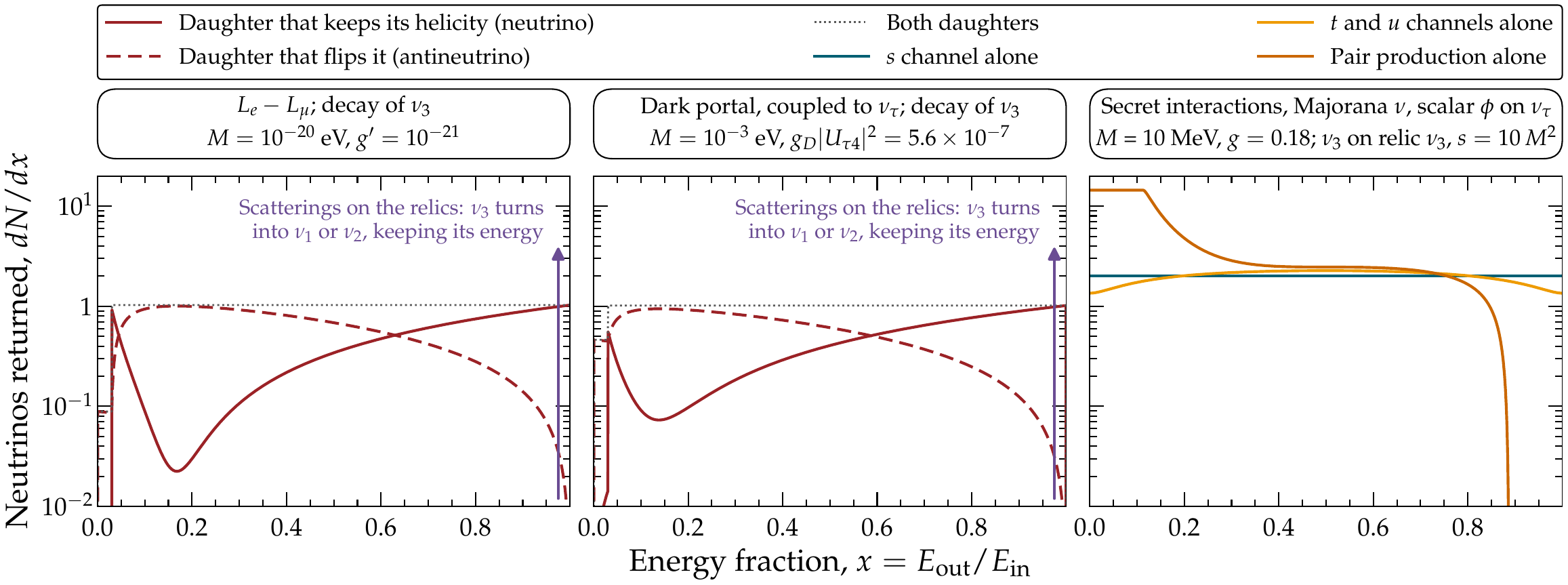}
 \caption{\textbf{\textit{Energy spectra of the neutrinos that each process returns, for one example of each family.}} For secret interactions, the relic is at rest and the incident energy is 10~PeV. The area under each curve is the number of neutrinos that one decay or collision of that kind returns, not weighted by its rate. Arrows: scatterings on the relics, which return one neutrino at $x = 1$. In the decays, the mediators take the rest of the energy. Decays and absorption shift the flux to lower energies. With Majorana neutrinos, as in all three examples, decays also produce antineutrinos. See Sec.~\ref{sec:trip} for details.}
 \label{fig:secondaries}
\end{figure*}

\begin{figure*}[t!]
 \centering
 \includegraphics[width=\textwidth]{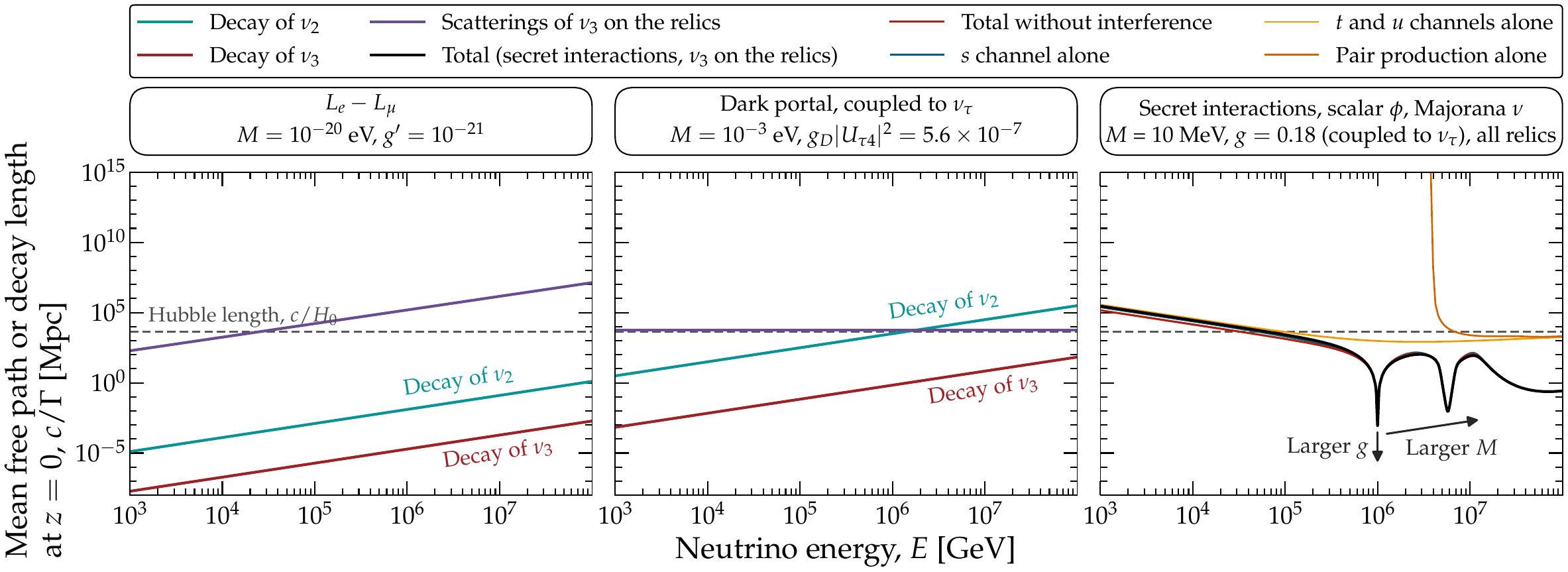}
 \caption{\textbf{\textit{Mean free paths and decay lengths of high-energy neutrinos at $z = 0$, for the examples of \figu{secondaries}.}} For $L_e - L_\mu$, the scatterings are those of the mediator's longitudinal mode. The arrows are schematic, from the narrow-width approximation to the $s$ channel. Every decay acts within a Hubble length at the energies shown, except that of $\nu_2$ in the dark portal above about 1.5~PeV. The collisions of secret interactions act within it above about 60~TeV. See Sec.~\ref{sec:trip} for details.}
 \label{fig:mfp}
\end{figure*}

\subsubsection{Absorption on the relics}

A neutrino in state $a$ is absorbed on a relic neutrino in mass state $r$ when the two form the mediator, at $s = 2E(1+z)\, m_r = M^2$ for a relic at rest.
For a vector mediator, the rate of this absorption is
\begin{equation}
 \label{equ:absorption}
 \Gamma^{\rm abs}_a(E, z) = \sum_r \Gamma_r(E, z) \left| (U^\dagger G W)_{ra} \right|^2 \;,
\end{equation}
where $G$ is the coupling matrix in the flavor basis ($G = g' \mathbf{S}_\alpha$ for $L_e - L_\alpha$) and $W$ holds the eigenvectors of \equ{hamiltonian} in the flavor basis.
The factor $|(U^\dagger G W)_{ra}|^2$ is the squared coupling of the mediator to state $a$ and relic $r$.
The factor $\Gamma_r$ contains the density of the relics and the resonance.
For Majorana neutrinos, a narrow resonance, and relics at rest, it is
\begin{equation}
 \label{equ:gamma_r}
 \Gamma_r(E, z) = 2\pi\, n_{\rm hel} (1+z)^3\, \delta(s - M^2) \;,
\end{equation}
where $n_{\rm hel} = 3\zeta(3) T_{\nu,0}^3/(4\pi^2) \approx 56$~cm$^{-3}$ is the present density of relics per mass state and helicity, with $T_{\nu,0}$ their temperature today.
The density in \equ{gamma_r} is $n_{\rm hel}$, not the $2 n_{\rm hel}$ of both helicities, because the vector couples only to the left-chiral part of a relic, which makes up half of a relic at rest (Appendix~\ref{app:thermal}).
For Dirac neutrinos, only the relic antineutrinos absorb a neutrino, so, at rest, $\Gamma_r$ is half as large.
The coupling combines the flavor content of state $a$ and that of relic $r$ coherently.
For example, in vacuum, $W = U$, so a vector with $G = g\, {\rm diag}(1, 1, 1)$ absorbs mass state $j$ only on relic $j$.
The scalar couples to both chiralities, through other matrices (Appendix~\ref{app:vertices}), so we take its absorption from the cross sections of Appendix~\ref{app:si}.

We average $\Gamma_r$, and at MeV masses every collision term, over the thermal momenta of the relics, at the temperature $T_{\nu,0}(1+z)$, with $T_{\nu,0} = 1.68 \times 10^{-4}$~eV.
The motion of the relics broadens each resonance: by a fraction of order the relic's speed for a relic much heavier than this temperature, and over a wide range of energies for a relativistic lightest relic~\cite{Doring:2023vmk, Wang:2025qap}.
For Dirac relics, we also account for their helicity (Appendix~\ref{app:thermal}).

Each absorption at energy $E' \gg M$ returns two neutrinos as the mediator decays (Appendix~\ref{app:transport}).

\subsubsection{Decays and scatterings}

A neutrino of mass $m_i$ decays into a lighter one, of mass $m_j$, by emitting a mediator, if $M < m_i - m_j$.
The daughter has less energy than its parent, so the decays lower the flux at a given energy.
For Majorana neutrinos, the daughter can be an antineutrino.
The mediator, in turn, decays into a pair of neutrinos of masses $m_k$ and $m_l$ if $M > m_k + m_l$ (Appendix~\ref{app:decay}).
Scatterings move neutrinos between mass states without changing their number.
Together with the decays, which empty the heavier states into the lighter ones, they form a cycle that lowers the flux more than decays alone: scatterings put neutrinos back into the heavier states, which decay again.

Figure~\ref{fig:secondaries} shows what a process returns when it acts on a high-energy $\nu_3$: the number of neutrinos per unit $x$, the ratio of their energy to that of the incident one.
We take one example per family, the same in Figs.~\ref{fig:secondaries}--\ref{fig:events}.
Each lies inside the region that present data disfavor (Sec.~\ref{sec:results}).
A decay returns one neutrino, which can flip its helicity and become an antineutrino.
The mediator carries away the rest, since in these examples it travels farther than the Hubble length before decaying into neutrinos, if it decays at all.
A collision of secret interactions returns two neutrinos that share the energy of the incident one, or four from pair production.

Figure~\ref{fig:mfp} shows, for the same examples, how far a high-energy neutrino travels at $z = 0$ before each process acts on it, against the Hubble length, $c/H_0$.
Through time dilation, every decay length grows in proportion to energy.
For the dark portal, $\nu_2$ survives the trip at the highest energies, since heavier neutrinos decay faster and $\nu_2$ is about six times lighter than $\nu_3$.
For secret interactions, collisions with the relics act mostly through the $s$ channel, most strongly at the resonances (Appendix~\ref{app:si}).
At redshift $z$, the relics are denser by $(1+z)^3$, which shortens the mean free paths for collisions on them.
In vacuum, decay lengths at fixed energy do not change.

\subsubsection{The Milky Way}

At $z=0$, the extragalactic flux enters the Milky Way, whose stars and gas~\cite{McMillan:2016jtx} add their own potential to the cosmological one.
This potential also changes slowly, so each neutrino stays in its eigenstate as it crosses the Galaxy (Appendix~\ref{app:transport}).
For $L_e - L_\alpha$, the Galactic potential shifts the eigenvalues of \equ{hamiltonian}, which can open decays closed in extragalactic space, \eg, of neutrinos into antineutrinos (Appendix~\ref{app:decay}).
Below 1~keV, wherever decays or scatterings on the relics act within the Galaxy, we follow the flux along each line of sight [\equ{galactic} in Appendix~\ref{app:transport}].
The Milky Way also emits neutrinos, from cosmic rays that collide with its gas and from unresolved sources~\cite{Schwefer:2022zly, Bustamante:2023iyn, IceCube:2023ame, IceCube:2026plr, IceCube:2026hqk, Bustamante:2026kbl}.
We follow them from where they are emitted, through the same processes.
Absorption on the relics is negligible there: their column across the Milky Way is about $10^{-5}$ of the cosmic one.

\subsubsection{The Sun, the Moon, and the Earth}
\label{sec:sun}

From the Sun on, we follow the flux coherently, since the potentials of the Sun, the Moon, and the Earth change over distances comparable to the oscillation lengths.
The density matrix of the flux starts as $\rho = \sum_a N_a |a\rangle\langle a|$, with $N_a$ the number of neutrinos, extragalactic and Galactic, in state $a$, and evolves as
\begin{equation}
 \label{equ:coherent}
 \frac{d\rho}{dx} = -i \left[ H(x), \rho \right] \;,
\end{equation}
where $x$ is the distance along the path and $H(x)$ is the Hamiltonian of \equ{hamiltonian} today, with the potential of the new interaction at $x$.
At the detector, the flux of flavor $\alpha$ is $\langle\nu_\alpha|\rho|\nu_\alpha\rangle$, averaged over the paths through the Earth from each direction.

Inside the Earth, we compute the potential of $L_e - L_\alpha$ from Eqs.~(\ref{equ:phi_e}) and (\ref{equ:potential}), with the electron density of the Preliminary Reference Earth Model~\cite{Dziewonski:1981xy}, and add the charged-current potential of the Standard Model for $L_e - L_\alpha$ below 1~keV (Appendix~\ref{app:transport}).
The standard absorption in the Earth enters through the detector responses (Sec.~\ref{sec:data}), applied to the flavors that arrive.

Over the last AU, collisions with the relics, and the decays in vacuum of the dark portal and secret interactions, are negligible, so we leave them out.

\begin{figure*}[t!]
 \centering
 \includegraphics[width=\textwidth]{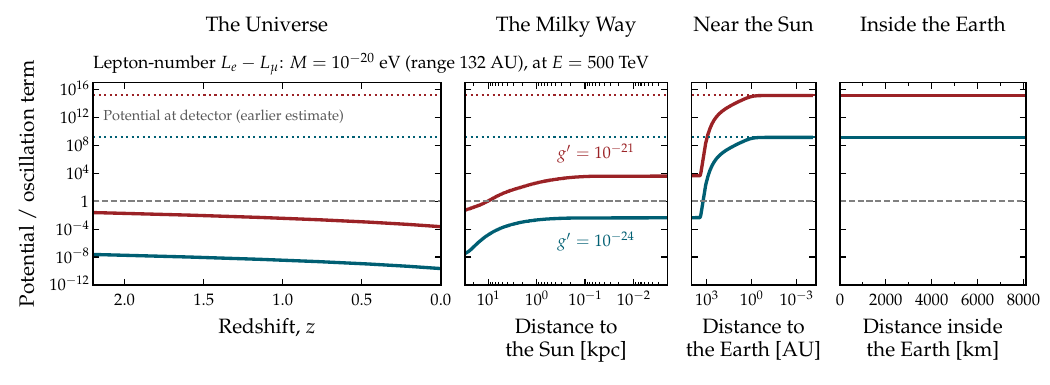}
 \caption{\textbf{\textit{Potential of $L_e - L_\mu$ along the trip, against the oscillation term.}} The potential over $\Delta m^2_{21}/[2E(1+z)]$, at an observed energy of 500~TeV, along the paths of \figu{species}. Where this ratio exceeds 1 (dashed), the potential starts to set the flavor. The dotted line is the potential at the detector. The step between the first two panels is where our model of the Milky Way begins, 30~kpc from the Sun, with 160 to 240 times the cosmic mean density; on both sides, the potential lies below the oscillation term, so the step does not change the flavor. See Sec.~\ref{sec:trip} for details.}
 \label{fig:potential}
\end{figure*}

\begin{table*}[t!]
 \caption{\label{tab:data}\textbf{\textit{The data sets of the fits.}} Each set of limits combines all of its data sets. The energies are those of the neutrinos, not reconstructed ones. See Sec.~\ref{sec:data} for details.}
 \begin{ruledtabular}
 \begin{tabular}{>{\raggedright\arraybackslash}p{0.14\textwidth}>{\raggedright\arraybackslash}p{0.325\textwidth}>{\raggedright\arraybackslash}p{0.135\textwidth}>{\raggedright\arraybackslash}p{0.095\textwidth}>{\raggedright\arraybackslash}p{0.235\textwidth}}
 Observable & Data & Energies & Exposure & In the fit \\
 \hline
 \multicolumn{5}{l}{\textit{Present limits}} \\
 Flavor composition & IceCube's medium-energy starting events (MESE)~\cite{IceCube:2025ole} & 5~TeV--10~PeV & 11.4~yr & IceCube's likelihood$^{\rm a}$ in $(f_{e,\oplus}, f_{\mu,\oplus})$ \\
 Energy spectrum & IceCube combined cascades + through-going tracks~\cite{IceCube:2025ewu} & 4.6~TeV--10~PeV & 10.5~yr$^{\rm b}$ & Flux normalizations in ten energy segments$^{\rm c}$ \\
 \noalign{\vspace{4pt}}
 \multicolumn{5}{l}{\textit{Forecast limits}} \\
 Events: tracks, showers, double cascades & IceCube, IceCube-Gen2~\cite{IceCube-Gen2:2020qha}, KM3NeT/ARCA~\cite{KM3Net:2016zxf}, Baikal-GVD~\cite{Baikal-GVD:2020irv}, P-ONE~\cite{P-ONE:2020ljt}, TRIDENT~\cite{TRIDENT:2022hql}, NEON~\cite{Zhang:2024slv}, HUNT~\cite{Huang:2023mzt}$^{\rm d}$ & 99~GeV--30~PeV & 10~yr each, at full size & Events expected without a new interaction, in bins of reconstructed energy and, for tracks, declination \\
 \end{tabular}
 \end{ruledtabular}
 \par\vspace{3pt}
 {\footnotesize\raggedright
 $^{\rm a}$Measured for IceCube's broken power law; we compare it with the composition of our flux over the same energies, weighted by the starting events of each flavor. \\
 $^{\rm b}$Of cascades; the tracks are the Northern-sky sample without the 59-string configuration. \\
 $^{\rm c}$Each is the normalization of an $E^{-2}$ flux, compared with that of our extragalactic plus Galactic flux. \\
 $^{\rm d}$From the detector models of \Ref~\cite{Bustamante:2026kbl}.\par}
\end{table*}

For $L_e - L_\alpha$, instead, the potentials of the Sun and the Earth shift the eigenvalues of \equ{hamiltonian}.
The shift speeds up the decays and opens some that are closed in vacuum.
We compute these decays along each path, together with the coherent evolution of \equ{coherent}, for mediators up to 1~keV (Appendix~\ref{app:decay}).
For heavier mediators, fewer than $10^{-3}$ of the neutrinos in any state decay from the Sun on, at the couplings of our limits.

\subsubsection{Flavor composition and energy spectrum}
\label{sec:effects}

We follow the examples of \figu{secondaries} along the trip and compare the flavor composition and the energy spectrum at Earth with those without a new interaction.

\begin{figure*}[t!]
 \centering
 \includegraphics[width=\textwidth]{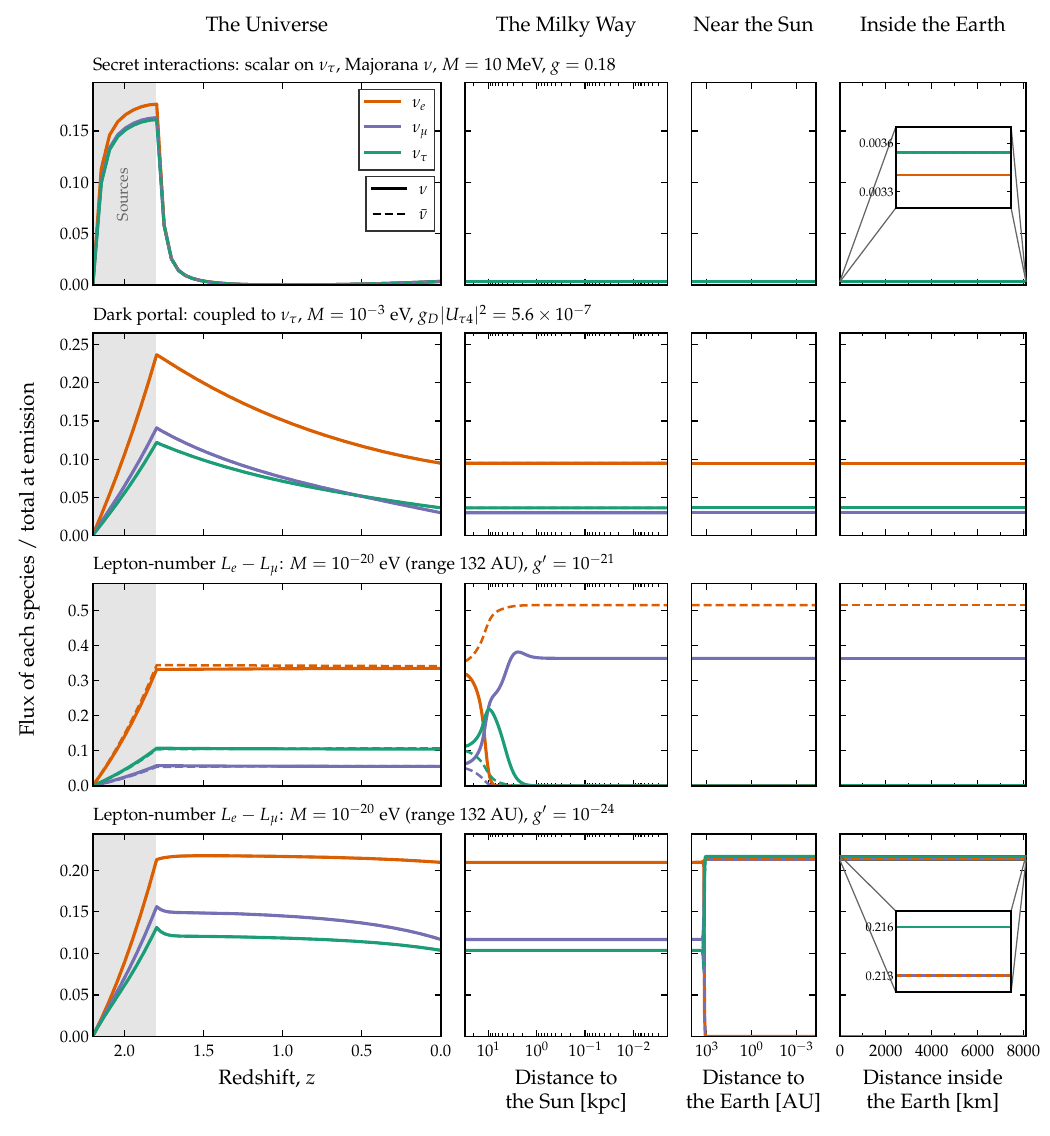}
 \caption{\textbf{\textit{Where along the trip each family of mediators acts.}} The flux of each species, neutrinos and antineutrinos of each flavor, along the trip from sources in a shell at $z = 1.8$--$2.2$ (gray) to the detector, at an observed energy of 500~TeV, divided by the total once the sources stop emitting. The columns follow the panels of \figu{schematic}: the Universe; one line of sight across the Milky Way; one path past the Sun, perpendicular to the direction to it; and one chord through the Earth, at $\cos\theta_z = -0.64$. Secret interactions and the dark portal deplete the flux in the Universe. For $L_e - L_\mu$, the potential that sets the flavor is that of the Milky Way with $g' = 10^{-21}$ and that of the Sun with $g' = 10^{-24}$. Inside the Earth, nothing changes at this energy. Standard absorption in the Earth is left out here, since it enters through the detector responses (Sec.~\ref{sec:data}).}
 \label{fig:species}
\end{figure*}

Figure~\ref{fig:potential} illustrates the potential of $L_e - L_\mu$ along the trip, divided by the oscillation term, $\Delta m^2_{21}/[2E(1+z)]$.
Its columns are the stages of \figu{schematic}, along the paths of \figu{species}.
Where the ratio exceeds 1, the potential starts to set the flavor.
Since the potential grows as $g'^2$, where this happens depends on the coupling.
For the coupling of the example of \figu{secondaries}, this happens inside the Milky Way.
For a coupling a thousand times smaller, which present data allow, it happens only near the Sun.
At the detector, the potential that the earlier estimate~\cite{Agarwalla:2023sng} used exceeds that in the Universe and the Milky Way by many orders of magnitude.

Figure~\ref{fig:species} shows the flux of each of the six species, the three flavors of neutrinos and of antineutrinos, along the whole trip, for the same examples at an observed energy of 500~TeV, from sources in a shell at $z = 1.8$--$2.2$.
Its columns match the panels of \figu{schematic}: the Universe, a line of sight across the Milky Way, a path past the Sun, and a chord through the Earth.
For $L_e - L_\mu$, decays in the Universe leave the flux mostly in $\nu_1$ and $\bar\nu_1$.
The potential of the Milky Way then turns these into $\nu_\mu$ and $\bar\nu_e$ and opens decays of neutrinos into antineutrinos.

\begin{figure*}[t!]
 \centering
 \includegraphics[width=\textwidth]{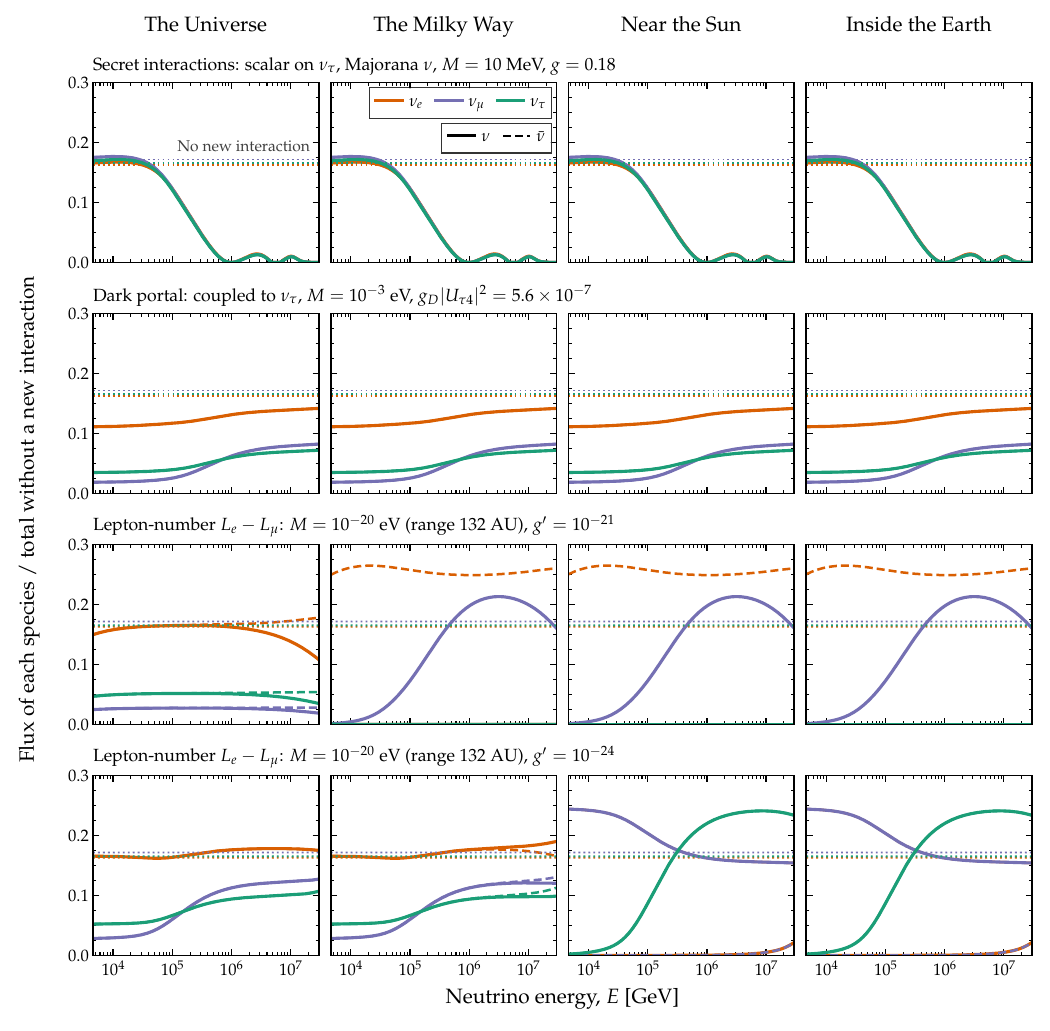}
 \caption{\textbf{\textit{Energy spectrum of each flavor at the end of each stage of the trip, for the cases of \figu{species}.}} The sources are those of \figu{ingredients} and the stages those of \figu{species}. Secret interactions and the dark portal change the spectra only in the Universe. For $L_e - L_\mu$ with $g' = 10^{-21}$, the potential of the Milky Way sets the flavor and opens decays that remove $\nu_\mu$ at low energies. With $g' = 10^{-24}$, the potential of the Sun sets the flavor. Standard absorption in the Earth is left out here, since it enters through the detector responses (Sec.~\ref{sec:data}). See Sec.~\ref{sec:trip} for details.}
 \label{fig:stops}
\end{figure*}

Figure~\ref{fig:stops} shows the energy spectrum of each flavor at the end of each stage, for the same four cases, now with sources at all redshifts.
For secret interactions and the dark portal, the spectra change only during extragalactic propagation.
For $L_e - L_\mu$ with $g' = 10^{-21}$, the decays that the potential of the Milky Way opens remove fewer $\nu_\mu$ at high energies, where time dilation slows the decays.
With $g' = 10^{-24}$, the potential of the Sun raises the share of $\nu_\tau$ at high energies and lowers it at low ones.
After the stage where each case acts, the spectra change by at most about 0.1\% of the flux without a new interaction.

\begin{figure*}[t!]
 \centering
 \includegraphics[width=\textwidth]{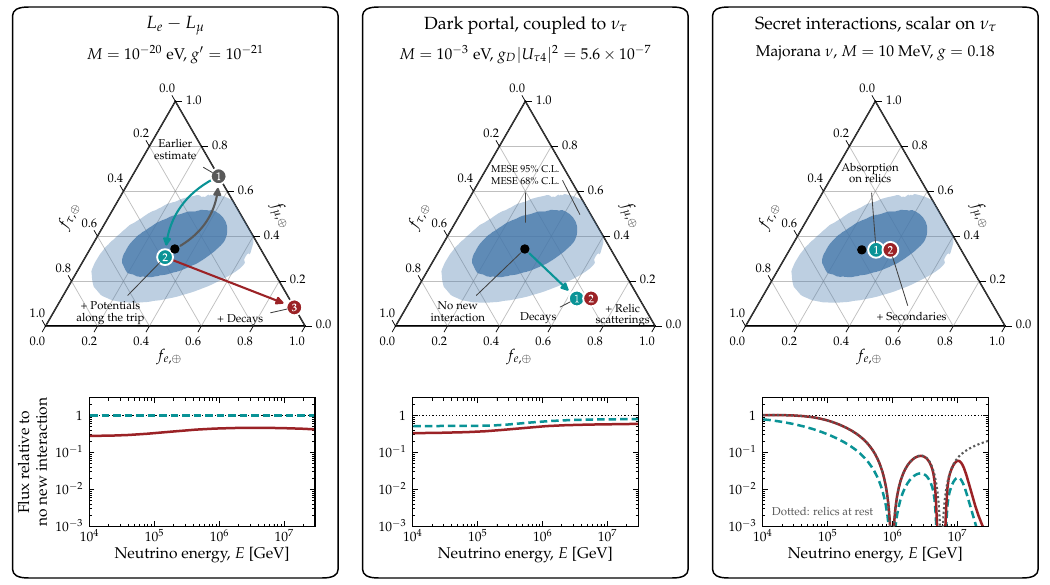}
 \caption{\textbf{\textit{What each ingredient of our calculation does to the flavor composition and the flux at Earth.}} The examples of \figu{secondaries}, each disfavored at 95\%~C.L.\ by our joint fit to IceCube's flavor composition and spectrum. Each numbered point, and the line of its color below, adds one ingredient to those before it. \textit{Top:} the flavor composition of \equ{f_bar}, against IceCube's measurement with MESE events~\cite{IceCube:2025ole}. Points that would overlap are drawn side by side. \textit{Bottom:} the flux of all flavors; intermediate steps are dashed. The gray dotted line takes the relics to be at rest, as \Refs~\cite{Bustamante:2020mep, Esteban:2021tub} did. Only extragalactic sources are included, with the flavor composition of pion decay and the spectrum of \equ{bpl} for $\gamma = 2.74$ and $\gamma_{\rm low} = 1.31$; the neutrino masses are in normal ordering, with the lightest at $10^{-6}$~eV. In that fit, the flavor composition disfavors $L_e - L_\mu$ and the dark portal. The spectrum disfavors secret interactions. See Sec.~\ref{sec:effects} for details.}
 \label{fig:ingredients}
\end{figure*}

Figure~\ref{fig:ingredients} shows the flavor composition and the flux at Earth for the same examples, as we add the ingredients of our calculation one at a time.
The composition is the one that IceCube measured with its medium-energy starting events (MESE)~\cite{IceCube:2025ole}.
We compute it as the constant composition that splits the MESE events among the flavors in the same proportions as our flux does,
\begin{equation}
 \label{equ:f_bar}
 \bar f_{\alpha,\oplus} \propto \frac{\int dE\, A_\alpha \Phi_\alpha}{\int dE\, A_\alpha \Phi} \;,
\end{equation}
with $\sum_\alpha \bar f_{\alpha,\oplus} = 1$, where the integrals run over 5~TeV--10~PeV, $\Phi_\alpha$ is our flux of $\nu_\alpha + \bar\nu_\alpha$ at Earth, $\Phi = \sum_\beta \Phi_\beta$, and $A_\alpha$ is the MESE effective area for $\nu_\alpha$, released by IceCube.
Without a new interaction, the composition is that of \equ{f_earth}, close to equal shares for pion-decay sources.
The earlier estimate for $L_e - L_\alpha$~\cite{Agarwalla:2023sng} used \equ{f_earth} with $U$ replaced by the matrix that diagonalizes $H$, \equ{hamiltonian}, with the potential at the detector.

For $L_e - L_\mu$, the potential at the detector dominates the Hamiltonian, so its eigenstates are the flavor states.
In that estimate, the neutrinos then keep their source composition, $(1/3, 2/3, 0)$, which IceCube strongly disfavors.
In our calculation, the potential exceeds the oscillation term only inside the Milky Way (\figu{potential}), by which point the oscillations have averaged out.
There, without decays, it turns each mass state into one flavor state.
Since the three mass states arrive in nearly equal numbers, the composition stays near the standard one.
With decays, the flux arrives depleted and almost all as $\nu_e$ (point~3 in \figu{ingredients}), a composition that IceCube also disfavors.

For the dark portal, which has no potential, decays leave the flux mostly in $\nu_1$, rich in $\nu_e$, a flavor composition outside the region that IceCube allows.
Scatterings on the relic neutrinos lower the flux further.

For secret interactions, absorption removes flux mostly above about 100~TeV, above nearly all of the MESE events, so the spectrum, not the composition, disfavors this example.
Taking the relics at rest, as \Refs~\cite{Ng:2014pca, Ioka:2014kca, Bustamante:2020mep, Esteban:2021tub} did, barely changes this flux (dotted line), since the resonances fall on the slow relics $\nu_2$ and $\nu_3$.

\section{Data and statistical methods}
\label{sec:data}

\subsubsection{Data}

\tabl{data} lists the data sets used in our fits.
Present limits come from IceCube's measured flavor composition and energy spectrum.
Forecast limits come from the events that future telescopes would detect for IceCube's measured flux, without a new interaction.

\begin{figure*}[t!]
 \centering
 \includegraphics[width=\textwidth]{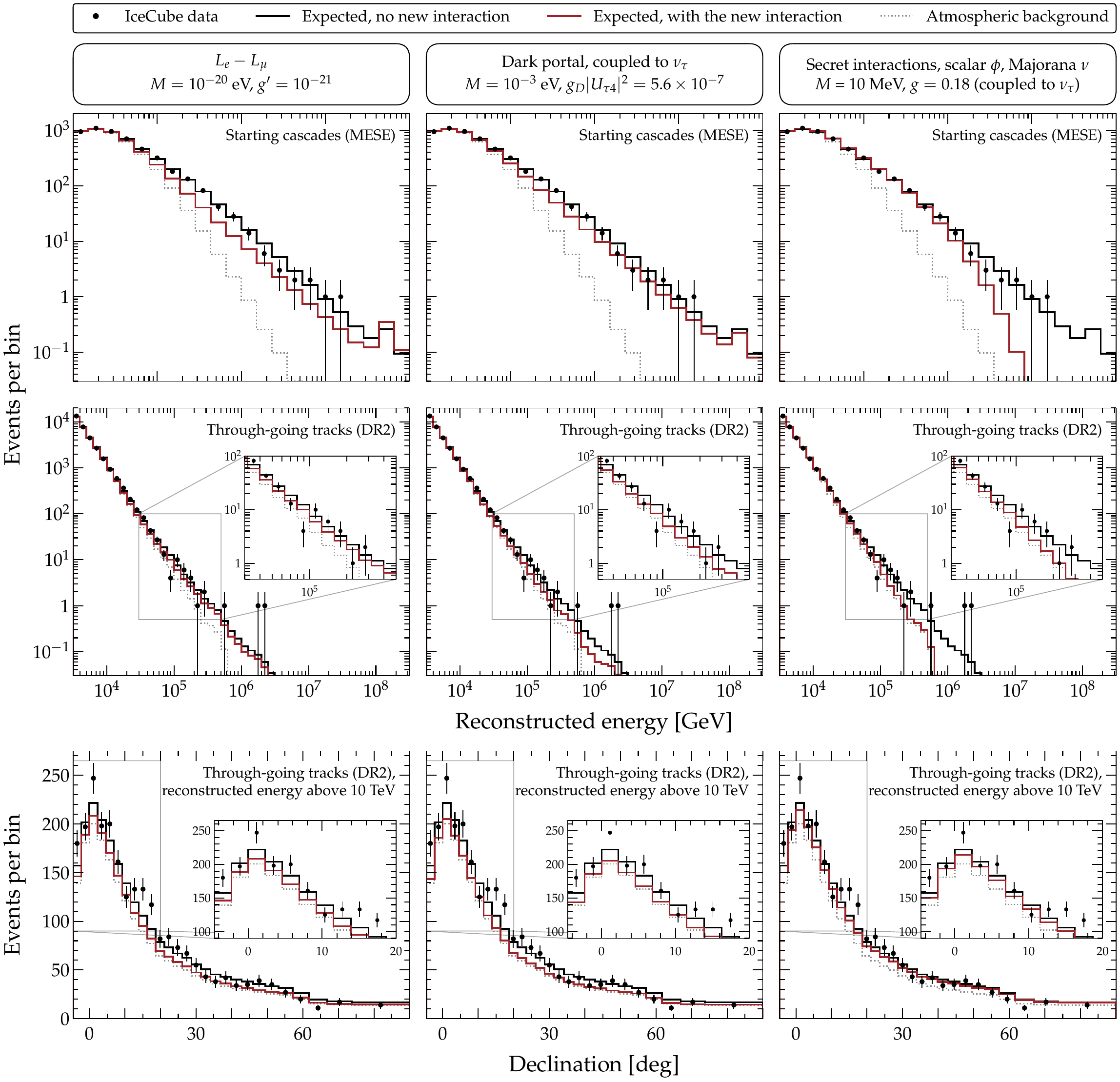}
 \caption{\textbf{\textit{IceCube's events with and without a new interaction, for the examples of \figu{secondaries}.}} Sources and backgrounds are at the best fit without one. Insets enlarge the boxes; double cascades are omitted. See Sec.~\ref{sec:data} for details.}
 \label{fig:events}
\end{figure*}

IceCube measured the flavor fractions at Earth, $(f_e, f_\mu, f_\tau)_\oplus$, with its MESE events and released their likelihood~\cite{IceCube:2025ole}.
In IceCube's fit, the flux of every flavor has the same energy spectrum, a broken power law fitted together with the fractions, so the fractions are the same at every energy.
Therefore, we evaluate the likelihood at the constant fractions $\bar f_{\alpha,\oplus}$ of \equ{f_bar}.

IceCube measured the energy spectrum with a combined fit of its contained cascades and through-going tracks~\cite{IceCube:2025ewu}.
Besides fitting \equ{bpl}, it divided the energy range into 13 segments and fit, in each segment, the normalization of a flux $\propto E^{-2}$.
IceCube's fit in segments has no separate Galactic component, so its normalizations include the Galactic neutrinos.
We compare each normalization with that of the $E^{-2}$ flux that has as many neutrinos in the segment as our extragalactic plus Galactic flux, averaged over the sky.
IceCube's normalizations come from fits to its events with its detector response, which is not public, so our comparison is approximate.
Fitting \equ{bpl} to the segments this way reproduces IceCube's own fit within about $1\sigma$.

IceCube does not publish the correlations between the flux segments, so we take them as independent of one another.
The measurements of the flavor composition and of the spectrum share events (51\% of the MESE cascades and 37\% of the MESE tracks~\cite{IceCube:2025ewu}), which the product of their likelihoods counts twice.
A joint fit would need the joint distribution of the energies and directions of the MESE events, which IceCube has not released~\cite{IceCube:2025ole}.

\subsubsection{Future telescopes}
\label{sec:telescopes}

Our forecasts combine eight neutrino telescopes: IceCube, KM3NeT/ARCA~\cite{KM3Net:2016zxf}, and Baikal-GVD~\cite{Baikal-GVD:2020irv}, which take data today, and P-ONE~\cite{P-ONE:2020ljt}, TRIDENT~\cite{TRIDENT:2022hql}, NEON~\cite{Zhang:2024slv}, HUNT~\cite{Huang:2023mzt}, and IceCube-Gen2~\cite{IceCube-Gen2:2020qha}, which are under construction or planned.
IceCube and IceCube-Gen2 use the ice at the South Pole.
The others use water, in the Mediterranean Sea (KM3NeT/ARCA), Lake Baikal (Baikal-GVD), the Pacific Ocean (P-ONE), and the South China Sea (TRIDENT, NEON, and HUNT, the last at one of its candidate sites).
Their instrumented volumes range from about 0.4~km$^3$ (P-ONE) to 34~km$^3$ (HUNT), against 1~km$^3$ for IceCube.
Each telescope takes data for ten years at full size.
Since IceCube-Gen2 contains IceCube, our combination counts IceCube twice, as if IceCube-Gen2 were built after IceCube's ten years.

Each telescope detects three kinds of events, which come from different flavors~\cite{Beacom:2003nh}: tracks, mostly from $\nu_\mu$; showers, from $\nu_e$ and $\nu_\tau$ and from the neutral-current interactions of every flavor; and double cascades, from $\nu_\tau$ only~\cite{Learned:1994wg}.
We take the response of each telescope to each kind of event from \Ref~\cite{Bustamante:2026kbl}.
For IceCube, these are its public responses, for the through-going tracks of its release IceTracks-DR2~\cite{IceCube:IceTracksDR2} and for the MESE showers and double cascades~\cite{IceCube:2025ole}.

The responses of the other telescopes are IceCube's, moved to the site of each telescope and scaled to its size.
At the South Pole, neutrinos from a given declination always arrive at the same zenith angle, which sets how much of the Earth they cross.
At any other site, that zenith angle changes over the day as the Earth turns, so the telescope's response to neutrinos from a given declination is IceCube's, averaged over the day.
Scaling multiplies the shower rates by the ratio of instrumented volumes and the track rates by the ratio of effective areas.
Wherever a collaboration has published part of a response, such as an effective area, a resolution, a selection, or a background, that part replaces IceCube's.
In our forecasts, KM3NeT/ARCA, P-ONE, and TRIDENT measure the energies of showers about three times more precisely than IceCube does today.
P-ONE, NEON, and HUNT, with no published shower selection, use that of KM3NeT/ARCA.
Reference~\cite{Bustamante:2026kbl} checks each response against the event rates and discovery potentials published by its collaboration.

\subsubsection{Expected events}

Only our forecast limits come from event counts, not our present ones.
In bin $k$ of an event sample, we expect
\begin{equation}
 \label{equ:events}
 \mu_k = T \sum_\alpha \int dE\, d\Omega\; \Phi_\alpha(E, \Omega)\, A^{(k)}_\alpha(E, \Omega) + \mu^{\rm bkg}_k \;,
\end{equation}
where $T$ is the exposure time, $\Phi_\alpha$ is the flux of flavor $\alpha$ at the detector, from direction $\Omega$, $A^{(k)}_\alpha$ is the effective area that leads into bin $k$, and $\mu^{\rm bkg}_k$ counts the background of atmospheric neutrinos and muons.
The flux depends on direction, through the crossing of the Earth and the Milky Way, so we compute it in 20 bands of declination of equal solid angle.

\smallskip
\textit{Forecasts.}---The responses of Sec.~\ref{sec:telescopes} give the events of neutrinos from a given declination.
We sum them over our declination bands, weighted by their solid angle.
We bin the tracks in declination and reconstructed energy, and the showers and double cascades in reconstructed energy only.
With $n_k$ the events expected in bin $k$ without a new interaction, the likelihood is Poisson,
\begin{equation}
 \label{equ:likelihood}
 -2\ln\mathcal{L} = 2 \sum_k \left[ \mu_k - n_k + n_k \ln\frac{n_k}{\mu_k} \right] \;.
\end{equation}

We use the flux computed at the South Pole for every telescope (Appendix~\ref{app:transport}).

\smallskip
\textit{Present IceCube events.}---To show how each new interaction would change the events that IceCube detects, we compute \equ{events} for two of its samples, the MESE events and the through-going muon tracks.
We use its public releases: the MESE effective areas per flavor, with IceCube's energy resolution~\cite{Bustamante:2026kbl}, and, for 11.6~yr of tracks from IceTracks-DR2~\cite{IceCube:IceTracksDR2}, their effective areas and the spread of reconstructed energy and direction.

Figure~\ref{fig:events} shows these events for the examples of \figu{secondaries}, with and without the new interaction: starting cascades and through-going tracks versus reconstructed energy, and the tracks above 10~TeV versus declination.
We hold the sources and backgrounds at the best fit to these events without a new interaction.
Thus, the figure shows each effect against the errors of the data.
A fit would readjust the sources and absorb part of each effect.

For $L_e - L_\mu$ and the dark portal, the flux arrives mostly as $\bar\nu_e$ and as $\nu_1$, respectively (\figu{species}).
Both contain little $\nu_\mu$.
They remove most of the astrophysical tracks, which $\nu_\mu$ produce, and part of the astrophysical cascades.
Secret interactions remove events at high energies, while the neutrinos that absorption returns add a few at lower energies.
The tracks' directions add information, since the background and the effect change with declination.

\subsubsection{The flux in the fits}

\tabl{params} lists the parameters of the fits: the mass and the coupling of the mediator, which we scan, and every other parameter, over which we profile, with its range or prior.
The astrophysical flux is the broken power law of \equ{bpl}, with a free normalization and free spectral indices above and below a break fixed at 24.5~TeV, where IceCube's fit places it~\cite{IceCube:2025tgp, IceCube:2025ewu}.
We assume source spectra no steeper than $E^{-3}$ above the break (\tabl{params}).
The Galactic component~\cite{Schwefer:2022zly} has a normalization with a Gaussian prior centered on that fitted by IceCube~\cite{IceCube:2026plr}.

We run every fit twice: once with the source flavor composition fixed to that of pion decay, $(1/3, 2/3, 0)_{\rm S}$, and once with it fitted, with free fractions of $\nu_e$ at the extragalactic and the Galactic sources~\cite{Bustamante:2026knw} and no $\nu_\tau$.
The production mechanism is unknown, so the flavor composition at the sources can only be inferred from the one measured at Earth~\cite{Bustamante:2019sdb}.
That composition already includes the effect of any new interaction, which the inference would assign to the sources.
Our limit figures show the fits with the composition fitted.
Appendix~\ref{app:params} compares the two for $L_e - L_\mu$.
The limits for pion-decay sources are in \Ref~\cite{NuNewInteractionsCosmicRepo}.

The lightest neutrino mass varies, in normal ordering, with a prior from cosmology on the sum of the masses~\cite{Planck:2018vyg}.
We fix the mixing parameters to the best fit of NuFIT~6.1~\cite{Esteban:2024eli, NuFIT61}, from experiments below 1~TeV, and assume that they do not change up to the energies of our neutrinos.
Present flavor measurements by IceCube cannot yet test this assumption~\cite{Bustamante:2026aur, Bustamante:2026zst}.
Letting the mixing parameters vary within their present uncertainties barely changes the limits: where we computed it, the shift was about 3\% in coupling.
For the future telescopes, the effect would be smaller still: by the time they take data, oscillation experiments now running or being built are expected to have narrowed these uncertainties~\cite{Song:2020nfh}.

\subsubsection{Backgrounds and detector systematics}

The spectrum and flavor measurements already account for their backgrounds, so we model backgrounds only for the event samples of our forecasts.
We do not let a new interaction act on atmospheric neutrinos.

For the future telescopes, the backgrounds and their uncertainties are those of the detector models~\cite{Bustamante:2026kbl}.
For the atmospheric neutrinos, these models follow IceCube's joint analysis of tracks and cascades~\cite{IceCube:2025ewu}.
\tabl{nuisances} lists their parameters and priors.

For IceCube's through-going tracks, the background is atmospheric neutrinos, conventional and prompt, which we compute with MCEq~\cite{Fedynitch:2015zma}, using the hadronic interaction model SIBYLL-2.3d~\cite{Riehn:2019jet} and the cosmic-ray flux H3a~\cite{Gaisser:2011klf}.
For the MESE events, we take the atmospheric neutrinos and muons of their data release.

\subsubsection{Computing limits}
\label{sec:limits}

We adopt a frequentist approach.
Because present data show no significant preference for a new interaction (Appendix~\ref{app:preference}), we set upper limits on the coupling of each mediator, as a function of its mass.
At each mediator mass $M$ and coupling $g$, we minimize
\begin{equation}
 \label{equ:chi2}
 \begin{aligned}
 \chi^2(M, g, \boldsymbol{\theta}) = \; & \chi^2_{\rm data}(M, g, \boldsymbol{\theta}) + \left( \frac{N_{\rm G} - \bar N_{\rm G}}{\sigma_{\rm G}} \right)^2 \\
 & + \left( \frac{\Sigma m_\nu}{\sigma_\Sigma} \right)^2 + \sum_p \left( \frac{\vartheta_p - \bar\vartheta_p}{\sigma_p} \right)^2
 \end{aligned}
\end{equation}
over $\boldsymbol{\theta}$, which holds every other parameter of \tabl{params} and, for the forecasts, those of \tabl{nuisances}.

For present data, $\chi^2_{\rm data}$ is the sum of a flavor term, ${-2\ln(\mathcal{L}_{\rm IC}/\mathcal{L}_{\rm IC}^{\rm max})}$, and a spectrum term, ${\sum_s [(\Phi_s - \hat\Phi_s)/\sigma_s]^2}$.
In the flavor term, $\mathcal{L}_{\rm IC}$ is IceCube's likelihood of the flavor composition, evaluated at $\bar f_{\alpha,\oplus}$, with maximum $\mathcal{L}_{\rm IC}^{\rm max}$.
In the spectrum term, $\Phi_s$ and $\hat\Phi_s$ are our normalization and IceCube's in energy segment $s$.
The uncertainty $\sigma_s$ is IceCube's upper error if $\Phi_s > \hat\Phi_s$ and its lower error otherwise.
For the forecasts, $\chi^2_{\rm data}$ is \equ{likelihood}, with $k$ running over the bins of all telescopes.
The other terms are the priors of Tables~\ref{tab:params} and \ref{tab:nuisances}: on the normalization of the Galactic component, $N_{\rm G}$, with center $\bar N_{\rm G}$ and width $\sigma_{\rm G}$; on the sum of the neutrino masses, $\Sigma m_\nu$, with width $\sigma_\Sigma$; and, in the forecasts only, on each detector or background parameter $\vartheta_p$ with a Gaussian prior, with center $\bar\vartheta_p$ and width $\sigma_p$.

We then compare the minimum of $\chi^2$ over $\boldsymbol{\theta}$ with its minimum over $g$ as well,
\begin{equation}
 \label{equ:dchi2}
 \Delta\chi^2(M, g) = \min_{\boldsymbol{\theta}} \chi^2(M, g, \boldsymbol{\theta}) - \min_{g, \boldsymbol{\theta}} \chi^2(M, g, \boldsymbol{\theta}) \;.
\end{equation}
To set upper limits, we follow \Ref~\cite{Cowan:2010js} and test each coupling with a one-sided statistic, zero at couplings below the best-fit one, $\hat g$:
\begin{equation}
 \label{equ:q_limit}
 q(M, g) =
 \begin{cases}
 \Delta\chi^2(M, g) \;, & g \geq \hat g \;, \\
 0 \;, & g < \hat g \;.
 \end{cases}
\end{equation}
At each mass, the upper limit is the coupling where $q = 3.84$, the one-parameter 95\%~C.L.\ threshold from Wilks' theorem~\cite{Wilks:1938dza}.
As $q$ is one-sided, this gives an upper limit at 97.5\%~C.L., so the 95\% that we quote is conservative~\cite{Cowan:2010js}.
Appendix~\ref{app:coverage} tests this threshold with pseudo-experiments.
To test for a new interaction, we use the discovery test statistic~\cite{Cowan:2010js}, $q_0 = \Delta\chi^2(M, 0)$, with local significance $Z \simeq \sqrt{q_0}$ (Appendix~\ref{app:preference}).

We do not use the region beyond perturbative unitarity (Sec.~\ref{sec:models}).
For the vector mediators of the dark portal and of secret interactions, we also leave out the band from $g_D |U_{\alpha 4}|^2/M$ or $g/M = 10^{-2}$~eV$^{-1}$, respectively, up to that region.
In this band, the scatterings of the longitudinal mode, which we do not include (\tabl{terms}), would remove a growing part of the flux.
For the scalar of secret interactions below 1~keV, we leave out the region, at large $g/M$, where the field that the relics source shifts the squared neutrino masses by more than $10^{-3}\,\Delta m^2_{21}$.

With the source flavor composition fitted, the fits for ultralight mediators also exclude a thin band, about half a decade wide, along the lower edge of the region that pion-decay sources exclude.
The band is long only in the forecasts for the dark portal coupled to $\nu_\mu$.
On it, the flavor composition at Earth changes with energy, which no source composition fixed in energy can follow, so we leave the band out of the figures.

For the forecasts, the data are the events expected at IceCube's fit without a new interaction, the Asimov data set~\cite{Cowan:2010js}, so the forecast limits are the median ones.

\section{Results}
\label{sec:results}

\begin{figure*}[t!]
 \centering
 \includegraphics[width=\textwidth]{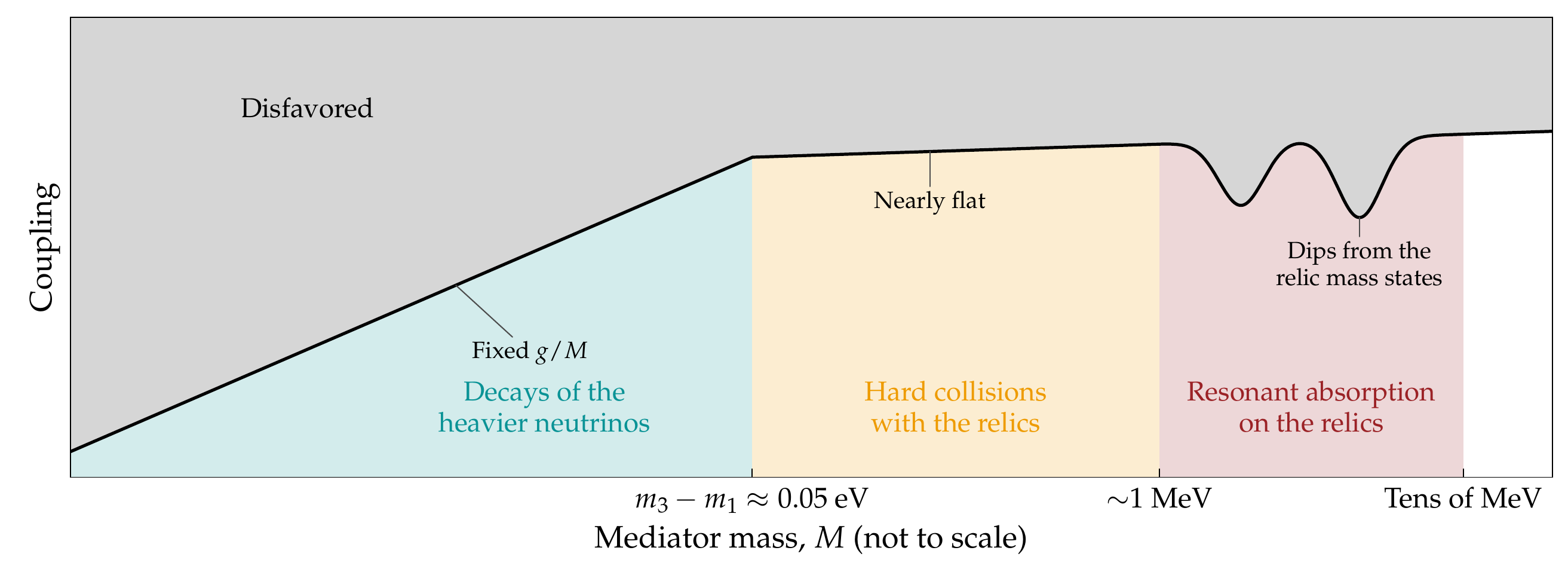}
 \caption{\textbf{\textit{Which process sets our limits at each mediator mass, in a sketch.}} The mass axis is not to scale, and the curve shows features common to our models rather than any one limit. The scalar of secret interactions, which has no longitudinal mode, lacks the slope at low masses, where its limit depends on the coupling alone. Above $m_3 - m_1$, neutrinos cannot decay in vacuum. For $L_e - L_\alpha$, the potential inside the Earth opens decays that strengthen the limits up to eV masses. Between the dips, hard collisions set the limits. See Sec.~\ref{sec:setlimits} for details.}
 \label{fig:regimes}
\end{figure*}

\begin{figure*}[t!]
 \centering
 \includegraphics[width=\textwidth]{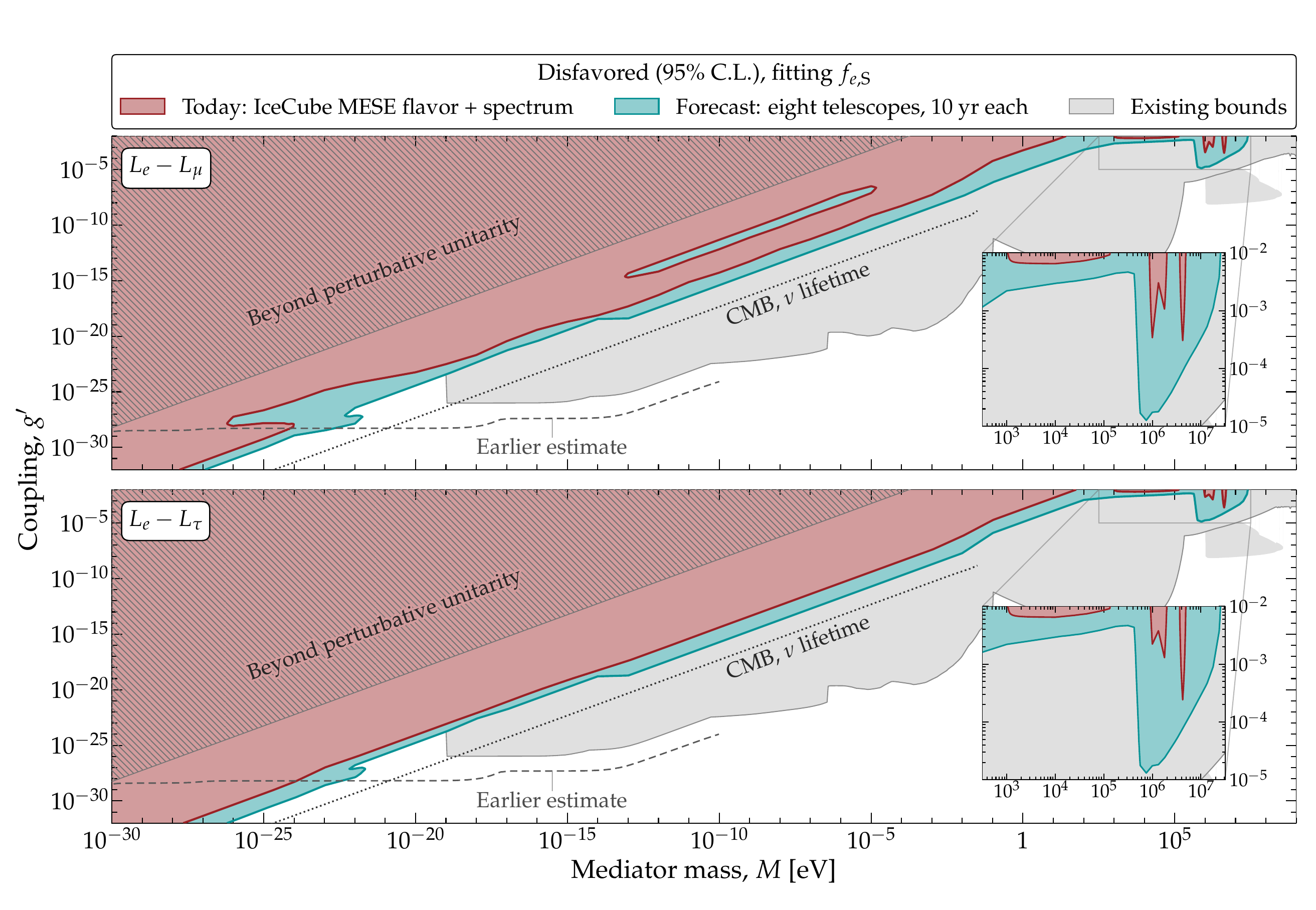}
 \caption{\textbf{\textit{Limits on the coupling of the $L_e - L_\mu$ and $L_e - L_\tau$ gauge bosons, versus their mass.}} The insets enlarge the MeV masses, where absorption on the relics shapes the limits. Each existing bound is at the confidence level of its source, listed in \tabl{bounds}. The dashed line is the earlier estimate of \Ref~\cite{Agarwalla:2023sng}, which assumed a projected IceCube flavor measurement, pion-decay sources, and the detector's potential along the whole trip (Sec.~\ref{sec:earlier}). The CMB bound on the neutrino lifetime excludes the couplings above the dotted line if the relic neutrinos are present at recombination; the region beyond perturbative unitarity, where we make no claim, is hatched (Sec.~\ref{sec:models}). Below about $10^{-24}$~eV for $L_e - L_\mu$ and $10^{-19}$~eV for $L_e - L_\tau$, present limits are below the gray bounds, but not below the CMB bound. See Sec.~\ref{sec:results} for details.}
 \label{fig:lelalpha}
\end{figure*}

\subsubsection{Which processes set the limits}
\label{sec:setlimits}

Figure~\ref{fig:regimes} sketches which process sets our limits at each mediator mass.
In vacuum, $\nu_i$ decays into $\nu_j$ and the mediator only if $M < m_i - m_j$, so no neutrino decays when $M > m_3 - m_1 \approx 0.05$~eV.
Below this mass, the decays of the heavier neutrinos set the limits of $L_e - L_\alpha$, of the dark portal, and of secret interactions.
Above it, collisions with the relic neutrinos set the limits [\figu{processes}(b)--(e)].
For $L_e - L_\alpha$, the potential inside the Earth also opens decays that are closed in vacuum (Sec.~\ref{sec:sun}).
These decays strengthen the limits up to eV masses.
When coupled equally to every flavor, the secret-interaction vector and the scalar with Dirac neutrinos cause no decays, so only collisions set their limits.

Of the collisions with the relics, the scatterings with large momentum transfer and the pair production of mediators---\ie, \textit{hard} collisions---set the limits.
For the vector of secret interactions, the limits come from the $t$ and $u$ channels and pair production, not from the $s$ channel away from its resonance.
At MeV masses, resonant absorption lowers the limits in narrow dips.
Between the dips, the limits come again from the hard collisions.

\begin{figure*}[t!]
 \centering
 \includegraphics[width=\textwidth]{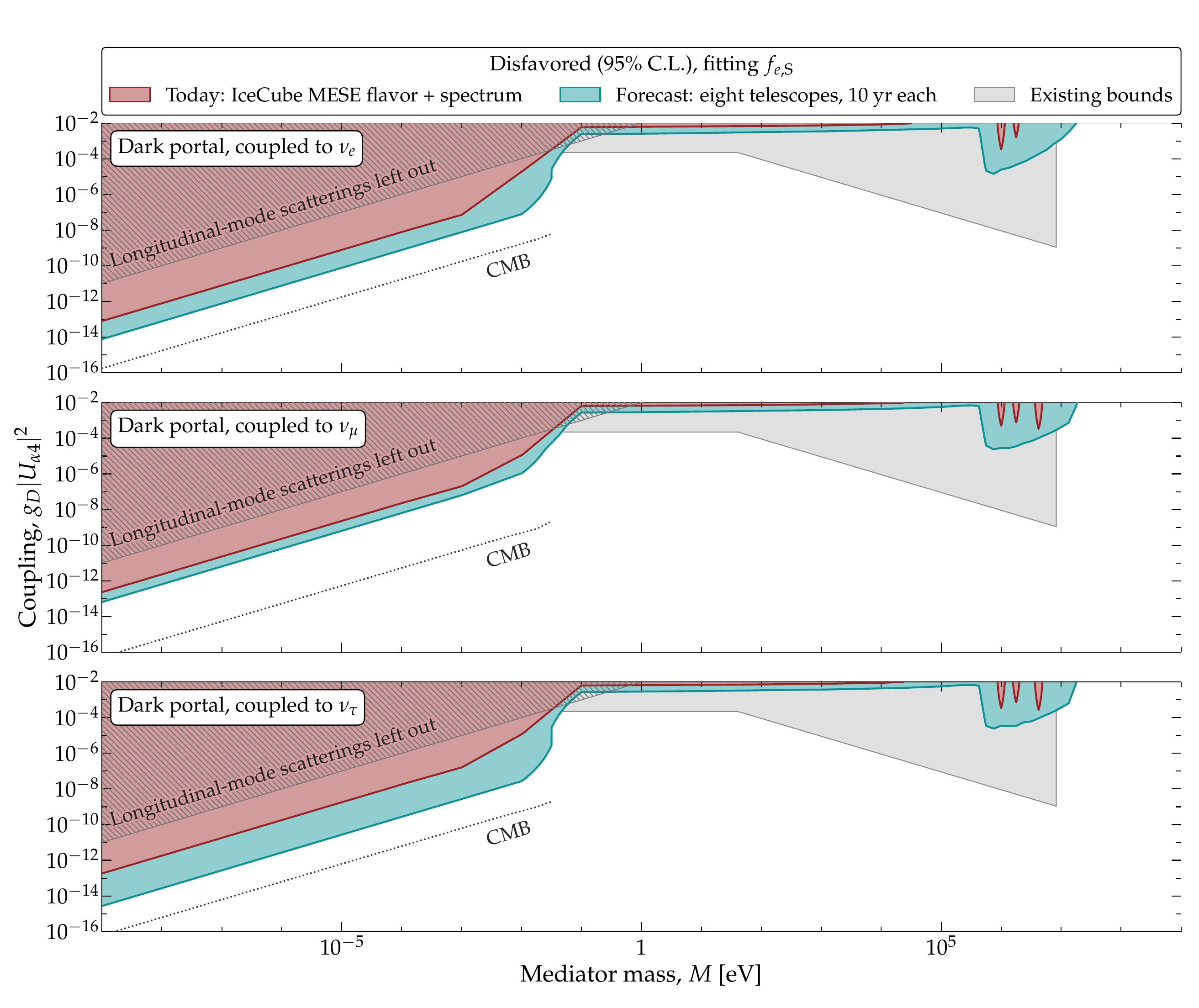}
 \caption{\textbf{\textit{Limits on $g_D |U_{\alpha 4}|^2$, the strength of the dark-portal interaction on $\nu_\alpha$, versus the mediator mass.}} We set the mixing of $Z_D$ with the $Z$ to zero (Sec.~\ref{sec:models}). The CMB bound on the neutrino lifetime excludes the couplings above the dotted line, as in \figu{lelalpha}. The hatched region, above $g_D |U_{\alpha 4}|^2/M = 10^{-2}$~eV$^{-1}$, is where we leave out the scatterings of the mediator's longitudinal mode and, higher up, where perturbative unitarity fails; we make no claim there (Sec.~\ref{sec:data}). Each existing bound is at the confidence level of its source, listed in \tabl{bounds}. See Sec.~\ref{sec:results} for details.}
 \label{fig:dp}
\end{figure*}

Figures~\ref{fig:lelalpha}--\ref{fig:si_vector} also show the median limits that \mbox{IceCube} and seven future telescopes (IceCube-Gen2~\cite{IceCube-Gen2:2020qha}, KM3NeT/ARCA~\cite{KM3Net:2016zxf}, Baikal-GVD~\cite{Baikal-GVD:2020irv}, P-ONE~\cite{P-ONE:2020ljt}, TRIDENT~\cite{TRIDENT:2022hql}, NEON~\cite{Zhang:2024slv}, and HUNT~\cite{Huang:2023mzt}) would set after ten years each, if there is no new interaction (Sec.~\ref{sec:data}).
Together, these telescopes would detect about 30 times as many astrophysical neutrinos as IceCube alone (\tabl{data}) and lower the disfavored couplings by a factor of 2 to 70, as a median over the masses of each model.
Where the hard collisions set the limits, the gain is small, since their rate grows as $g^4$: measuring the flux ten times more precisely lowers the coupling by a factor of only 1.8.
At the resonances, the couplings fall by up to about three orders of magnitude.

Figures~\ref{fig:lelalpha}--\ref{fig:si_vector} show, in gray, the envelope of the existing laboratory, astrophysical, and cosmological bounds, with the CMB bound on the neutrino lifetime dotted.
Appendix~\ref{app:bounds} shows each of them separately.

\subsubsection{\texorpdfstring{$L_e - L_\mu$ and $L_e - L_\tau$}{Le - Lmu and Le - Ltau}}
\label{sec:lelalpha}

Figure~\ref{fig:lelalpha} shows the present and forecast limits on the couplings of $L_e - L_\mu$ and $L_e - L_\tau$, with the flavor composition at the sources fitted.
Up to $M \sim 10^{-2}$~eV, the edges of the regions follow constant $g'/M$, as does the rate of the decays that set them (Sec.~\ref{sec:models}).
From $10^{-22}$ to $10^{-14}$~eV, the decays from the Sun on set the present limits on $L_e - L_\mu$, since the potentials of the Sun and the Earth speed these decays up (Sec.~\ref{sec:sun}).
These potentials grow as $g'^2$, so the edge of the present region there departs from constant $g'/M$.
Without the decays, the couplings along these edges would not be disfavored (\figu{ingredients}), except at the lightest masses, where scatterings on the relic neutrinos also reduce the flux.
For $L_e - L_\mu$, as $g'/M$ grows, the decays shift the flavor composition at Earth from rich in $\nu_e$ to nearly free of $\nu_\tau$.
In between, it crosses the region that IceCube's flavor measurement allows, so a thin band of couplings remains allowed today.
The future telescopes, which would measure the flavor composition more precisely, would disfavor it.

\textbf{At every mass, an existing limit~\cite{Bauer:2018onh, Dror:2020fbh, Coloma:2020gfv, Garg:2026gwx, Cardenas:2026vop, Baryakhtar:2017ngi, Chen:2022idm} is stronger than ours, both present and forecast.}
The earlier estimate of \Ref~\cite{Agarwalla:2023sng}, included in \figu{lelalpha}, reached lower couplings than every existing bound, the CMB one included, from about $10^{-21}$ to $10^{-10}$~eV.
With the whole trip computed, no such range of masses remains (Sec.~\ref{sec:earlier}), even if the source composition is known (Appendix~\ref{app:params}).

\subsubsection{Dark neutrino portal}

Figure~\ref{fig:dp} shows the limits on $g_D |U_{\alpha 4}|^2$, the strength of the dark-portal interaction on $\nu_\alpha$ [\equ{g_dp}], for a mediator coupled to each flavor.
As for $L_e - L_\alpha$, at the lightest masses, the decays through the longitudinal mode set the limits, so their lower edge follows a fixed $g_D |U_{\alpha 4}|^2/M$.
These decays turn the flux into mostly $\nu_1$, whose flavor composition IceCube disfavors (Sec.~\ref{sec:effects}).
Above $m_3 - m_1$, the hard collisions that set the limits (Sec.~\ref{sec:setlimits}) transfer momenta much larger than $M$.
As a result, the limits barely change with $M$ up to the MeV range, where resonant absorption makes dips.

Wherever a decay is possible, the CMB bound on the neutrino lifetime~\cite{Chen:2022idm} is far stronger than our limits.
It tests the same decays in the relic neutrinos before recombination.
Their energies are more than $10^{10}$ times smaller than those of high-energy astrophysical neutrinos, so time dilation slows their decays far less.

\begin{figure*}[p]
 \centering
 \includegraphics[width=\textwidth]{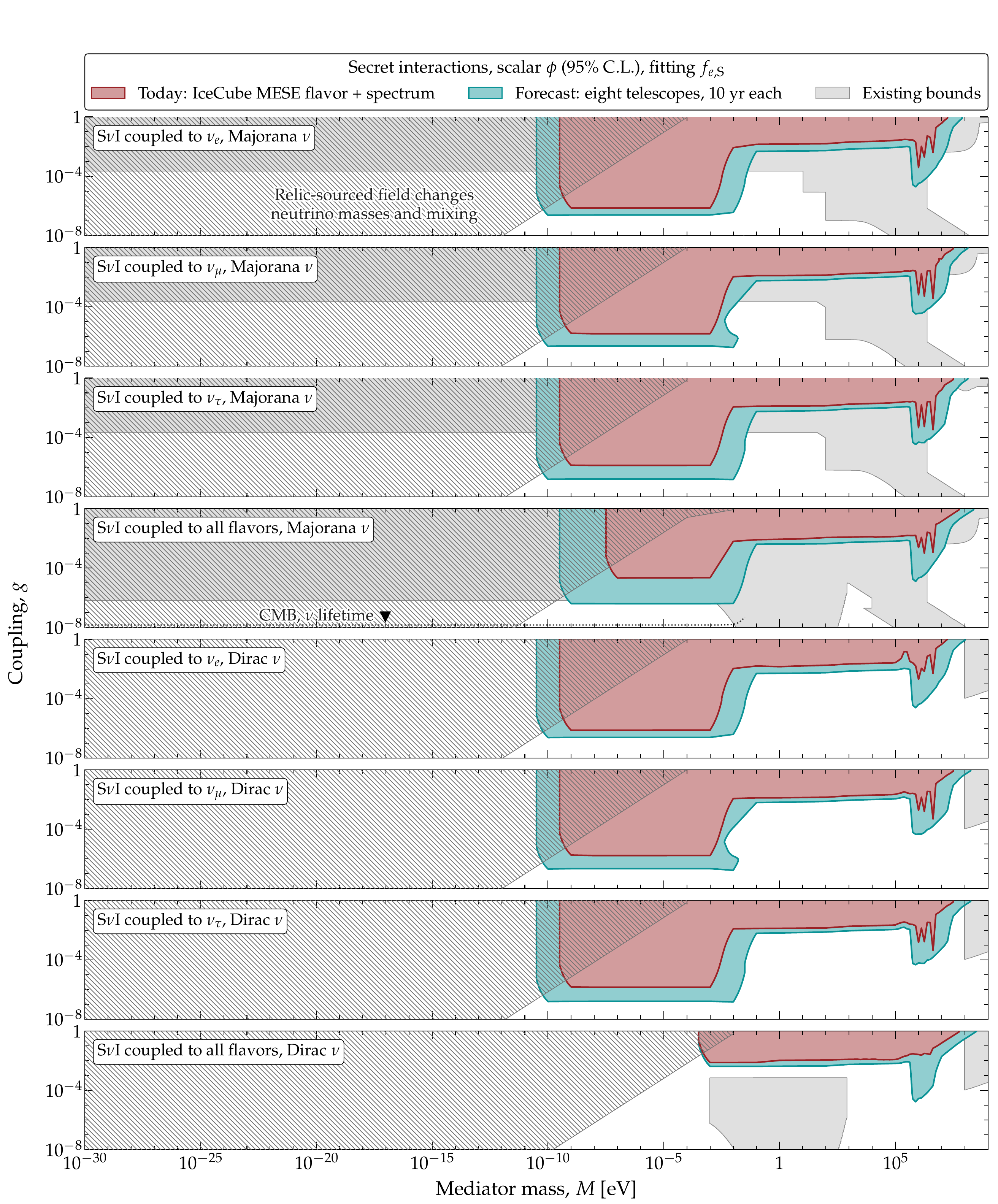}
 \caption{\textbf{\textit{Limits on secret neutrino interactions (S$\nu$I) with a scalar mediator, versus its mass.}} In the hatched region, the field that the relics source shifts the squared neutrino masses by more than $10^{-3}\,\Delta m^2_{21}$. We do not model this field, so we make no claim there (Sec.~\ref{sec:data}). Each existing bound is at the confidence level of its source, listed in \tabl{bounds}. For a coupling to one flavor, the CMB bound on the neutrino lifetime lies below the couplings shown. For a coupling to all flavors with Majorana neutrinos, it is the dotted line, as in \figu{lelalpha}. With Dirac neutrinos and a coupling to all flavors, the scalar causes no decays, so we find no limit at light masses. See Sec.~\ref{sec:results} for details.}
 \label{fig:si}
\end{figure*}
\begin{figure*}[p]
 \centering
 \includegraphics[width=\textwidth]{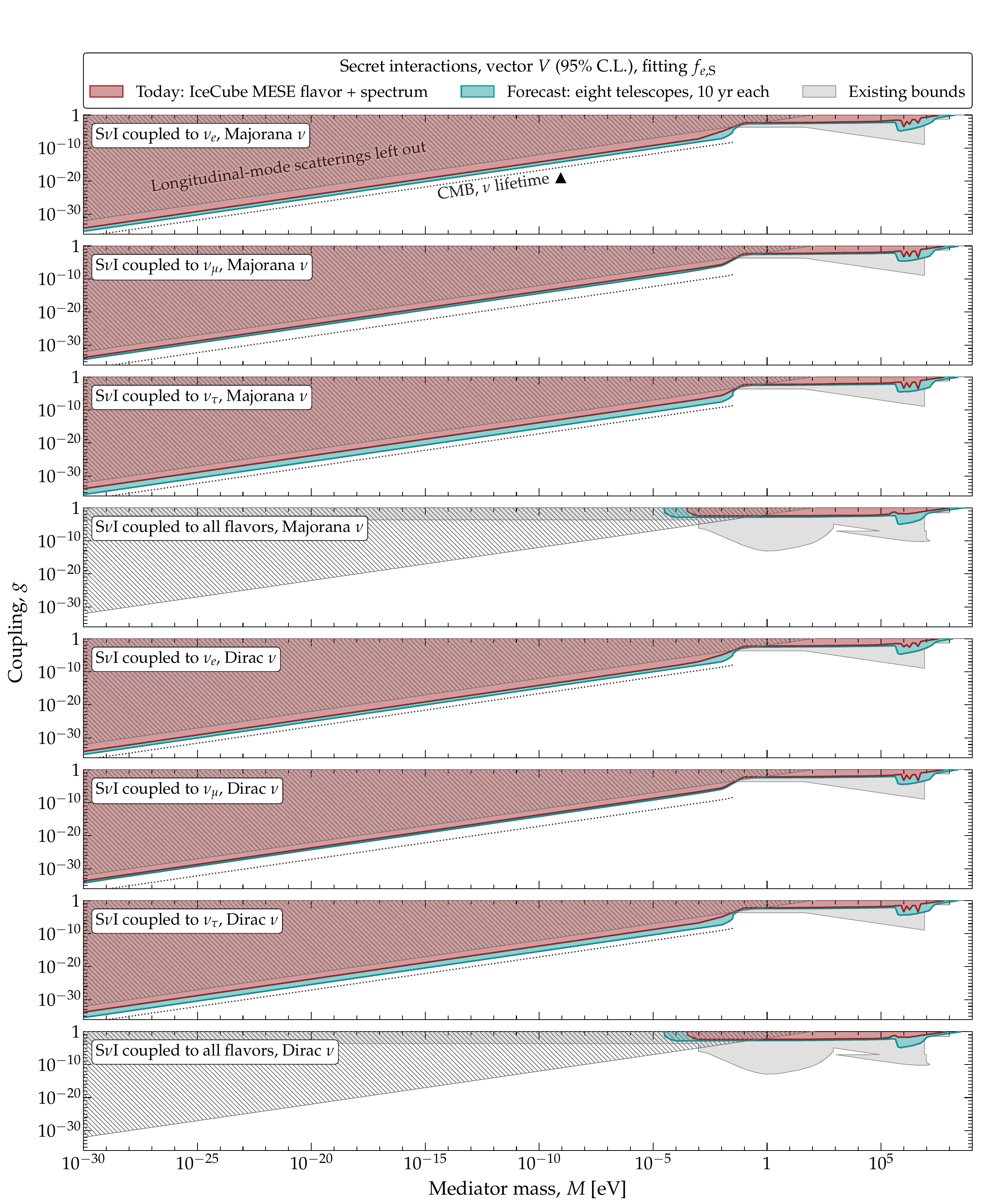}
 \caption{\textbf{\textit{Limits on secret neutrino interactions (S$\nu$I) with a vector mediator, versus its mass.}} The hatched region, above $g/M = 10^{-2}$~eV$^{-1}$, is where we leave out the scatterings of its longitudinal mode and, higher up, where perturbative unitarity fails; we make no claim there (Sec.~\ref{sec:data}). The dotted lines are the CMB bound on the neutrino lifetime, as in \figu{lelalpha}. Coupled to all flavors, the vector causes no decays, so we find no limit at light masses. Each existing bound is at the confidence level of its source, listed in \tabl{bounds}. See Sec.~\ref{sec:results} for details.}
 \label{fig:si_vector}
\end{figure*}

\subsubsection{Secret neutrino interactions}

Figures~\ref{fig:si} and~\ref{fig:si_vector} show the limits on secret interactions with a scalar and a vector mediator, with Majorana or Dirac neutrinos, coupled to one flavor or to all of them.
For a vector coupled to one flavor, the decays through the longitudinal mode, whose coupling grows as $g\,m_\nu/M$ [\equ{goldstone}], set the limits at light masses, so their edge follows a fixed $g/M$.
A scalar has no longitudinal mode, so the decays it causes when coupled to one flavor do not depend on $M$, which makes its limits horizontal.

For the vector mediator, and for the scalar mediator with Dirac neutrinos, the mass states couple through $U^\dagger G U$ (Appendix~\ref{app:vertices}).
A flavor-universal coupling, $G = g\,\mathbf{1}$, stays $g\,\mathbf{1}$ in the mass basis, since $U$ is unitary, so it causes no decays.
As a result, these models have no limit at light masses.
With Majorana neutrinos, the scalar mediator couples instead through $U^T G U = g\,U^T U$, which is not diagonal for a complex $U$, so neutrinos still decay. These decays and their limits depend on the CP-violation phase, fixed at its best fit (\tabl{params}).

As for $L_e - L_\alpha$ and the dark portal, an existing bound is stronger than our limits at almost every mass.
One exception is the scalar mediator with Majorana neutrinos coupled to $\nu_\tau$, for which laboratory bounds are weakest~\cite{Blinov:2019gcj}, or to all flavors.
For these scalars, our limits reach lower couplings than the laboratory and astrophysical bounds from 1~keV to about 1~MeV, and in some of the dips up to a few MeV.
Above 1~MeV, between the dips, a fit to the KM3NeT event KM3-230213A and to IceCube's starting tracks is stronger for $\nu_\tau$~\cite{He:2025bex}.
In a standard cosmology, these scalars are excluded below 2.3~MeV by Big-Bang nucleosynthesis~\cite{Blinov:2019gcj}.
\textbf{In that cosmology, the dip at 4.2~MeV is the one case where our limits go beyond every existing bound: for the scalar mediator with Majorana neutrinos coupled to $\nu_\mu$, $\nu_\tau$, or all flavors.}
The future telescopes would widen this range: their forecasts go beyond every existing bound from about 2.4~MeV up to 10--40~MeV, depending on the flavor.
Between 2.3~MeV and this dip, present data prefer couplings of this scalar to one flavor that no existing bound excludes, at about $2\sigma$ (Appendix~\ref{app:preference}).
With Dirac neutrinos, the scalar would also create right-handed neutrinos in the early Universe, whose added radiation the CMB constrains.
In a standard cosmology, this bound excludes the couplings of our limits from present data at every mass (Appendix~\ref{app:bounds}).

\subsubsection{Earlier limits from neutrino propagation}
\label{sec:earlier}

For $L_e - L_\alpha$, the limits of \Ref~\cite{Agarwalla:2023sng}, shown in \figu{lelalpha}, come from an IceCube measurement of the flavor composition that was projected at the time, assuming pion-decay sources.
As a simplification, that work took the potential to be constant along the trip, equal to its value at the detector.
Above $M \sim 10^{-24}$~eV, the limits of \Ref~\cite{Agarwalla:2023sng} are up to 10 orders of magnitude more stringent than ours.
Recomputing them one ingredient at a time (Appendix~\ref{app:provenance}), we find that fitting actual IceCube data instead accounts for 1.1--1.6 of these orders of magnitude.
Following the potential along the trip then lifts the limits far above ours, near the bound of perturbative unitarity.
Adding the processes that \Ref~\cite{Agarwalla:2023sng} left out lowers them to ours.
From $10^{-22}$ to $10^{-10}$~eV, the neutrino decays set our limits.
Below $M \sim 10^{-24}$~eV, the decays and the scatterings on the relics make our limits stronger.

For the dark portal, \Ref~\cite{Jana:2026pwx} studied, for DUNE, the potential that matter sources when $Z_D$ mixes with the $Z$ boson, and showed the IceCube sensitivity of \Ref~\cite{Agarwalla:2023sng} for comparison.
We set that mixing to zero, for the reasons given in Sec.~\ref{sec:models}.
Instead, we compute the decays and the collisions with the relics that the coupling to neutrinos causes (Figs.~\ref{fig:mfp}, \ref{fig:ingredients}, and~\ref{fig:dp}).

For secret interactions, \Refs~\cite{Ng:2014pca, Ioka:2014kca, Bustamante:2020mep, Esteban:2021tub} assumed that the relic neutrinos are at rest.
Reference~\cite{Ioka:2014kca} estimated $g \lesssim 0.03$ below $M = 2$~MeV from the attenuation of IceCube's PeV events.
Below 2~MeV, our limits on $\nu_\tau$ are at most 0.028 for Majorana neutrinos and 0.036 for Dirac ones.
Reference~\cite{Bustamante:2020mep} kept only the resonant $s$ channel, for a scalar coupled equally to every flavor and a single relic mass of 0.1~eV, and fit IceCube's high-energy starting events (HESE).
Reference~\cite{Esteban:2021tub} kept every channel at lowest order, for a scalar coupled to $\nu_\tau$, with Majorana neutrinos, and fit a later HESE sample.
Ours are stronger below about 10~MeV, but not above.
References~\cite{Doring:2023vmk, Wang:2025qap} showed, for neutrinos from point sources and supernovae, that a relativistic lightest relic widens the resonance.
We include the thermal motion of all three relics, and the helicity of Dirac relics (Figs.~\ref{fig:helicity} and~\ref{fig:mean_free_paths}), for a scalar and a vector with Majorana or Dirac neutrinos, and fit IceCube's flavor composition and spectrum (\figu{si}).

\section{Summary and outlook}
\label{sec:conclusions}

Because high-energy astrophysical neutrinos reach the Earth with TeV--PeV energies after crossing distances of up to gigaparsecs, they can test new neutrino interactions that require high energies to manifest and whose effects build up over long distances.
Along the trip, a new mediator can change their flux and flavor composition through three processes: a long-range potential sourced by matter, the decays of heavier neutrinos into lighter ones, and collisions with the relic neutrinos from the early Universe.
In these collisions, the neutrinos can produce mediators with masses from keV to tens of MeV resonantly.
How a mediator changes the flux at Earth depends on where along the trip, and through which of these processes, it acts.
Earlier works on these neutrinos treated the three processes one at a time.

We have computed, for the first time, the full transport of the neutrinos through extragalactic space, the Milky Way, the neighborhood of the Sun, and the Earth, with the three processes acting together.
Our calculation covers three families of new mediators, with masses from $10^{-30}$~eV to 1~GeV: the gauge bosons of lepton-number symmetries $L_e - L_\alpha$, with $\alpha = \mu$ or $\tau$; a dark gauge boson coupled to a dark neutrino that mixes with the known ones, the dark portal; and a scalar or vector that couples to neutrinos alone, the mediator of secret interactions.
We have fit the fluxes at Earth to IceCube's measurements of the high-energy neutrino flavor composition and energy spectrum, and to detailed forecasts of ongoing and planned neutrino telescopes.

\textbf{This full transport is necessary: a simplified treatment can misplace the limits by a factor of up to $10^{10}$ in the coupling strength of the new mediators.}
For $L_e - L_\alpha$, earlier work took the potential everywhere to be the one at the detector~\cite{Bustamante:2018mzu, Agarwalla:2023sng}.
Followed along the trip, the potential becomes strong enough to change the flavor only after the oscillations have averaged out.
Since the three mass states are then nearly equally populated, the potential alone barely changes the flavor composition.
Hence, the earlier limits are too strong at most masses.
Our limits come instead from the decays, for mediators light enough to be emitted in them, and from the collisions with the relic neutrinos, for heavier ones.
At the lightest masses, the earlier limits are too weak, since that work omitted both.

Present IceCube data do not significantly favor any of the new interactions.
\textbf{Existing bounds---from astrophysics, laboratory tests, and cosmology---are stronger than ours from high-energy astrophysical neutrinos for the three families of models, at nearly every mediator mass.}
For $L_e - L_\mu$ and $L_e - L_\tau$, they are stronger at every mediator mass, contrary to earlier claims~\cite{Bustamante:2018mzu, Agarwalla:2023sng}.
\textbf{Limits from high-energy astrophysical neutrinos improve over existing ones only at a few MeV, for a scalar mediator of secret interactions with Majorana neutrinos.}

Together with IceCube, seven other neutrino telescopes (IceCube-Gen2~\cite{IceCube-Gen2:2020qha}, KM3NeT/ARCA~\cite{KM3Net:2016zxf}, Baikal-GVD~\cite{Baikal-GVD:2020irv}, P-ONE~\cite{P-ONE:2020ljt}, TRIDENT~\cite{TRIDENT:2022hql}, NEON~\cite{Zhang:2024slv}, and HUNT~\cite{Huang:2023mzt}), each taking data for ten years, would detect about 30 times as many astrophysical neutrinos as IceCube alone.
These larger samples could improve the limits by factors of 2--70, depending on the model.
Even so, the existing bounds would remain stronger than ours at most masses, except for the scalar with Majorana neutrinos from about 2.4 to 10--40~MeV and, if the sources were known to make neutrinos by pion decay, for $L_e - L_\alpha$ from $10^{-20}$ to $10^{-18}$~eV.

For mediators heavier than about 10~MeV, the new resonances lie at PeV energies and above, where IceCube detects few neutrinos.
Thus, measuring the flavor composition at even higher energies~\cite{Testagrossa:2023ukh, Coleman:2024scd, Burgos-Mondejar:2026ikk} would test these mediators better, but the flux there is unknown~\cite{Ackermann:2022rqc}.
Techniques under study that tell the flavors apart better than today could further tighten the limits that come from the flavor composition~\cite{Li:2016kra, Steuer:2017tca, Farrag:2023jut, IceCube:2025paj, Wen:2026ngx}.

As neutrino telescopes measure the flux more precisely, modeling the full transport will matter even more, for these mediators and for any other new physics that changes how neutrinos propagate.

\begin{acknowledgments}
MB is supported by {\sc Villum Fonden} under project no.~29388.
MP is supported by the Czech Science Foundation (GAČR), project no.~24-12702S.
SD is supported by the U.S. Department of Energy Grant \mbox{DE-SC-0010113}.
SKA acknowledges financial support from the Department of Atomic Energy (DAE), Government of India, under Project Identification no.~RIO~4004.
This work used the Tycho supercomputer hosted at the SCIENCE High Performance Computing Center at the University of Copenhagen.
During the preparation of this work, the authors used Claude for research assistance in code development, numerical auditing, figure preparation, and editorial revision.
All scientific judgments, validation decisions, and responsibility for the manuscript remain with the authors.
\end{acknowledgments}

\appendix

\counterwithin{figure}{section}
\counterwithin{table}{section}
\renewcommand{\theHfigure}{\thesection.\arabic{figure}}
\renewcommand{\theHtable}{\thesection.\arabic{table}}

\section{The vertices of each model}
\label{app:vertices}
We write the couplings in the basis of neutrino mass states, $\nu_i$, related to the flavor states by $\nu_\alpha = \sum_i U_{\alpha i} \nu_i$.
For the vector mediators of Eqs.~(\ref{equ:lag_le}), (\ref{equ:lag_dp}), and (\ref{equ:lag_v}), the mass states couple through the Hermitian matrix $G' = U^\dagger G U$, with $G = g' \mathbf{S}_\alpha$ for $L_e - L_\alpha$.
For a scalar and Majorana neutrinos, they couple through the complex symmetric matrix $\lambda = U^T G U$.
This matrix is real only without CP violation, so even a universal coupling has off-diagonal entries.
No rate depends on the Majorana phases.
When the scalar couples to a single flavor $\alpha$, the moduli $|\lambda_{ij}| = g\, |U_{\alpha i}| |U_{\alpha j}|$ are those of $U^\dagger G U$.
The phases of $\lambda$ then drop out.
For a scalar and Dirac neutrinos, no observable fixes the mixing of the right-handed neutrinos, so we give them that of the left-handed ones.
The coupling is then $-\phi \sum_{ij} h_{ij}\, \bar\nu_i \nu_j$, with $h = U^\dagger G U$.

We evaluate the diagrams with Majorana neutrinos by the fermion-flow rules of \Ref~\cite{Denner:1992me}.
In these diagrams, each vertex of the scalar joins two neutrinos, so the scalar absorbs a high-energy neutrino on a relic neutrino, not on a relic antineutrino [\figu{processes}(b)].
For Dirac neutrinos, the scalar changes chirality at each vertex: it connects a state that feels the weak interaction, $\nu_L$ or $\bar\nu_R$, which we call visible, with a sterile one, $\nu_R$ or $\bar\nu_L$.
Thus, part of the secondaries of each collision are sterile.
The transport tracks them separately, per mass state and energy.
A relic at rest presents both helicities to the high-energy neutrino in equal shares.
Appendix~\ref{app:thermal} treats moving relics.

The longitudinal mode of a vector mediator couples through the divergence of its current.
For Majorana neutrinos, written as left-handed Weyl fields $\chi_i$, the current $\sum_{ij} G'_{ij}\, \chi_i^\dagger \bar\sigma^\mu \chi_j$ has divergence $i \sum_{ij} G'_{ij} (m_i \chi_i \chi_j - m_j \chi_i^\dagger \chi_j^\dagger)$.
At energies far above $M$, the longitudinal mode acts as a scalar with the couplings $Y_{ij}$ of \equ{goldstone}, through the Lagrangian term $-\frac{1}{2} \sum_{ij} Y_{ij}\, \phi\, \chi_i \chi_j + {\rm h.c.}$, where $\phi$ is the longitudinal mode~\cite{Allwicher:2021rtd}.
We require the largest eigenvalue of the tree-level partial-wave matrices of these couplings, for two-fermion states with total angular momentum $J = 0$ and fermion-scalar states with $J = 1/2$, to stay below $1/2$ in magnitude~\cite{Allwicher:2021rtd}.

In the model of \Ref~\cite{Jana:2026pwx}, $Z_D$ also mixes with the $Z$ boson.
The mixing angle is at most $(v_\varphi / v_H)(M / m_Z)$, with $m_Z$ the mass of the $Z$ boson, and $v_H$ and $v_\varphi$ the vacuum expectation values of the Higgs doublet and of a second doublet with dark charge.
Because the Standard-Model fermions carry no dark charge, only the Standard-Model doublet gives the top quark its mass, $y_t v_H / \sqrt{2}$, with $y_t$ the top Yukawa coupling.
Keeping $y_t \leq \sqrt{4\pi}$ (our condition for perturbativity), with $v_H^2 + v_\varphi^2 = (246~{\rm GeV})^2$, limits $v_\varphi / v_H$ to at most 3.4.
Between $10^{-9}$~eV and 10~keV, present data could detect this mixing only if it were $10^4$--$10^{16}$ times larger than the model allows.

\section{The transport equation in full}
\label{app:transport}
This appendix gives the terms of \equ{transport} other than the sources, and the transport inside the Milky Way and through the Earth.
We write them for neutrinos.
Those for antineutrinos follow as in Sec.~\ref{sec:trip}.

\subsubsection{Absorption and its secondaries}

The rate of absorption is that of \equ{absorption} for a vector and follows from the cross sections of Appendix~\ref{app:si} for the scalar.
For a vector, the neutrinos that absorption returns into state $a$ at energy $E$ are
\begin{equation}
 \label{equ:secondaries}
 \begin{split}
 \mathcal{R}_a = \beta_a \int_E^\infty dE' \bigg[ & \frac{3E^2}{E'^3} \sum_c \Gamma^{\rm abs}_c F_c \\
 & + \frac{3(E'-E)^2}{E'^3} \sum_c \bar\Gamma^{\rm abs}_c \bar F_c \bigg]_{E'} \;,
 \end{split}
\end{equation}
where the first term comes from absorbed neutrinos and the second from absorbed antineutrinos, since each absorption gives back one neutrino and one antineutrino.
For a scalar, which decays isotropically, both secondaries follow the flat spectrum $1/E'$ instead.
The factor $\beta_a = {\rm Re}(W^\dagger G G^\dagger W)_{aa} / [{\rm Tr}(G G^\dagger) + 24\pi\Gamma_{\rm vis}/M]$, with $\Gamma_{\rm vis}$ the width of the mediator into charged leptons, is the share of the decays of the mediator that feed state $a$.
Summed over states, it is the branching ratio of the mediator into neutrinos.

\subsubsection{Scatterings on the relics}

Scatterings with small momentum transfer move neutrinos from state $a$ to state $b$ at the rate
\begin{equation}
 \label{equ:soft}
 R_{ba} = \Gamma_{\rm u}(z)\, |G_{ba}|^2\, \frac{\omega_{ab}^2}{\omega_{ab}^2 + D_{ab}^2} \;,
\end{equation}
where $G_{ba} = \langle b|G|a\rangle$ and $\omega_{ab}$ is the difference between the energies of the two states.
The damping $D_{ab}$ combines the rates at which scatterings and decays remove neutrinos from the two states.
When it exceeds $\omega_{ab}$, the last factor of \equ{soft} suppresses the rate.
The prefactor $\Gamma_{\rm u}(z) \propto n_{\rm hel} (1+z)^3 / [M^2 + m_D^2(z)]$ is proportional to the density of relics, with $n_{\rm hel}$ defined after \equ{absorption}.
It falls with the mass of the mediator, to which the gas of relics adds a screening mass, $m_D$.

\subsubsection{Energy loss to relics that change mass}

A scattering with small momentum transfer, $\nu_a \nu_r \to \nu_c \nu_s$, can leave the relic in another state, $s \neq r$.
Such a scattering is still forward, like one that leaves the relic in its state, since the relic keeps its light-cone momentum $p_r^- = E_r - p_{r\parallel}$, with $E_r$ its energy and $p_{r\parallel}$ its momentum along the beam.
Each such scattering takes the energy $\omega_{rs} = (m_s^2 - m_r^2)/(2 p_r^-)$ from the beam neutrino: it loses energy when the relic moves to a heavier state and gains it when the relic moves to a lighter one.
The rate of these scatterings contains the flux factor $p_r^-/E_r$, so the energy lost per unit time depends neither on the relic's direction nor on the energy of the beam neutrino.
Thus, a neutrino in state $a$ loses observed energy at the rate
\begin{equation}
 \label{equ:loss}
 b_a(E, z) = \frac{C(z)\, (G G^\dagger)_{aa}}{1+z} \;,
\end{equation}
with the coefficient, summed over changes of relic mass,
\begin{equation}
 \label{equ:loss_coeff}
 \begin{split}
 C(z) = \; & \frac{n_{\rm hel} (1+z)^3}{4\pi\, [M^2 + m_D^2(z)]} \\
 & \times \sum_{r \neq s} \eta_r\, |G'_{sr}|^2 \left( m_s^2 - m_r^2 \right) \left\langle \frac{1}{E_r} \right\rangle \;,
 \end{split}
\end{equation}
where $\eta_r$ is the number of relics in state $r$ relative to that at decoupling, and the brackets average over their thermal energies, at the temperature $T_{\nu,0} (1+z)\, \eta_r^{1/3}$.
Dirac relics, of speed $v_r$, couple to the vector only through their left-chiral part, so $\langle 1/E_r \rangle$ becomes $\langle (1+v_r)/(2E_r) \rangle$.

\subsubsection{Decays}

State $a$ decays at the total rate
\begin{equation}
 \label{equ:decay_loss}
 \Gamma^{\rm dec}_a(E, z) = \sum_b \int_{x_-}^{x_+} dx\, \frac{d\Gamma_{a \to b}}{dx} \;,
\end{equation}
where $b$ runs over the open daughter states, of neutrinos and antineutrinos alike, and the rates and kinematic limits are those of Appendix~\ref{app:decay}.
In vacuum, it is the sum of the rates $\Gamma_{i \to j}$ of the mass state, which fall as $m_i / [E(1+z)]$.
The daughters return to the flux as
\begin{equation}
 \label{equ:decay_gain}
 \mathcal{D}_a(E, z) = \sum_b \int_E^\infty \frac{dE'}{E'} \left. \frac{d\Gamma_{b \to a}}{dx} \right|_{x = E/E'} F_b(E') \;,
\end{equation}
where the rates vanish outside each window $x_- \leq x \leq x_+$.
For Majorana neutrinos, the daughters that flip their helicity come from antineutrinos, with $\bar F_b$ in place of $F_b$.
The mediators that these decays emit enter \equ{mediators} through $\mathcal{P}_h$, the rate at which the decays emit a mediator of helicity $h$.
Each mediator takes the energy $(1 - x) E'$ that its daughter leaves.
Each mediator that decays adds its two daughters, with the energies of Appendix~\ref{app:decay}, to $\mathcal{M}_a$ and to its counterpart for antineutrinos.

The relics decay as well.
Where they have decayed into $\nu_1$, we take them as $\nu_1$ alone, three times as many as in one state ($\eta_1 = 3$), in a Fermi--Dirac gas hotter by $3^{1/3}$ that represents the products of the decays.
Both the scatterings and the energy loss use this gas.
Other reasonable choices change our limits only near $M = 10^{-2}$~eV, where our choice gives the weaker limit.

\subsubsection{The Milky Way}

Inside the Galaxy, the number $F_a(E, \ell, \hat n)$ of neutrinos that travel toward the Sun along direction $\hat n$, at distance $\ell$ from it, evolves as
\begin{equation}
 \label{equ:galactic}
 \begin{split}
 -\frac{\partial F_a}{\partial \ell} = \; & j_a + \sum_{b \neq a} \left( R_{ab} F_b - R_{ba} F_a \right) \\
 & + \frac{\partial}{\partial E} \left( b_a F_a \right) - \Gamma^{\rm dec}_a F_a + \mathcal{D}_a \;,
 \end{split}
\end{equation}
with every rate evaluated today, in the eigenstates of the local potential.
Absorption and the decays of the mediators are negligible there (Sec.~\ref{sec:trip} and Appendix~\ref{app:decay}), so we omit them.
We take the density of the relics as the cosmological mean, neglecting their clustering in the Milky Way~\cite{Ringwald:2004np, deSalas:2017wtt, Mertsch:2019qjv}.
The Galaxy emits, per unit length,
\begin{align}
 j_a = \; & \tfrac{3}{2}\, N_{\rm G}\, I(E, \hat n) \left[ w_{\rm gas}\, q_{\rm gas}(\ell, \hat n) + (1 - w_{\rm gas})\, q_{\rm src}(\ell, \hat n) \right] \notag \\
 & \times \sum_\alpha f_{\alpha,{\rm G}}\, |\langle\nu_\alpha|a\rangle|^2 \;,
 \label{equ:emission}
\end{align}
where $I$ is the intensity per flavor, neutrinos plus antineutrinos, of the template of \Ref~\cite{Schwefer:2022zly}.
The factor $3/2$ converts it into that of neutrinos alone, of all three flavors.
Of this emission, the share $w_{\rm gas}$ comes from the gas and the rest from unresolved sources, distributed along the line of sight as $q_{\rm gas}$ and $q_{\rm src}$, each normalized to one.
The Galactic sources emit no $\nu_\tau$, so $f_{\mu,{\rm G}} = 1 - f_{e,{\rm G}}$ and $f_{\tau,{\rm G}} = 0$, with $f_{e,{\rm G}}$ their fraction of $\nu_e$.
For $M < 1$~keV, wherever the processes of \equ{galactic} act, the extragalactic flux crosses the Galaxy by this equation, without emission, along every line of sight.
We then average it within each band of declination.
At the masses and couplings we checked, the oscillations on every line of sight are at least $10^5$ times faster than the eigenstates change.

\subsubsection{The Earth}

A neutrino that reaches the detector from zenith angle $\theta_z$ crosses a chord of the Earth or, from above, only the ice over the detector.
Along each chord, we evolve the density matrix by \equ{coherent}, with the potentials of Sec.~\ref{sec:trip}.
We average the flux over the chords within each band of declination.
Where the potential is large, we integrate exactly over $\cos\theta_z$ the terms that oscillate rapidly from one chord to the next.

Where the flux arrives as a mixture of mass states, as for the dark portal, secret interactions, and $L_e - L_\alpha$ above 1~keV, we neglect the charged-current potential of the Standard Model, which changes the flavor share of a mass state by at most $3.3 \times 10^{-3}$ above 1~TeV.
Applying the standard absorption to the arriving flavors leaves out only how flavor changes inside the Earth alter the Glashow resonance and the regeneration of $\nu_\tau$, which concern at most $3 \times 10^{-4}$ and 10\% of the astrophysical starting events, respectively.
For the future telescopes, we use the flux computed at the South Pole, where, unlike at the other sites, neutrinos from a given declination always cross the same chord.
This choice is exact for the dark portal and secret interactions, which do not act inside the Earth.
For $L_e - L_\tau$ from $10^{-18}$ to $10^{-11}$~eV, reversing the declination bands, as for a site at the North Pole, changed $\Delta\chi^2$ by less than $10^{-3}$.

\subsubsection{Numerical solution}

We solve \equ{transport} on a grid of energies uniform in $\ln E$, from 4.6~TeV (99~GeV for the future telescopes) to 30~PeV, extended to 300~PeV so that neutrinos injected above 30~PeV can feed lower energies.
The numerical errors stay below 1\% in the flux, mostly as a shift common to all energies that the free normalization absorbs, and below $10^{-3}$ in the flavor fractions.
We compute the flux in 768 directions, the pixels of HEALPix with $N_{\rm side} = 8$~\cite{Gorski:2004by}.

\section{Thermal absorption rates, relic helicity}
\label{app:thermal}
\begin{figure*}[t!]
 \centering
 \includegraphics[width=0.9\textwidth]{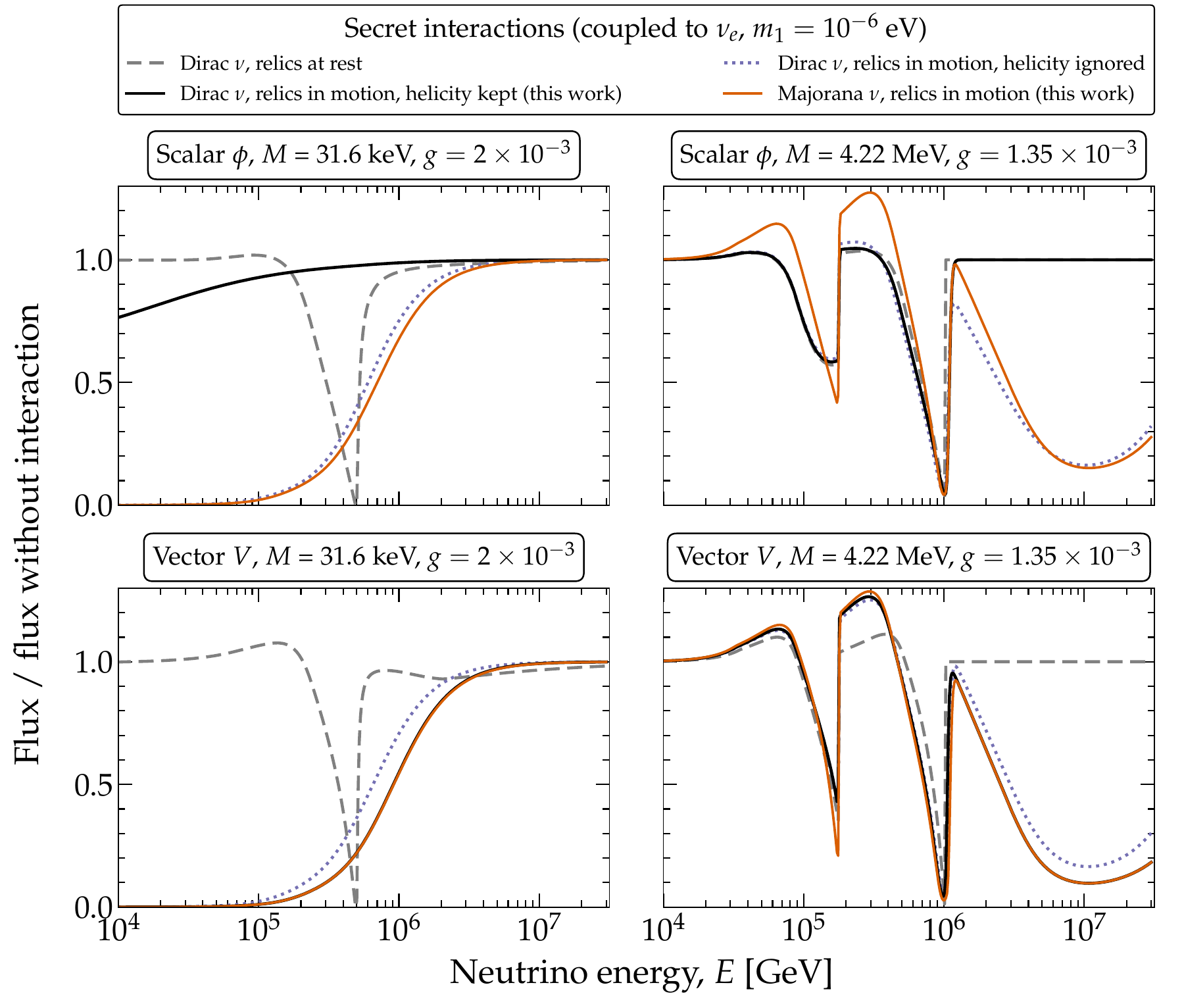}
 \caption{\textbf{\textit{Flux of high-energy neutrinos with secret interactions on Dirac and Majorana relic neutrinos, with and without the helicity of the relics.}} With $m_1 = 10^{-6}$~eV, the lightest relic is relativistic. See Appendix~\ref{app:thermal} for details.}
 \label{fig:helicity}
\end{figure*}

Absorption on a relic of mass $m_r$ is resonant at $s = M^2$ (Sec.~\ref{sec:trip}).
A relic of energy $E_p$ and momentum $p$ that meets the high-energy neutrino at an angle $\theta$ gives $s = m_r^2 + 2E(1+z)\, \epsilon$, with $\epsilon = E_p - p\cos\theta$, instead of $s = 2E(1+z)\, m_r$ for a relic at rest.
Averaged over the Fermi--Dirac momenta of the relics, the resonance spreads over a range of energies, most of all for a relativistic lightest relic~\cite{Doring:2023vmk, Wang:2025qap}.
For a relic much heavier than its temperature, $T_{\nu,0}(1+z)$, the resonance widens by a fraction of order the relic's speed, about $3T_{\nu,0}(1+z)/m_r$.

At MeV masses, we average every collision term over the momenta of the relics, not only the resonance.
Each product of a collision is boosted along the incoming neutrino by a Lorentz factor of about $E/\sqrt{s} \sim 10^8$.
Its share of the energy is the same in the frame of the relic as in the cosmological frame, so the energy spectra of the products depend on $s$ alone.
Averaging over the momenta of the relics then reduces to averaging over $s$.

A Dirac relic keeps the helicity it had at decoupling, $-1/2$ for a neutrino and $+1/2$ for an antineutrino.
Its spin along the incoming neutrino then depends on its direction of motion.
For a relic neutrino, it is
\begin{equation}
 \label{equ:polarization}
 \pi = \frac{E_p\, \epsilon - m_r^2}{p\, \epsilon} \;,
\end{equation}
from $-1$ for a relic that moves along with the incoming neutrino to $+1$ for one that moves against it.
For a relic at rest, averaged over directions, it vanishes.
After averaging over the azimuth of the final state, the squared amplitude of a collision is
\begin{equation}
 \label{equ:helicity_mix}
 |\mathcal{M}|^2 = \frac{1 + \pi}{2}\, |\mathcal{M}_L|^2 + \frac{1 - \pi}{2}\, |\mathcal{M}_R|^2 \;,
\end{equation}
up to terms of order $m_r^2/s$, where $\mathcal{M}_L$ and $\mathcal{M}_R$ are the amplitudes for a massless relic of left- or right-handed chirality at the same $s$.
A vector couples only to the left-chiral part of the relic; a scalar couples to both, with the visible and sterile secondaries of Appendix~\ref{app:vertices}.

Figure~\ref{fig:helicity} shows the flux relative to that without a new interaction, for a mediator coupled to $\nu_e$ and a lightest neutrino mass of $10^{-6}$~eV: for the scalar (top) and the vector (bottom), each at two masses, with the parameters above each panel.
The lightest relic is then relativistic.
The helicity of a Dirac relic nearly removes the scalar's resonance on it and deepens the vector's.
Majorana relics have both helicities in equal numbers, so their helicity changes nothing.
For a heavier lightest neutrino, with every relic slow, the helicity barely changes the flux. Reference~\cite{Petropavlova:2025baq} found, for neutrinos from individual sources, that the helicity of Dirac relics suppresses the scalar's resonance less as the relic mass grows.

\section{Decays in a medium}
\label{app:decay}
A neutrino $\nu_i$ decays into a lighter $\nu_j$ and the mediator when $m_i > m_j + M$ [\figu{processes}(g)].
In vacuum, a neutrino of observed energy $E'$ at redshift $z$ decays at the rate $\Gamma_{i \to j} = \Gamma^{\rm rest}_{ij}\, m_i / [E'(1+z)]$, with $\Gamma^{\rm rest}_{ij}$ the rate at rest.
The daughter takes a fraction $x = E/E'$ of the energy of its parent, distributed as
\begin{equation}
 \label{equ:daughters}
 \frac{d\Gamma^{\rm keep,\,flip}_{i \to j}}{dE} = \frac{\Gamma_{i \to j}}{E'} \left[ a + b\, x + \frac{c}{x} \right]^{\rm keep,\,flip}_{ij}
\end{equation}
between the kinematic limits $x_-$ and $x_+$, with coefficients $a$, $b$, $c$ that follow from the helicity amplitudes of the decay.
The daughter keeps the helicity of its parent (``keep'') or, for Majorana neutrinos, flips it and emerges as an antineutrino (``flip'').
Each decay leaves one neutrino or antineutrino, so decays conserve the number of neutrinos plus antineutrinos while lowering their energy.

Inside a potential, decays connect the eigenstates of \equ{hamiltonian}, since those are the states in which the neutrinos propagate.
We write the potential of \equ{potential} as $\mathbf{V} = A\, \mathbf{S}_\alpha$.
The eigenvalues of ${\rm diag}(m_i^2) + \sigma\, U^\dagger \mathbf{S}_\alpha U$, with $\sigma = 2E(1+z) A$, are the effective squared masses $\mu_a(\sigma)$.
A parent in state $a$ with energy $E'$ yields a daughter in state $b$ with energy $xE'$.
Parent and daughter are projected on their own eigenvectors, evaluated at $\sigma$ and $x\sigma$, respectively.
Energy conservation fixes the transverse momentum of the daughter,
\begin{equation}
 \label{equ:window}
 k_T^2 = (1 - x) \left[ x\, \mu_a(\sigma) - \mu_b(x\sigma) \right] - x M^2 \geq 0 \;,
\end{equation}
which sets the kinematic limits $x_\pm$.
The rate is $d\Gamma_{a \to b}/dx = |\mathcal{A}_{a \to b}|^2 / [16\pi E'(1+z)]$, with the amplitude of the decay
\begin{equation}
 \label{equ:medium_amp}
 \mathcal{A}_{a \to b} = \sum_{ij} c^*_{jb}(x\sigma)\, c_{ia}(\sigma)\, \mathcal{V}_{ji} \;.
\end{equation}
Here, $c_{ia} = \langle\nu_i|a\rangle$ and $\mathcal{V}_{ji}$ is the vacuum amplitude for $\nu_i$ to decay into $\nu_j$ and the mediator.

The potential does not act as a mass in the amplitude.
It enters only through the eigenvectors and the kinematic limits.
A neutrino state cannot decay into itself or into a neutrino state that lies above it, so the lowest neutrino state decays only by flipping its helicity.
The same holds for antineutrinos.
A potential also opens the decay of a neutrino state into the antineutrino state with the same label, which is closed in vacuum.
Without a potential, these rates reduce to those of \equ{daughters}.

This treatment holds while the width of each state stays well below its separation from the other states in effective squared mass, \ie, while $\zeta_a = 2E'(1+z)\, \Gamma^{\rm dec}_a / \min_b |\mu_a - \mu_b| \ll 1$.
The corrections are of order $\zeta_a$.
Near the line of perturbative unitarity, at $g/M$ of 10 to 100~eV$^{-1}$, $\zeta_a$ reaches 0.1--0.5, so the decay rates there are uncertain by that fraction.

The mediators that these decays emit can decay in turn.
When the mediator is heavier than the sum of two neutrino masses, $M > m_k + m_l$, it decays in flight into the pair $\nu_k \nu_l$ [\figu{processes}(f)].
For a vector coupled to left-handed neutrinos, the width of the mediator into neutrinos is $\Gamma_{\rm med} = M\, {\rm Tr}(G G^\dagger) / (24\pi)$, to which $\Gamma_{\rm vis}$ adds where decays into charged leptons are open.
For a scalar, it is $M\, {\rm Tr}(G G^\dagger) / (16\pi)$ with Majorana neutrinos and $M\, {\rm Tr}(G G^\dagger) / (8\pi)$ with Dirac neutrinos.
The decay returns the energy of the mediator to the flux, as neutrinos and antineutrinos with less energy than the neutrino that emitted it.
We follow these mediators by helicity, which sets how the energy divides between the two daughters, through the helicity amplitudes of emission and decay: three populations for a vector and one for a scalar, which decays isotropically.
For Dirac neutrinos, a scalar decays into one visible and one sterile neutrino.
Our amplitudes keep the masses of the daughters, so they include those that, near threshold, reach us with the opposite helicity: antineutrinos for Majorana neutrinos, sterile neutrinos for Dirac ones.
We take the mediators that have not decayed by today as invisible.
Across the Milky Way, they would decay about $10^{-5}$ times as much as over their cosmological trip.

At couplings near our limits, emission and decay in flight occur together only for $m_2 - m_1 < M < m_3 - m_1$, where only $\nu_3$ can emit the mediator.
There, the decays of the mediators can nearly double the flux at Earth.

From the Sun on, we add the decays to the evolution of the density matrix $\rho$ of \equ{coherent}, for $L_e - L_\alpha$ (Sec.~\ref{sec:sun}).
In the basis of the eigenstates of the local potential, the decays lower each population $\rho_{aa}$ at the rate $\Gamma^{\rm dec}_a$ and damp each coherence $\rho_{ab}$ at the rate $(\Gamma^{\rm dec}_a + \Gamma^{\rm dec}_b)/2$.
The daughters, with less energy, are added to the populations of the states into which $a$ decays.

\section{The collision terms in full}
\label{app:si}

\begin{figure*}[t!]
 \centering
 \includegraphics[width=\textwidth]{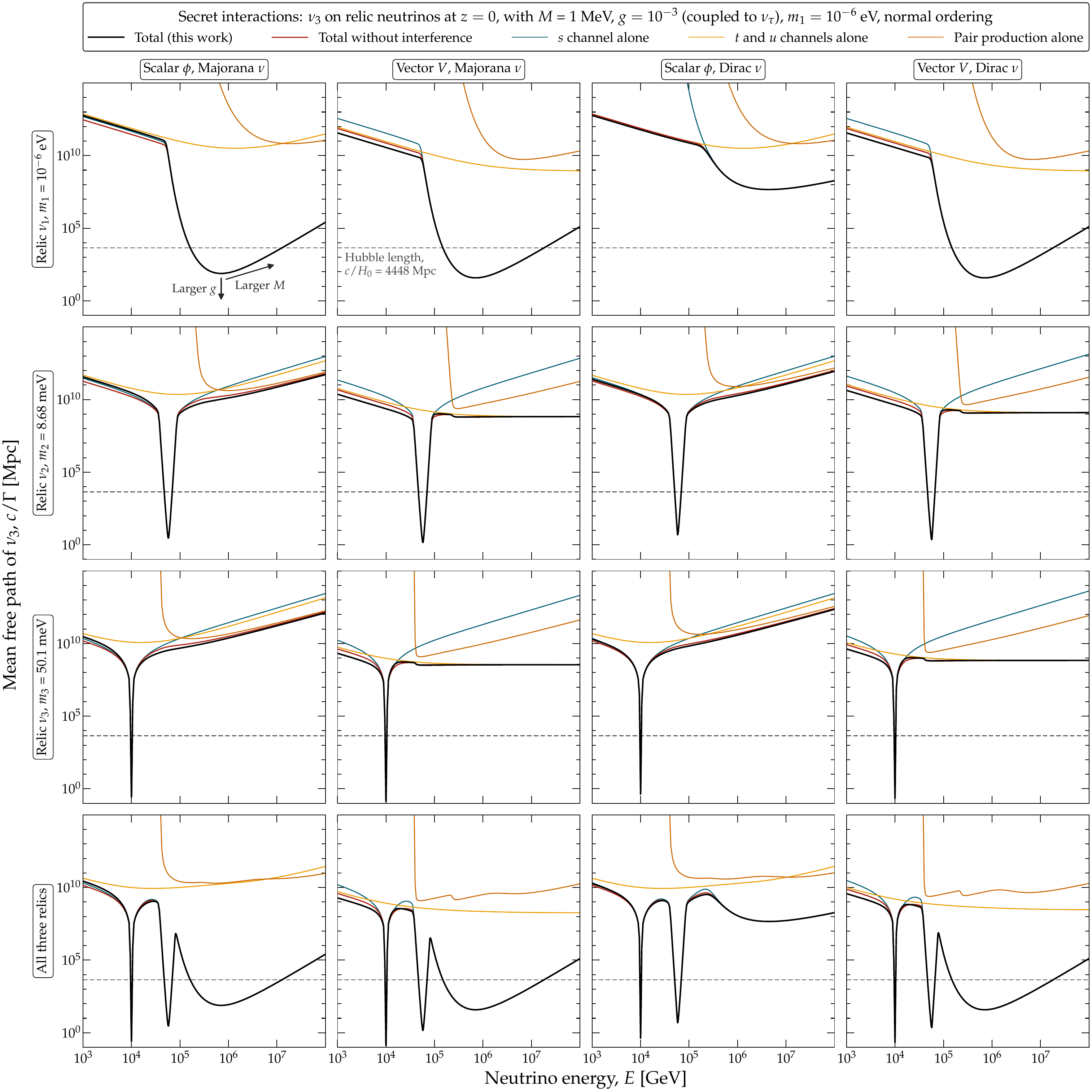}
 \caption{\textbf{\textit{Mean free path of high-energy $\nu_3$ on the relic neutrinos, for secret interactions.}} The rates include the motion of the relics in every channel. The arrows are schematic, from the narrow-width approximation to the $s$ channel. Only the resonance, in the $s$ channel, brings the mean free path below the Hubble length. See Appendix~\ref{app:si} for details.}
 \label{fig:mean_free_paths}
\end{figure*}

The dark portal sources no potential.
The potentials of $L_e - L_\alpha$ above 1~keV and of secret interactions, outside the regions that we leave out, are negligible (\tabl{terms}).
The eigenstates of \equ{hamiltonian} are then the mass states, with $F_i(E, z)$ the number of neutrinos per unit energy in $\nu_i$.
There, the collision terms of \equ{transport}, $-\Gamma^{\rm abs}_i F_i + \mathcal{R}_i + \sum_{j \neq i} (R_{ij} F_j - R_{ji} F_i)$, become one term that includes every collision with the relics,
\begin{equation}
 \label{equ:collisions}
 \begin{split}
 \mathcal{C}_i(E, z) = \; & -\Gamma_i F_i \\
 & + \sum_j \int_E^\infty dE'\, K_{ij}(E, E')\, \Gamma_j(E')\, F_j(E') \;,
 \end{split}
\end{equation}
where $\Gamma_i$ is the total rate of collisions on the relics and $K_{ij}(E, E')$ is the energy spectrum of the neutrinos in state $i$ that a collision of $\nu_j$ with energy $E'$ produces.
The energy loss, the decays, and the mediators that the decays emit keep their terms in \equ{transport}.

For Majorana neutrinos, one population holds both helicities of each mass state, since the interaction treats them alike.
We split it between neutrinos and antineutrinos in the proportions of the sources.
For Dirac neutrinos, we follow the visible and the sterile states of each mass state separately, six populations in all.
The rate $\Gamma_i$ sums the $s$, $t$, and $u$ channels, their interferences, and pair production [\figu{processes}(b)--(e)], each averaged over the momenta of the relics (Appendix~\ref{app:thermal}).
Each collision between two neutrinos produces two neutrinos; each pair production produces four, through the prompt decays of both mediators into neutrinos.

For the scalar, we take the cross sections of \Ref~\cite{Esteban:2021tub}, Appendix~A, with two corrections.
First, the Majorana mass states couple through the complex matrix $\lambda = U^T G U$ (Appendix~\ref{app:vertices}), whereas \Ref~\cite{Esteban:2021tub} uses $U^\dagger G U$ and neglects its phases.
The rates agree for a coupling to a single flavor, as in \Ref~\cite{Esteban:2021tub}, or without CP violation.
Second, pair production sums the exchanged mass states coherently.
For a coupling to a single flavor, this makes its cross section 1.8 to 2.6 times the one printed in Eqs.~(A10) and (A11) of \Ref~\cite{Esteban:2021tub}.
For the vector, we derive the cross sections from \equ{lag_v}.

Below 1~keV, these collision terms also include the scatterings with large momentum transfer of the dark portal and of $L_e - L_\alpha$, for $g_D |U_{\alpha 4}|^2$ or $g'$ above $10^{-4}$.

\subsubsection{Mean free paths on the relic neutrinos}

Figure~\ref{fig:mean_free_paths} shows the mean free path of a high-energy $\nu_3$ at $z = 0$, $c/\Gamma_3$, versus its energy, for the scalar and the vector, each with Majorana and with Dirac neutrinos, with the parameters given above the panels.
Its first three rows show the collisions on each relic mass state; the last row sums them.

Wherever the mean free path is shorter than the Hubble length, nearly all of the rate comes from the $s$ channel: at this coupling, only the resonance absorbs neutrinos within a Hubble length.
The relics $\nu_2$ and $\nu_3$ move slowly, so the dips on them lie at $E = M^2/(2 m_r)$, with widths set by their momenta.
For the relativistic relic $\nu_1$, the quantity $\epsilon$ of Appendix~\ref{app:thermal} is of the order of its momentum, far above its mass.
Thus, the motion of this relic shifts its dip more than two decades below $M^2/(2 m_r)$ and spreads it over about two decades in energy.
In the narrow-width limit of the $s$ channel, the energy of a dip scales as $M^2$ and its smallest mean free path as $M^2/g^2$.

Away from the dips, the interferences change the rate by up to a factor of 2 either way.
Far above the dips, pair production dominates the rate of the scalar.
For the vector, the $t$ and $u$ channels dominate, with a cross section that approaches a constant, so the mean free path barely changes with energy.
For Dirac neutrinos, the vector acts only on the left-chiral part of the relics: all of the relativistic $\nu_1$, but part of the slow $\nu_2$ and $\nu_3$.

\section{Parameters of the fits}
\label{app:params}

\begin{table*}[t]
 \caption{\label{tab:params}\textbf{\textit{The parameters of the fits.}} We scan the mass and the coupling of the mediator and minimize over every parameter that is not fixed. Free parameters have no prior. Gaussian priors are given as center $\pm$ width. The priors enter $\chi^2$ as in \equ{chi2}. For $\Sigma m_\nu$, $\sigma_\Sigma$ is the 95\%~C.L.\ limit divided by 1.96, so that its prior adds 3.84, our 95\%~C.L.\ threshold, at the limit. The forecasts' true values are those of IceCube's fit, $\Phi_{\rm astro} = 1.77$, $\gamma = 2.735$, and $\gamma_{\rm low} = 1.31$, with $\xi = 1$, $f_{e,{\rm S}} = f_{e,{\rm G}} = 1/3$, $N_{\rm G} = 0.91$, $m_1 = 10^{-6}$~eV, and no new interaction. We give $\Phi_{\rm astro}$ in $10^{-18}$~GeV$^{-1}$~cm$^{-2}$~s$^{-1}$~sr$^{-1}$. See Sec.~\ref{sec:data} for details.}
 \begin{ruledtabular}
 \begin{tabular}{>{\raggedright\arraybackslash}p{0.395\textwidth}>{\raggedright\arraybackslash}p{0.175\textwidth}>{\raggedright\arraybackslash}p{0.235\textwidth}>{\raggedright\arraybackslash}p{0.095\textwidth}}
 Parameter & Applies to & Value, range, or prior & Source \\
 \hline
 \multicolumn{4}{l}{\textit{Mediator}} \\
 Mass, $M$ [eV] & All & Scanned, $10^{-30}$--$10^{9}$ & --- \\
 Coupling of $L_e - L_\alpha$, $g'$ & $L_e - L_\alpha$ & Scanned & --- \\
 Coupling of the dark portal, $g_D |U_{\alpha 4}|^2$ & Dark portal & Scanned & --- \\
 Coupling of secret interactions, $g$ & Secret interactions & Scanned & --- \\
 \noalign{\vskip 4pt}
 \multicolumn{4}{l}{\textit{Astrophysical neutrinos, \equ{bpl}}} \\
 Normalization, $\Phi_{\rm astro}$ & All & Free, 0.0177--1770 & \cite{IceCube:2025ewu} \\
 Spectral index above the break, $\gamma$ & All & Free, 2--3 & \cite{IceCube:2025ewu} \\
 Spectral index below the break, $\gamma_{\rm low}$ & All & Free, 0.5--2.5 & \cite{IceCube:2025ewu} \\
 Break energy, $E_{\rm b}$ [TeV] & All & Fixed, 24.5 & \cite{IceCube:2025tgp, IceCube:2025ewu} \\
 Ratio of antineutrinos to neutrinos, $\xi$ & Present data & Fixed, 1 & \cite{Kelner:2006tc} \\
 Ratio of antineutrinos to neutrinos, $\xi$ & Forecasts & Free, 1/2--1 & \cite{Kelner:2006tc, Kelner:2008ke} \\
 $\nu_e$ fraction at the extragalactic sources, $f_{e,{\rm S}}$ & All & Fixed, 1/3, or free, 0--1 & \cite{Learned:1994wg, Lipari:2007su} \\
 Comoving density of the sources, $R(z)$ & All & Fixed, $\propto (1+z)^{3.4}$ to $z = 1$, $(1+z)^{-0.3}$ to $z = 4$ & \cite{Yuksel:2008cu} \\
 \noalign{\vskip 4pt}
 \multicolumn{4}{l}{\textit{Galactic neutrinos}} \\
 Normalization of the template~\cite{Schwefer:2022zly}, $N_{\rm G}$ & All & $0.91 \pm 0.18$, within 0--3 & \cite{IceCube:2026plr} \\
 $\nu_e$ fraction at the Galactic sources, $f_{e,{\rm G}}$ & All & Fixed, 1/3, or free, 0--1 & \cite{Learned:1994wg, Lipari:2007su} \\
 \noalign{\vskip 4pt}
 \multicolumn{4}{l}{\textit{Neutrino masses and mixing}} \\
 Lightest neutrino mass, $m_1$ [eV] & All & Free, $10^{-6}$--0.1 & --- \\
 Sum of the masses, $\Sigma m_\nu = m_1 + m_2 + m_3$ [eV] & Present data & $< 0.12$ (95\%~C.L.) & \cite{Planck:2018vyg} \\
 Sum of the masses, $\Sigma m_\nu$ [eV] & Forecasts & $< 0.09$ (95\%~C.L.) & \cite{Barenboim:2026mvn} \\
 Mixing angle, $\sin^2\theta_{12}$ & All & Fixed, 0.3088 & \cite{Esteban:2024eli, NuFIT61} \\
 Mixing angle, $\sin^2\theta_{13}$ & All & Fixed, 0.02248 & \cite{Esteban:2024eli, NuFIT61} \\
 Mixing angle, $\sin^2\theta_{23}$ & All & Fixed, 0.470 & \cite{Esteban:2024eli, NuFIT61} \\
 CP-violation phase, $\delta_{\rm CP}$ & All & Fixed, $212^\circ$ & \cite{Esteban:2024eli, NuFIT61} \\
 Mass splitting, $\Delta m^2_{21} = m_2^2 - m_1^2$ [$10^{-5}$~eV$^2$] & All & Fixed, 7.537 & \cite{Esteban:2024eli, NuFIT61} \\
 Mass splitting, $\Delta m^2_{31} = m_3^2 - m_1^2$ [$10^{-3}$~eV$^2$] & All & Fixed, 2.511 & \cite{Esteban:2024eli, NuFIT61} \\
 Mass ordering & All & Fixed, normal & Sec.~\ref{sec:mass_ordering} \\
 \noalign{\vskip 4pt}
 \multicolumn{4}{l}{\textit{Cosmology}} \\
 Hubble constant, $H_0$ [km~s$^{-1}$~Mpc$^{-1}$] & All & Fixed, 67.4 & \cite{Planck:2018vyg} \\
 Densities of matter and dark energy, $\Omega_{\rm m}$, $\Omega_\Lambda$ & All & Fixed, 0.315, 0.685 & \cite{Planck:2018vyg} \\
 \end{tabular}
 \end{ruledtabular}
\end{table*}

\begin{table*}[t]
 \caption{\label{tab:nuisances}\textbf{\textit{The parameters of the backgrounds and of the detectors in the forecasts.}} We minimize over all of them. Priors are Gaussian, given as center $\pm$ width, unless stated otherwise. The true values of the forecasts are the centers, and 1 for the free normalization. A parameter marked ``each its own'' has one copy per telescope. NC and CC denote neutral- and charged-current interactions. See Sec.~\ref{sec:data} for details.}
 \begin{ruledtabular}
 \begin{tabular}{>{\raggedright\arraybackslash}p{0.385\textwidth}>{\raggedright\arraybackslash}p{0.300\textwidth}>{\raggedright\arraybackslash}p{0.135\textwidth}>{\raggedright\arraybackslash}p{0.08\textwidth}}
 Parameter & Applies to & Prior & Source \\
 \hline
 \multicolumn{4}{l}{\textit{Atmospheric neutrinos and muons}} \\
 Conventional atmospheric $\nu$, normalization & All telescopes & $1 \pm 0.25$ & \cite{IceCube:2025ewu} \\
 Prompt atmospheric $\nu$, normalization & All telescopes & Free, 0--4 & \cite{IceCube:2025ewu} \\
 Cosmic-ray spectral index, shift & All telescopes & $0 \pm 0.055$ & \cite{IceCube:2025ewu} \\
 Cosmic-ray model, H4a (0) to GST4 (1) & All telescopes & $0 \pm 1$ & \cite{IceCube:2025ewu} \\
 $\pi$ production in air showers, Barr H & All telescopes & $0 \pm 0.15$ & \cite{IceCube:2025ewu, Barr:2006it} \\
 $K$ production in air showers, Barr W & All telescopes & $0 \pm 0.40$ & \cite{IceCube:2025ewu, Barr:2006it} \\
 $K$ production in air showers, Barr Y & All telescopes & $0 \pm 0.30$ & \cite{IceCube:2025ewu, Barr:2006it} \\
 $K$ production in air showers, Barr Z & All telescopes & $0 \pm 0.12$ & \cite{IceCube:2025ewu, Barr:2006it} \\
 Atmospheric $\mu$, normalization, each its own & All telescopes & $1 \pm 0.524$ & \cite{IceCube:2025ewu} \\
 \noalign{\vskip 4pt}
 \multicolumn{4}{l}{\textit{Detector models}} \\
 IceTracks-DR2's tracks, normalization & IceCube, P-ONE, IceCube-Gen2 & $1 \pm 0.11$ & \cite{Bustamante:2026kbl} \\
 IceTracks-DR2's tracks, energy scale & IceCube, P-ONE, NEON, HUNT, IceCube-Gen2 & $1 \pm 0.05$ & \cite{Bustamante:2026kbl} \\
 MESE events, normalization & IceCube & $1 \pm 0.13$ & \cite{Bustamante:2026kbl} \\
 IceCube's shower energy scale, each its own & IceCube, IceCube-Gen2 & Uniform, 0.9--1.1 & \cite{Bustamante:2026kbl} \\
 IceCube-Gen2's new strings, shower efficiency & IceCube-Gen2 & $1 \pm 0.11$ & \cite{Bustamante:2026kbl} \\
 KM3NeT/ARCA's efficiency & KM3NeT/ARCA & $1 \pm 0.10$ & \cite{Bustamante:2026kbl} \\
 KM3NeT/ARCA's energy scale & KM3NeT/ARCA & $1 \pm 0.10$ & \cite{Bustamante:2026kbl} \\
 Efficiency, each its own & P-ONE, TRIDENT, NEON, HUNT & $1 \pm 0.10$ & \cite{Bustamante:2026kbl} \\
 Energy scale, each its own & P-ONE, TRIDENT, NEON, HUNT & $1 \pm 0.10$ & \cite{Bustamante:2026kbl} \\
 Baikal-GVD's shower efficiency & Baikal-GVD & $1 \pm 0.224$ & \cite{Bustamante:2026kbl} \\
 Baikal-GVD's shower energy scale, $\Delta\log_{10}E$ & Baikal-GVD & $0 \pm 0.05$ & \cite{Bustamante:2026kbl} \\
 Baikal-GVD's track efficiency & Baikal-GVD & $1 \pm 0.35$ & \cite{Bustamante:2026kbl} \\
 Baikal-GVD's track energy scale & Baikal-GVD & $1 \pm 0.05$ & \cite{Bustamante:2026kbl} \\
 Deposited-energy model, shower energy scale & All but IceCube & $1 \pm 0.10$ & \cite{Bustamante:2026kbl} \\
 NC deposited energy, relative to $\nu_e$ CC & All but IceCube & $1 \pm 0.05$ & \cite{Bustamante:2026kbl} \\
 $\nu_\tau$ CC deposited energy, relative to $\nu_e$ CC & All but IceCube & $1 \pm 0.05$ & \cite{Bustamante:2026kbl} \\
 Misidentified topologies, rate & All telescopes & $1 \pm 0.50$ & \cite{Bustamante:2026kbl} \\
 \end{tabular}
 \end{ruledtabular}
\end{table*}

\begin{figure}[t!]
 \centering
 \includegraphics[width=\columnwidth]{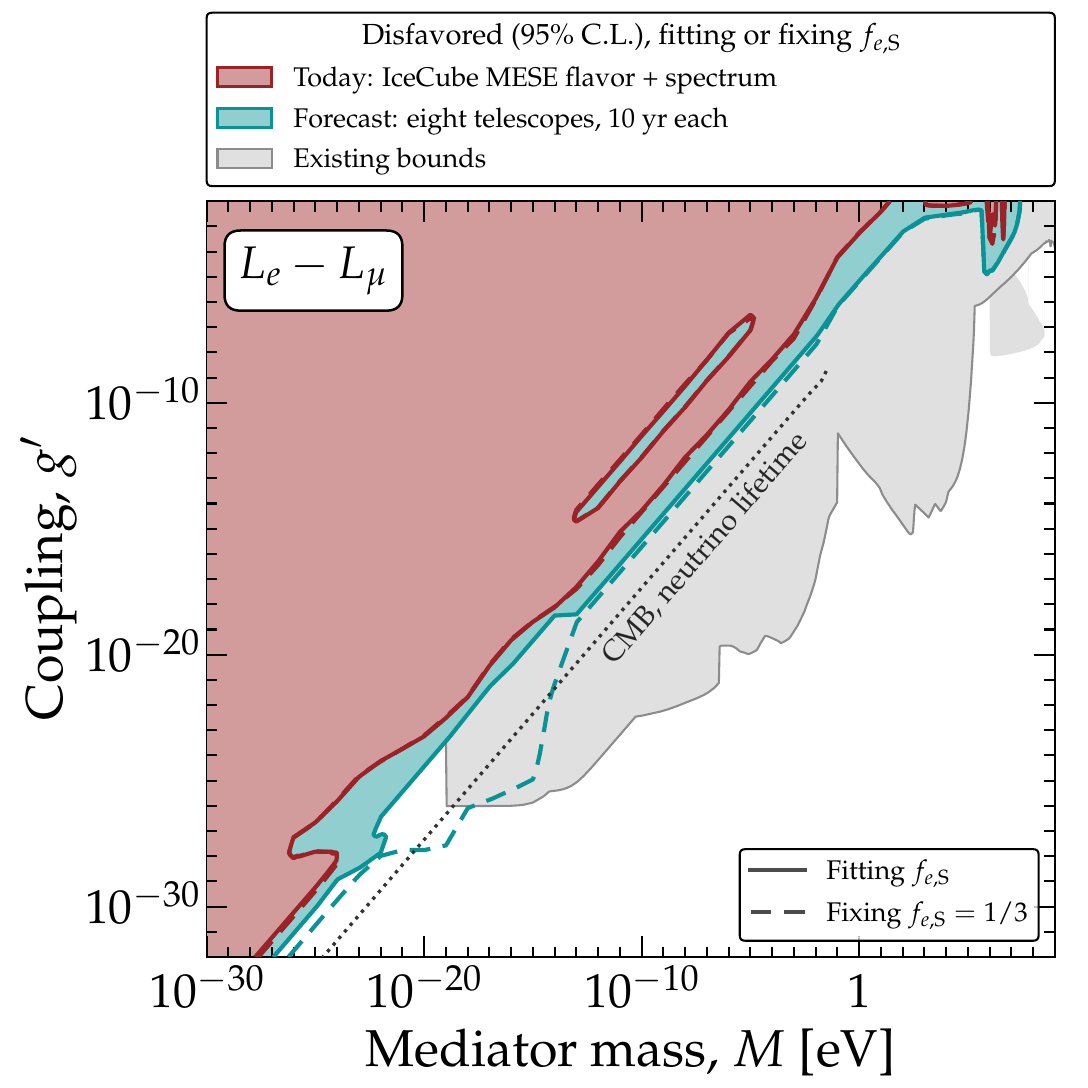}
 \caption{\textbf{\textit{Limits on the coupling of the $L_e - L_\mu$ gauge boson, with the flavor composition at the sources fitted or fixed to that of pion decay.}} The filled regions, the existing bounds, and the CMB line are those of \figu{lelalpha}, without its insets, the earlier estimate, and the hatched region. Fitting the composition weakens mainly the forecast limits. See Sec.~\ref{sec:data} for details.}
 \label{fig:composition}
\end{figure}

Figure~\ref{fig:composition} shows the limits on $L_e - L_\mu$ with the flavor composition at the sources fitted, as in \figu{lelalpha}, and fixed to that of pion decay.
Fitting the composition weakens the limits most where the new interaction shifts the flavor composition at Earth by the same amount at all energies.
A source composition other than that of pion decay can produce the same shift, so the fit cannot tell the two apart (Sec.~\ref{sec:limits}).
For $L_e - L_\mu$, the potential causes such a shift from about $10^{-22}$ to $10^{-12}$~eV.
There, the fits absorb it with sources rich in $\nu_e$, which weakens the forecasts the most.
With pion-decay sources, the forecasts would go beyond every existing bound from about $10^{-20}$ to $10^{-18}$~eV.

\section{Coverage of the limits}
\label{app:coverage}

We check the validity of the threshold of $q = 3.84$ with pseudo-experiments that vary IceCube's flavor composition~\cite{Bustamante:2026fxa} and spectrum within their uncertainties.
Since each pseudo-experiment needs our full fit, we check two cases, at MeV masses, where we expect the threshold to be least accurate.
There, the mediator mass and the lightest neutrino mass together set the resonance energies, so the fit cannot fully separate them.
At 1.3~MeV, we take a gauge boson, that of $L_e - L_\tau$, and a mediator of secret interactions, the scalar coupled to $\nu_\tau$, with Majorana neutrinos.

In each case, we fit pseudo-data whose true coupling is at our 95\%~C.L.\ upper limit, with the source composition fitted, as we do for the real data.
For $L_e - L_\tau$, our limit covers the true coupling in 96\% of the pseudo-experiments, consistent with the 97.5\% that the threshold implies.
For secret interactions, it covers the true coupling in only 85\%, so our limit is slightly too strong.
A threshold giving 97.5\% coverage would place it at a coupling about 30\% larger (0.1 decade).
This shift is small on the scale of our figures, so we keep $q = 3.84$ for all limits.
We expect the dark portal, which we did not test, to behave like $L_e - L_\tau$, since its mediator is also a gauge boson whose limits at MeV masses come from resonant absorption.

\section{Existing bounds}
\label{app:bounds}

\begin{table*}[t]
 \caption{\textbf{\textit{Existing bounds shown in Figs.~\ref{fig:lelalpha}--\ref{fig:si_vector}, \ref{fig:bounds_lelalpha}, and~\ref{fig:bounds_si}.}} The CMB bound on the neutrino lifetime is dotted and the earlier estimate dashed; in Figs.~\ref{fig:lelalpha}, \ref{fig:dp}, and~\ref{fig:si}, the other bounds are in gray. For secret interactions, parentheses name the panels of \figu{si} where a bound applies. ``Not stated'' marks a source that gives no confidence level.}
 \label{tab:bounds}
 \begin{ruledtabular}
 \begin{tabular}{>{\raggedright\arraybackslash}p{0.53\textwidth}>{\raggedright\arraybackslash}p{0.23\textwidth}>{\raggedright\arraybackslash}p{0.16\textwidth}}
 Bound & Source & Confidence level \\
 \hline
 \multicolumn{3}{l}{\textit{$L_e - L_\mu$ and $L_e - L_\tau$}} \\
 Oscillations, global fit & \cite{Coloma:2020gfv} & $2\sigma$ \\
 Atmospheric neutrinos in IceCube DeepCore & \cite{Cardenas:2026vop} & 90\% \\
 Atmospheric neutrinos in IceCube DeepCore, potential at the detector (not drawn) & \cite{Garg:2026gwx} & 90\% \\
 Fifth-force searches, equivalence-principle tests & Recast in \Ref~\cite{Coloma:2020gfv} & As in the recast searches \\
 Planetary precession & \cite{KumarPoddar:2020kdz} & Not stated \\
 Black-hole superradiance (mass ranges) & \cite{Baryakhtar:2017ngi} & --- \\
 Meson decays; $0\nu\beta\beta$ with emission of the mediator; BBN and supernovae; decay of solar neutrinos & \cite{Dror:2020fbh} & Not stated \\
 White-dwarf cooling; matter effects in Super-Kamiokande & \cite{Bauer:2018onh} & Not stated \\
 Cooling of the Sun, red giants, and horizontal-branch stars & \cite{Li:2023vpv} & Energy-loss criterion \\
 Scattering of solar neutrinos on electrons in Borexino & \cite{Coloma:2022umy} & 90\% \\
 Laboratory searches & DarkCast~\cite{Ilten:2018crw, Baruch:2022esd} & As in each search \\
 CMB, neutrino lifetime & \cite{Chen:2022idm}, with our decay rates & 95\% \\
 High-energy flavor composition, earlier estimate & \cite{Agarwalla:2023sng} & 95\% \\
 \hline
 \multicolumn{3}{l}{\textit{Dark portal}} \\
 CMB, neutrino lifetime & \cite{Chen:2022idm}, with our decay rates & 95\% \\
 BBN and Planck, $M < 8.3$~MeV, in equilibrium & \cite{Sabti:2019mhn} & 95.4\% \\
 \hline
 \multicolumn{3}{l}{\textit{Secret interactions}} \\
 Laboratory (scalar, Majorana) & \cite{Blinov:2019gcj} & Not stated \\
 $Z$ invisible width; $\tau$ decays (scalar, Majorana) & \cite{Brdar:2020nbj} & $3\sigma$ \\
 $0\nu\beta\beta$ with emission of the mediator (scalar, Majorana, $\nu_e$) & \cite{Berryman:2022hds}, from \Ref~\cite{Brune:2018sab} & As in the source \\
 $Z$ invisible width (vector; one flavor: our rescaling) & \cite{Laha:2013xua} & 90\% \\
 SN 1987A, decays of the emitted mediators (scalar, Majorana) & \cite{Fiorillo:2022cdq, Akita:2023iwq} & 95\% \\
 SN 1987A, propagation and core (scalar, Majorana, all flavors) & \cite{Shalgar:2019rqe, Kolb:1987qy} & As in the sources \\
 IceCube HESE, 7.5~yr (scalar, Majorana, $\nu_\tau$) & \cite{Esteban:2021tub} & As in the source \\
 KM3-230213A and IceCube starting tracks (scalar, Majorana, $\nu_\tau$) & \cite{He:2025bex} & 95\% \\
 IceCube point sources (scalar, Majorana, $\nu_\tau$) & \cite{Franklin:2024amy} & $2\sigma$ \\
 IceCube HESE, 6~yr; TXS 0506+056 (scalar, Majorana, all flavors) & \cite{Bustamante:2020mep, Kelly:2018tyg} & As in the sources \\
 BBN, $M < 2.3$~MeV, in equilibrium (scalar, Majorana) & \cite{Blinov:2019gcj} & 95\% \\
 BBN and Planck, $M < 8.3$~MeV, in equilibrium (vector) & \cite{Sabti:2019mhn} & 95.4\% \\
 Planck, $N_{\rm eff}$ (all flavors; scalar, Majorana, and vector) & \cite{Li:2023puz} & $2\sigma$ \\
 Planck, eV-scale mediators (all flavors) & \cite{Sandner:2023ptm} & $3\sigma$ \\
 Planck, free streaming (scalar, Majorana, all flavors) & \cite{Venzor:2022hql, Forastieri:2019cuf} & 95\% \\
 CMB (scalar, Majorana, all flavors) & \cite{Archidiacono:2013dua} & As in the source \\
 Planck, right-handed neutrinos, $M > 100$~MeV (scalar, Dirac) & \cite{Luo:2020fdt} & $2\sigma$ \\
 CMB, neutrino lifetime & \cite{Chen:2022idm}, with our decay rates & 95\% \\
 \end{tabular}
 \end{ruledtabular}
\end{table*}

\tabl{bounds} lists the existing bounds that we show in Figs.~\ref{fig:lelalpha}--\ref{fig:si_vector}, with their sources and confidence levels.
We digitize each bound from the figures or the data release of its source.
Only the cosmological bounds assume a standard cosmology.
Each bound keeps the confidence level of its source.
These levels differ and are not always stated, so we show the bounds for orientation only and do not combine them with ours.

\begin{figure*}[t!]
 \centering
 \includegraphics[width=\textwidth]{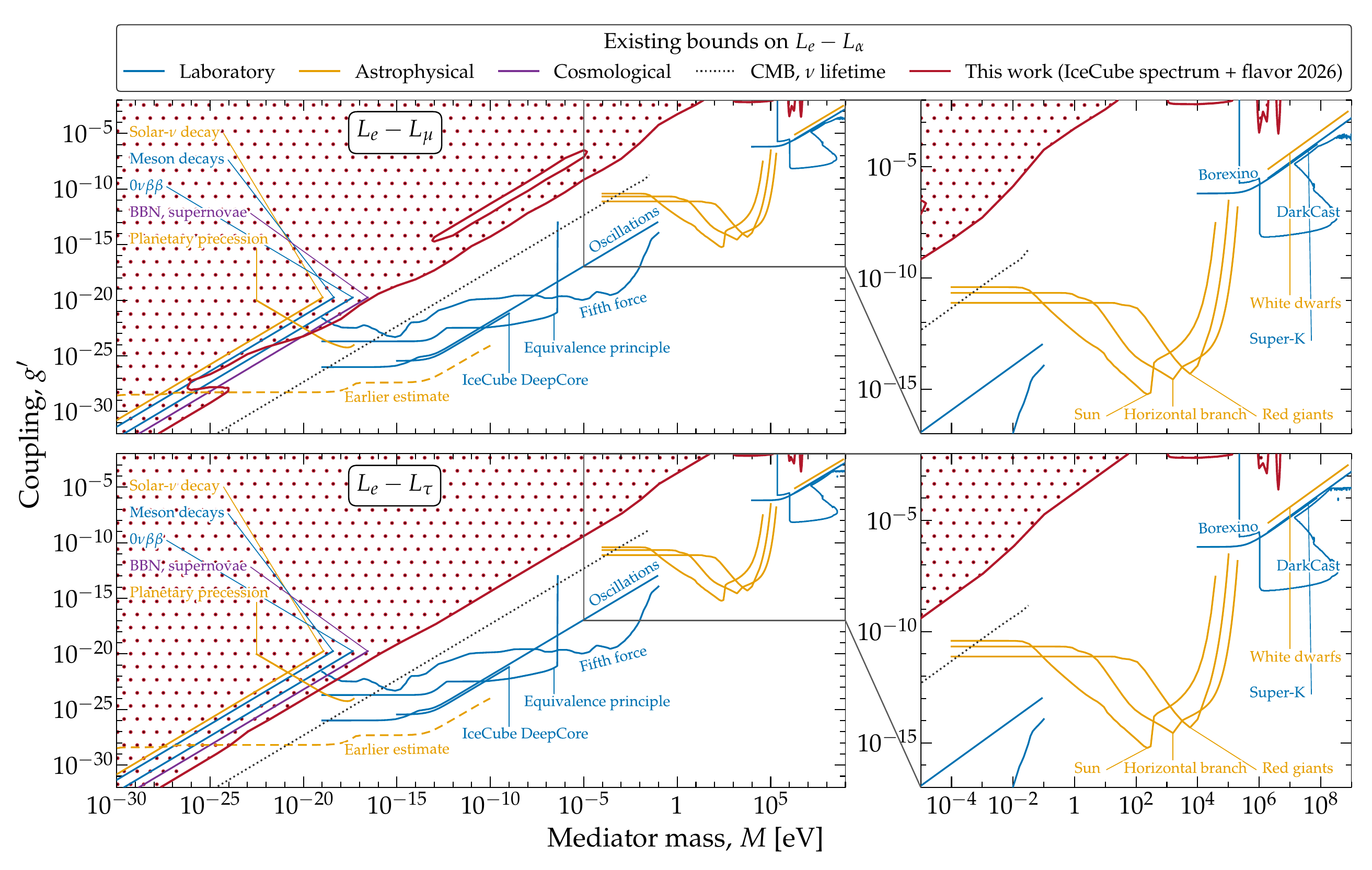}
 \caption{\textbf{\textit{Existing bounds on $L_e - L_\alpha$, one by one.}} The bounds of \figu{lelalpha}, each drawn on its own. Each excludes the couplings above its line, or inside its closed outline. Our limit is from present data, with the flavor composition at the sources fitted. \textit{Right:} masses above $10^{-5}$~eV, enlarged. See Appendix~\ref{app:bounds} and \tabl{bounds} for the sources.}
 \label{fig:bounds_lelalpha}
\end{figure*}

\subsubsection{$L_e - L_\alpha$}

Figure~\ref{fig:bounds_lelalpha} shows each bound on $L_e - L_\alpha$ on its own, colored by kind.
The laboratory bounds, from experiments on Earth, come from oscillation data~\cite{Coloma:2020gfv}, atmospheric neutrinos in DeepCore~\cite{Cardenas:2026vop}, Super-Kamiokande~\cite{Bauer:2018onh}, Borexino~\cite{Coloma:2022umy}, fifth-force searches and tests of the equivalence principle~\cite{Coloma:2020gfv}, and the searches that DarkCast recasts~\cite{Ilten:2018crw, Baruch:2022esd}.
Those of \Ref~\cite{Dror:2020fbh} use the longitudinal mode of the boson, which meson decays, $0\nu\beta\beta$, Big-Bang nucleosynthesis, supernovae, and solar neutrinos would emit.
The astrophysical bounds come from the cooling of the Sun, of horizontal-branch stars, and of red giants~\cite{Li:2023vpv}, from that of white dwarfs~\cite{Bauer:2018onh}, and from planetary precession~\cite{KumarPoddar:2020kdz}.

For $L_e - L_\alpha$, the couplings of \Refs~\cite{Coloma:2020gfv, Dror:2020fbh, Bauer:2018onh, Garg:2026gwx, Cardenas:2026vop, Li:2023vpv, Coloma:2022umy} equal our~$g'$.
We obtain the laboratory bounds with DarkCast~\cite{Ilten:2018crw, Baruch:2022esd}, which recasts the limits of searches for dark photons, and of other laboratory measurements, into other models.
Its coupling equals our $g'$.
\Ref~\cite{Kaplan:2024ydw} bounds long-range forces between neutrinos with cosmic structures, but only for a scalar mediator, not this vector.
We do not draw the DeepCore bound of \Ref~\cite{Garg:2026gwx}, which takes the potential at the detector.

We also derive a bound from the CMB on the lifetime of a neutrino that decays into a lighter one and a massless boson.
Such decays, with their inverse decays, damp the anisotropic stress of the neutrinos before recombination~\cite{Barenboim:2020vrr}.
Planck 2018 data require, at 95\%~C.L., a rest-frame lifetime $\tau_{ij} > 1.2 \times 10^6~{\rm s}\, F(0.12\, m_i / 0.05~{\rm eV})\, \Phi(m_j / m_i)\, (m_i / 0.05~{\rm eV})^5$ for the channel $\nu_i \to \nu_j$, with $F$ and $\Phi$ given in Eqs.~(15) and~(17) of \Ref~\cite{Chen:2022idm}.
This limit supersedes the stronger one of \Ref~\cite{Escudero:2019gfk}, which assumed a faster damping.
It holds for a boson of any spin, so we impose it, channel by channel, on the vacuum decay rates of Appendix~\ref{app:decay} for the mediators of all three families, at every mass that the decay allows.
This extends the limit from massless bosons to massive ones.
At each mediator mass, we take the most constraining channel, then the weakest bound over lightest neutrino masses from $10^{-6}$ to 0.03~eV, the largest that the Planck limit on $\Sigma m_\nu$ allows (\tabl{params}).

\subsubsection{Dark portal}

Two bounds apply to the dark portal (\figu{dp}).
The first is the CMB bound on the neutrino lifetime, which we compute from the decay rates of $Z_D$ as above.
The second comes from Big-Bang nucleosynthesis and the CMB: a $Z_D$ lighter than 8.3~MeV that reaches equilibrium with the neutrinos before they decouple, at a temperature $T \approx 2$~MeV, adds too much radiation~\cite{Sabti:2019mhn}.
Equilibrium needs a large enough coupling, which \Ref~\cite{Sabti:2019mhn} does not compute.
We estimate it by requiring that inverse decays, $\nu\bar\nu \to Z_D$, or pair production, $\nu\bar\nu \to Z_D Z_D$, be faster than the expansion of the Universe at $T = 2$~MeV, and draw the bound above ten times that coupling.
For a vector coupled equally to all flavors, \Ref~\cite{Huang:2017egl} finds a nucleosynthesis bound of the same order.

The invisible width of the $Z$ boson bounds the coupling of a vector to neutrinos through $Z \to \nu\bar\nu Z_D$~\cite{Laha:2013xua}, but only above the couplings of \figu{dp}.
Three other bounds do not apply to the dark portal as we define it.
\Ref~\cite{Kolb:1987qy} assumes a coupling equal for all flavors and massless relic neutrinos.
\Refs~\cite{Kelly:2020pcy, Bakhti:2017jhm} need the dark neutrino to be heavier than the decaying meson or Higgs boson, a mass that our model leaves free.
\Ref~\cite{Sandner:2023ptm} assumes the same coupling for every mass state, while our coupling, through a single flavor, also links different mass states.

\begin{figure*}[p]
 \centering
 \includegraphics[width=\textwidth]{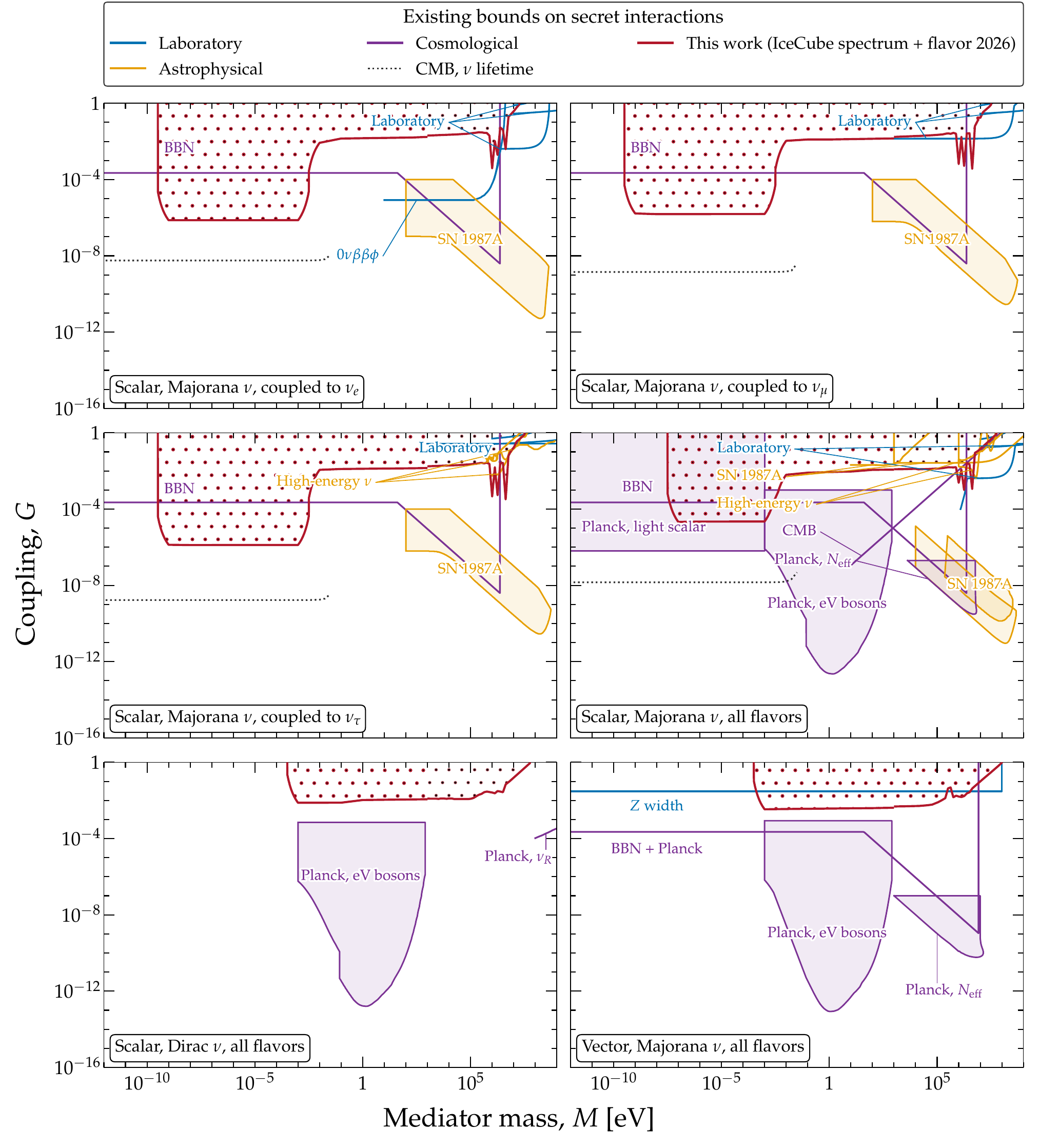}
 \caption{\textbf{\textit{Existing bounds on secret interactions, one by one.}} The panels of Figs.~\ref{fig:si} and~\ref{fig:si_vector} that hold more than one bound, each bound drawn on its own. Each excludes the couplings above its line, or inside its closed outline. Where several lines of one kind run close together, one label names their kind; \tabl{bounds} lists their sources. Our limit is from present data, with the flavor composition at the sources fitted. See Appendix~\ref{app:bounds} for details.}
 \label{fig:bounds_si}
\end{figure*}

\subsubsection{Secret interactions}

Figure~\ref{fig:bounds_si} shows, one by one, the bounds in the panels of Figs.~\ref{fig:si} and~\ref{fig:si_vector} that hold more than one.
The laboratory bounds come from meson, $\tau$, and $Z$ decays~\cite{Blinov:2019gcj, Brdar:2020nbj}, from $0\nu\beta\beta$ with emission of the mediator~\cite{Brune:2018sab}, and from the invisible width of the $Z$ boson~\cite{Laha:2013xua}.
The last one, $g < 0.03$~\cite{Laha:2013xua}, depends only weakly on $M$, so we draw it at every mass up to 100~MeV. For a vector coupled to one flavor, we weaken it by $\sqrt{3}$, a conservative rescaling.

The astrophysical bounds come from SN 1987A and from high-energy neutrinos.
SN 1987A bounds the mediators that its core would emit and that would decay into neutrinos more energetic than those observed~\cite{Fiorillo:2022cdq, Akita:2023iwq}.
It also bounds the scatterings of its neutrinos on the relic ones during their propagation~\cite{Kolb:1987qy, Shalgar:2019rqe}, and the interactions among neutrinos in its core~\cite{Shalgar:2019rqe}.
High-energy neutrinos bound the coupling through their collisions with the relic neutrinos: IceCube's HESE events~\cite{Esteban:2021tub, Bustamante:2020mep}, the KM3NeT event KM3-230213A together with IceCube's starting tracks~\cite{He:2025bex}, point sources~\cite{Franklin:2024amy}, and TXS 0506+056~\cite{Kelly:2018tyg}.
The bound from the neutrinos of NGC 1068~\cite{Hyde:2023eph} is weaker than ours, so we do not draw it.

If they reach equilibrium with the neutrinos, Big-Bang nucleosynthesis excludes a scalar with Majorana neutrinos lighter than 2.3~MeV~\cite{Blinov:2019gcj} and, with the CMB, a vector lighter than 8.3~MeV~\cite{Sabti:2019mhn}.
For the scalar, the bound falls to 1.3~MeV if strong self-interactions change the baryon density inferred from the CMB.
We draw both above ten times the coupling that we estimate for the dark portal.
Planck data exclude mediators produced from the neutrinos after they decouple, which add radiation~\cite{Li:2023puz}, eV-scale mediators that reach equilibrium near recombination~\cite{Sandner:2023ptm}, and a scalar lighter than about $10^{-3}$~eV that keeps the neutrinos from streaming freely~\cite{Venzor:2022hql, Forastieri:2019cuf}.
We also show an earlier CMB bound~\cite{Archidiacono:2013dua}.

With Dirac neutrinos, the right-handed neutrinos that the scalar creates add radiation.
Scatterings of neutrinos into right-handed neutrinos through the scalar, at a rate proportional to $G^4 T$ at temperature $T$, bring them into equilibrium before the neutrinos decouple if $G \gtrsim 10^{-4}$, for $M$ below 100~MeV (our estimate).
They then add about one neutrino species for each flavor coupled, which Planck excludes~\cite{Planck:2018vyg}.
For a massless or light mediator, \Refs~\cite{Masso:1994ww, Babu:2019iml} estimate stronger bounds.
\Ref~\cite{Luo:2020fdt} computes the bound from 100~MeV up, which we show.

We convert every bound to our coupling $G_{\alpha\beta}$: those of \Refs~\cite{Blinov:2019gcj, Brdar:2020nbj, Esteban:2021tub, He:2025bex, Franklin:2024amy, Fiorillo:2022cdq, Akita:2023iwq, Laha:2013xua, Luo:2020fdt, Babu:2019iml} equal ours, those of \Refs~\cite{Li:2023puz, Hyde:2023eph} for the scalar are half of ours, and \Refs~\cite{Sandner:2023ptm, Venzor:2022hql} use other normalizations~\cite{Forastieri:2019cuf} that we convert.
The compilation of \Ref~\cite{Berryman:2022hds} does not state its normalization, but its laboratory bounds agree with those of \Ref~\cite{Blinov:2019gcj}, so we take it to be ours.

We leave out five more bounds.
The bound from $W \to \ell \nu V$ decays~\cite{Dror:2017nsg}, enhanced by $(m_W/M)^2$ through the longitudinal mode, assumes the coupling up to the $W$ mass, while at our limits it breaks perturbative unitarity below about 1~GeV.
The bound of \Ref~\cite{Foroughi-Abari:2025mhj} on a scalar coupled to $\nu_\tau$ needs a heavy scalar triplet, absent from our model.
\Ref~\cite{Luo:2020sho} treats only contact interactions, for mediators far heavier than ours.
\Refs~\cite{Noriega:2025ulc, Kaplan:2024ydw} bound couplings far below the axes of \figu{si}.

\section{IceCube's MeV preference}
\label{app:preference}

\begin{figure}[t!]
 \centering
 \includegraphics[width=\columnwidth]{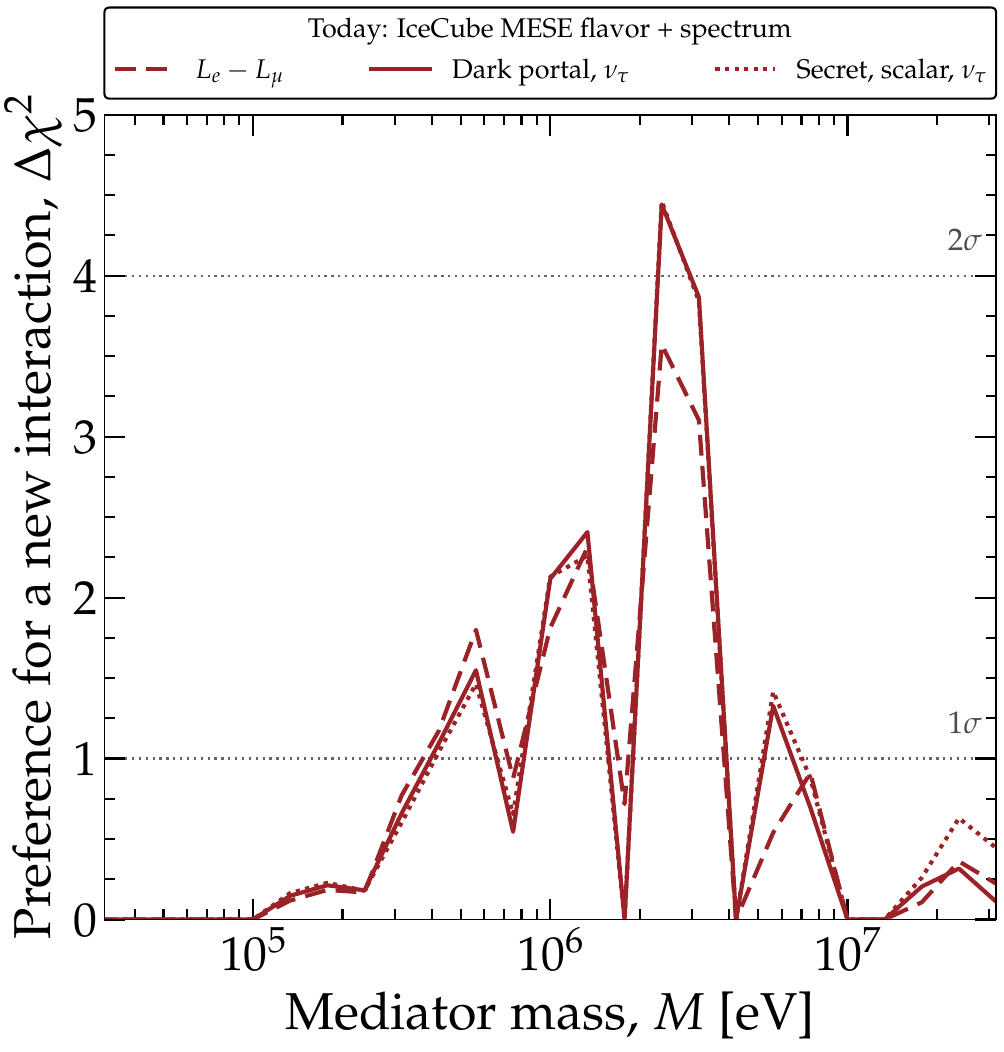}
 \caption{\textbf{\textit{How much present IceCube data prefer a new mediator to no new interaction, versus its mass.}} At each mass, the preference is the $\chi^2$ without a new interaction minus the lowest $\chi^2$ over the coupling, with the flavor composition at the sources fitted. The preference does not reach $3\sigma$ at any mass. See Sec.~\ref{sec:limits} for details.}
 \label{fig:discovery}
\end{figure}

Figure~\ref{fig:discovery} shows how much present data prefer a mediator of each mass to no new interaction, for one mediator of each family.
The data prefer MeV masses, where absorption on $\nu_2$ and $\nu_3$ removes neutrinos with energies from about a TeV to a few hundred TeV.
Across our 21 models with MeV masses, the preferred mass is 2.4--3.2~MeV, with $\Delta\chi^2$ from 2.0 to 6.6.
The families give similar preferences because their resonances fall at the same energies, $M^2/(2m_r)$.
At the preferred masses, the resonance on the relic $\nu_2$ falls at about 300~TeV, where IceCube's spectrum has a deficit~\cite{IceCube:2025ewu}.
For the same reason, our limits are weakest at these masses and strongest at the neighboring ones, which the data do not prefer.

No preference reaches $3\sigma$, so present data show no evidence of a new interaction.
At the preferred masses, existing bounds exclude the best-fit couplings in every model but the scalar with Majorana neutrinos.
For $L_e - L_\alpha$, laboratory and astrophysical bounds exclude them~\cite{Bauer:2018onh, Coloma:2022umy, Ilten:2018crw, Baruch:2022esd}.
For the dark portal and the vector of secret interactions, only Big-Bang nucleosynthesis and the CMB do, in a standard cosmology~\cite{Sabti:2019mhn}.
For the scalar with Dirac neutrinos, only the CMB does, through the right-handed neutrinos that the scalar creates (Appendix~\ref{app:bounds}).
For the scalar with Majorana neutrinos, the preferred masses lie above 2.3~MeV, below which nucleosynthesis excludes it~\cite{Blinov:2019gcj}.
Laboratory bounds exclude its best-fit coupling only when it couples to all flavors, at 2.4~MeV~\cite{Blinov:2019gcj}.
The future telescopes would test the preference in every model.
Their forecast limits lie 0.9 to 2.6 orders of magnitude below the best-fit couplings.

\section{Where the earlier estimate and our limits part}
\label{app:provenance}

\begin{figure}[t!]
 \centering
 \includegraphics[width=\columnwidth]{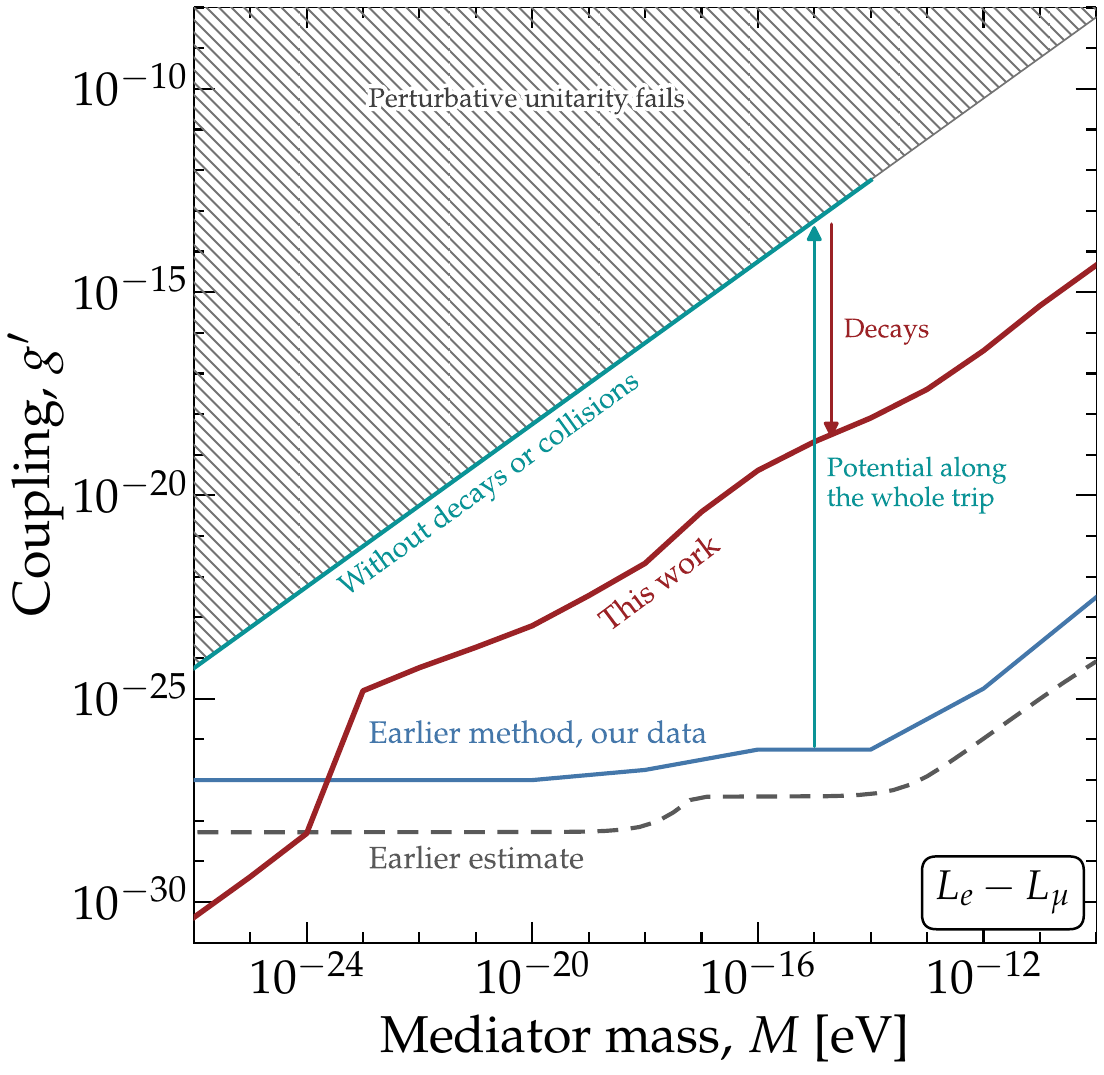}
 \caption{\textbf{\textit{Where the earlier estimate and our limits on $L_e - L_\mu$ part.}} Limits at 95\%~C.L.\ for pion-decay sources and IceCube's flavor composition and spectrum, from the earlier estimate~\cite{Agarwalla:2023sng} to ours, one ingredient at a time. The arrows follow the two steps at $10^{-15}$~eV. Without decays or collisions, no coupling below the teal line is disfavored; at $10^{-12}$ and $10^{-10}$~eV, none is disfavored up to $10^{-12}$, the largest coupling that we computed. See Sec.~\ref{sec:results} and Appendix~\ref{app:provenance} for details.}
 \label{fig:provenance}
\end{figure}

Figure~\ref{fig:provenance} shows how the limits on $L_e - L_\mu$ change from the earlier estimate~\cite{Agarwalla:2023sng} to ours, one ingredient at a time, for pion-decay sources and IceCube's flavor composition and spectrum.
First, we keep its method, which evaluates the potential at the detector and applies it along the whole trip, but fit our data.
The limits weaken by 1.1 to 1.6 orders of magnitude in the coupling.
Second, we follow the potential along the whole trip, without decays or collisions.
The flavor composition then stays near the standard one, for the reason given in Sec.~\ref{sec:effects}, so no coupling up to our limits is disfavored.
Third, we add the decays and the collisions with the relics, which give our limits.
From $10^{-22}$ to $10^{-10}$~eV, the decays set them, 3 to 8 orders of magnitude weaker than those of the earlier method with our data.
At lighter masses, the decays and the scatterings on the relics disfavor couplings that the potential alone leaves allowed.

\input{refs.bbl}

\end{document}

%% file: refs.bbl
%

%% file: main.bbl
\begin{thebibliography}{161}%
\makeatletter
\providecommand \@ifxundefined [1]{%
 \@ifx{#1\undefined}
}%
\providecommand \@ifnum [1]{%
 \ifnum #1\expandafter \@firstoftwo
 \else \expandafter \@secondoftwo
 \fi
}%
\providecommand \@ifx [1]{%
 \ifx #1\expandafter \@firstoftwo
 \else \expandafter \@secondoftwo
 \fi
}%
\providecommand \natexlab [1]{#1}%
\providecommand \enquote  [1]{``#1''}%
\providecommand \bibnamefont  [1]{#1}%
\providecommand \bibfnamefont [1]{#1}%
\providecommand \citenamefont [1]{#1}%
\providecommand \href@noop [0]{\@secondoftwo}%
\providecommand \href [0]{\begingroup \@sanitize@url \@href}%
\providecommand \@href[1]{\@@startlink{#1}\@@href}%
\providecommand \@@href[1]{\endgroup#1\@@endlink}%
\providecommand \@sanitize@url [0]{\catcode `\\12\catcode `\$12\catcode `\&12\catcode `\#12\catcode `\^12\catcode `\_12\catcode `\%12\relax}%
\providecommand \@@startlink[1]{}%
\providecommand \@@endlink[0]{}%
\providecommand \url  [0]{\begingroup\@sanitize@url \@url }%
\providecommand \@url [1]{\endgroup\@href {#1}{\urlprefix }}%
\providecommand \urlprefix  [0]{URL }%
\providecommand \Eprint [0]{\href }%
\providecommand \doibase [0]{https://doi.org/}%
\providecommand \selectlanguage [0]{\@gobble}%
\providecommand \bibinfo  [0]{\@secondoftwo}%
\providecommand \bibfield  [0]{\@secondoftwo}%
\providecommand \translation [1]{[#1]}%
\providecommand \BibitemOpen [0]{}%
\providecommand \bibitemStop [0]{}%
\providecommand \bibitemNoStop [0]{.\EOS\space}%
\providecommand \EOS [0]{\spacefactor3000\relax}%
\providecommand \BibitemShut  [1]{\csname bibitem#1\endcsname}%
\let\auto@bib@innerbib\@empty
\bibitem [{\citenamefont {He}\ \emph {et~al.}(1991{\natexlab{a}})\citenamefont {He}, \citenamefont {Joshi}, \citenamefont {Lew},\ and\ \citenamefont {Volkas}}]{He:1990pn}%
  \BibitemOpen
  \bibfield  {author} {\bibinfo {author} {\bibfnamefont {X.~G.}\ \bibnamefont {He}}, \bibinfo {author} {\bibfnamefont {G.~C.}\ \bibnamefont {Joshi}}, \bibinfo {author} {\bibfnamefont {H.}~\bibnamefont {Lew}},\ and\ \bibinfo {author} {\bibfnamefont {R.~R.}\ \bibnamefont {Volkas}},\ }\bibfield  {title} {\bibinfo {title} {{New $Z'$ phenomenology}},\ }\href {https://doi.org/10.1103/PhysRevD.43.R22} {\bibfield  {journal} {\bibinfo  {journal} {Phys. Rev. D}\ }\textbf {\bibinfo {volume} {43}},\ \bibinfo {pages} {22} (\bibinfo {year} {1991}{\natexlab{a}})}\BibitemShut {NoStop}%
\bibitem [{\citenamefont {Foot}(1991)}]{Foot:1990mn}%
  \BibitemOpen
  \bibfield  {author} {\bibinfo {author} {\bibfnamefont {R.}~\bibnamefont {Foot}},\ }\bibfield  {title} {\bibinfo {title} {{New physics from electric charge quantization?}},\ }\href {https://doi.org/10.1142/S0217732391000543} {\bibfield  {journal} {\bibinfo  {journal} {Mod. Phys. Lett. A}\ }\textbf {\bibinfo {volume} {6}},\ \bibinfo {pages} {527} (\bibinfo {year} {1991})}\BibitemShut {NoStop}%
\bibitem [{\citenamefont {He}\ \emph {et~al.}(1991{\natexlab{b}})\citenamefont {He}, \citenamefont {Joshi}, \citenamefont {Lew},\ and\ \citenamefont {Volkas}}]{He:1991qd}%
  \BibitemOpen
  \bibfield  {author} {\bibinfo {author} {\bibfnamefont {X.-G.}\ \bibnamefont {He}}, \bibinfo {author} {\bibfnamefont {G.~C.}\ \bibnamefont {Joshi}}, \bibinfo {author} {\bibfnamefont {H.}~\bibnamefont {Lew}},\ and\ \bibinfo {author} {\bibfnamefont {R.~R.}\ \bibnamefont {Volkas}},\ }\bibfield  {title} {\bibinfo {title} {{Simplest $Z'$ model}},\ }\href {https://doi.org/10.1103/PhysRevD.44.2118} {\bibfield  {journal} {\bibinfo  {journal} {Phys. Rev. D}\ }\textbf {\bibinfo {volume} {44}},\ \bibinfo {pages} {2118} (\bibinfo {year} {1991}{\natexlab{b}})}\BibitemShut {NoStop}%
\bibitem [{\citenamefont {Bertuzzo}\ \emph {et~al.}(2018)\citenamefont {Bertuzzo}, \citenamefont {Jana}, \citenamefont {Machado},\ and\ \citenamefont {Zukanovich~Funchal}}]{Bertuzzo:2018itn}%
  \BibitemOpen
  \bibfield  {author} {\bibinfo {author} {\bibfnamefont {E.}~\bibnamefont {Bertuzzo}}, \bibinfo {author} {\bibfnamefont {S.}~\bibnamefont {Jana}}, \bibinfo {author} {\bibfnamefont {P.~A.~N.}\ \bibnamefont {Machado}},\ and\ \bibinfo {author} {\bibfnamefont {R.}~\bibnamefont {Zukanovich~Funchal}},\ }\bibfield  {title} {\bibinfo {title} {{Dark neutrino portal to explain MiniBooNE excess}},\ }\href {https://doi.org/10.1103/PhysRevLett.121.241801} {\bibfield  {journal} {\bibinfo  {journal} {Phys. Rev. Lett.}\ }\textbf {\bibinfo {volume} {121}},\ \bibinfo {pages} {241801} (\bibinfo {year} {2018})},\ \Eprint {https://arxiv.org/abs/1807.09877} {arXiv:1807.09877 [hep-ph]} \BibitemShut {NoStop}%
\bibitem [{\citenamefont {Jana}\ and\ \citenamefont {Swain}(2026)}]{Jana:2026pwx}%
  \BibitemOpen
  \bibfield  {author} {\bibinfo {author} {\bibfnamefont {S.}~\bibnamefont {Jana}}\ and\ \bibinfo {author} {\bibfnamefont {P.}~\bibnamefont {Swain}},\ }\bibfield  {title} {\bibinfo {title} {{Probing neutrinophilic long-range forces at DUNE}},\ }\href@noop {} {\  (\bibinfo {year} {2026})},\ \Eprint {https://arxiv.org/abs/2607.04441} {arXiv:2607.04441 [hep-ph]} \BibitemShut {NoStop}%
\bibitem [{\citenamefont {Berryman}\ \emph {et~al.}(2023)\citenamefont {Berryman} \emph {et~al.}}]{Berryman:2022hds}%
  \BibitemOpen
  \bibfield  {author} {\bibinfo {author} {\bibfnamefont {J.~M.}\ \bibnamefont {Berryman}} \emph {et~al.},\ }\bibfield  {title} {\bibinfo {title} {{Neutrino self-interactions: a white paper}},\ }\href {https://doi.org/10.1016/j.dark.2023.101267} {\bibfield  {journal} {\bibinfo  {journal} {Phys. Dark Univ.}\ }\textbf {\bibinfo {volume} {42}},\ \bibinfo {pages} {101267} (\bibinfo {year} {2023})},\ \Eprint {https://arxiv.org/abs/2203.01955} {arXiv:2203.01955 [hep-ph]} \BibitemShut {NoStop}%
\bibitem [{\citenamefont {Bauer}\ \emph {et~al.}(2018)\citenamefont {Bauer}, \citenamefont {Foldenauer},\ and\ \citenamefont {Jaeckel}}]{Bauer:2018onh}%
  \BibitemOpen
  \bibfield  {author} {\bibinfo {author} {\bibfnamefont {M.}~\bibnamefont {Bauer}}, \bibinfo {author} {\bibfnamefont {P.}~\bibnamefont {Foldenauer}},\ and\ \bibinfo {author} {\bibfnamefont {J.}~\bibnamefont {Jaeckel}},\ }\bibfield  {title} {\bibinfo {title} {{Hunting all the hidden photons}},\ }\href {https://doi.org/10.1007/JHEP07(2018)094} {\bibfield  {journal} {\bibinfo  {journal} {JHEP}\ }\textbf {\bibinfo {volume} {07}}\bibfield  {number} {\bibinfo  {number} { (2018)},\ \bibinfo {pages} {094}},\ }\Eprint {https://arxiv.org/abs/1803.05466} {arXiv:1803.05466 [hep-ph]} \BibitemShut {NoStop}%
\bibitem [{\citenamefont {Coloma}\ \emph {et~al.}(2021)\citenamefont {Coloma}, \citenamefont {Gonz{\'a}lez-Garc{\'\i}a},\ and\ \citenamefont {Maltoni}}]{Coloma:2020gfv}%
  \BibitemOpen
  \bibfield  {author} {\bibinfo {author} {\bibfnamefont {P.}~\bibnamefont {Coloma}}, \bibinfo {author} {\bibfnamefont {M.~C.}\ \bibnamefont {Gonz{\'a}lez-Garc{\'\i}a}},\ and\ \bibinfo {author} {\bibfnamefont {M.}~\bibnamefont {Maltoni}},\ }\bibfield  {title} {\bibinfo {title} {{Neutrino oscillation constraints on $U(1)'$ models: from non-standard interactions to long-range forces}},\ }\href {https://doi.org/10.1007/JHEP01(2021)114} {\bibfield  {journal} {\bibinfo  {journal} {JHEP}\ }\textbf {\bibinfo {volume} {01}}\bibfield  {number} {\bibinfo  {number} { (2021)},\ \bibinfo {pages} {114}},\ }\bibinfo {note} {[Erratum: JHEP 11, 115 (2022)]},\ \Eprint {https://arxiv.org/abs/2009.14220} {arXiv:2009.14220 [hep-ph]} \BibitemShut {NoStop}%
\bibitem [{\citenamefont {Blinov}\ \emph {et~al.}(2019)\citenamefont {Blinov}, \citenamefont {Kelly}, \citenamefont {Krnjaic},\ and\ \citenamefont {McDermott}}]{Blinov:2019gcj}%
  \BibitemOpen
  \bibfield  {author} {\bibinfo {author} {\bibfnamefont {N.}~\bibnamefont {Blinov}}, \bibinfo {author} {\bibfnamefont {K.~J.}\ \bibnamefont {Kelly}}, \bibinfo {author} {\bibfnamefont {G.~Z.}\ \bibnamefont {Krnjaic}},\ and\ \bibinfo {author} {\bibfnamefont {S.~D.}\ \bibnamefont {McDermott}},\ }\bibfield  {title} {\bibinfo {title} {{Constraining the self-interacting neutrino interpretation of the Hubble tension}},\ }\href {https://doi.org/10.1103/PhysRevLett.123.191102} {\bibfield  {journal} {\bibinfo  {journal} {Phys. Rev. Lett.}\ }\textbf {\bibinfo {volume} {123}},\ \bibinfo {pages} {191102} (\bibinfo {year} {2019})},\ \Eprint {https://arxiv.org/abs/1905.02727} {arXiv:1905.02727 [astro-ph.CO]} \BibitemShut {NoStop}%
\bibitem [{\citenamefont {Escudero}\ and\ \citenamefont {Fairbairn}(2019)}]{Escudero:2019gfk}%
  \BibitemOpen
  \bibfield  {author} {\bibinfo {author} {\bibfnamefont {M.}~\bibnamefont {Escudero}}\ and\ \bibinfo {author} {\bibfnamefont {M.}~\bibnamefont {Fairbairn}},\ }\bibfield  {title} {\bibinfo {title} {{Cosmological constraints on invisible neutrino decays revisited}},\ }\href {https://doi.org/10.1103/PhysRevD.100.103531} {\bibfield  {journal} {\bibinfo  {journal} {Phys. Rev. D}\ }\textbf {\bibinfo {volume} {100}},\ \bibinfo {pages} {103531} (\bibinfo {year} {2019})},\ \Eprint {https://arxiv.org/abs/1907.05425} {arXiv:1907.05425 [hep-ph]} \BibitemShut {NoStop}%
\bibitem [{\citenamefont {Dror}(2020)}]{Dror:2020fbh}%
  \BibitemOpen
  \bibfield  {author} {\bibinfo {author} {\bibfnamefont {J.~A.}\ \bibnamefont {Dror}},\ }\bibfield  {title} {\bibinfo {title} {{Discovering leptonic forces using nonconserved currents}},\ }\href {https://doi.org/10.1103/PhysRevD.101.095013} {\bibfield  {journal} {\bibinfo  {journal} {Phys. Rev. D}\ }\textbf {\bibinfo {volume} {101}},\ \bibinfo {pages} {095013} (\bibinfo {year} {2020})},\ \Eprint {https://arxiv.org/abs/2004.04750} {arXiv:2004.04750 [hep-ph]} \BibitemShut {NoStop}%
\bibitem [{\citenamefont {Ackermann}\ \emph {et~al.}(2022)\citenamefont {Ackermann} \emph {et~al.}}]{Ackermann:2022rqc}%
  \BibitemOpen
  \bibfield  {author} {\bibinfo {author} {\bibfnamefont {M.}~\bibnamefont {Ackermann}} \emph {et~al.},\ }\bibfield  {title} {\bibinfo {title} {{High-energy and ultra-high-energy neutrinos: a Snowmass white paper}},\ }\href {https://doi.org/10.1016/j.jheap.2022.08.001} {\bibfield  {journal} {\bibinfo  {journal} {JHEAp}\ }\textbf {\bibinfo {volume} {36}},\ \bibinfo {pages} {55} (\bibinfo {year} {2022})},\ \Eprint {https://arxiv.org/abs/2203.08096} {arXiv:2203.08096 [hep-ph]} \BibitemShut {NoStop}%
\bibitem [{\citenamefont {Arg{\"u}elles}\ \emph {et~al.}(2023)\citenamefont {Arg{\"u}elles} \emph {et~al.}}]{Arguelles:2022tki}%
  \BibitemOpen
  \bibfield  {author} {\bibinfo {author} {\bibfnamefont {C.~A.}\ \bibnamefont {Arg{\"u}elles}} \emph {et~al.},\ }\bibfield  {title} {\bibinfo {title} {{Snowmass white paper: beyond the Standard Model effects on neutrino flavor}},\ }\href {https://doi.org/10.1140/epjc/s10052-022-11049-7} {\bibfield  {journal} {\bibinfo  {journal} {Eur. Phys. J. C}\ }\textbf {\bibinfo {volume} {83}},\ \bibinfo {pages} {15} (\bibinfo {year} {2023})},\ \Eprint {https://arxiv.org/abs/2203.10811} {arXiv:2203.10811 [hep-ph]} \BibitemShut {NoStop}%
\bibitem [{\citenamefont {Aartsen}\ \emph {et~al.}(2013)\citenamefont {Aartsen} \emph {et~al.}}]{IceCube:2013low}%
  \BibitemOpen
  \bibfield  {author} {\bibinfo {author} {\bibfnamefont {M.~G.}\ \bibnamefont {Aartsen}} \emph {et~al.} (\bibinfo {collaboration} {IceCube}),\ }\bibfield  {title} {\bibinfo {title} {{Evidence for high-energy extraterrestrial neutrinos at the IceCube detector}},\ }\href {https://doi.org/10.1126/science.1242856} {\bibfield  {journal} {\bibinfo  {journal} {Science}\ }\textbf {\bibinfo {volume} {342}},\ \bibinfo {pages} {1242856} (\bibinfo {year} {2013})},\ \Eprint {https://arxiv.org/abs/1311.5238} {arXiv:1311.5238 [astro-ph.HE]} \BibitemShut {NoStop}%
\bibitem [{\citenamefont {Abbasi}\ \emph {et~al.}(2026{\natexlab{a}})\citenamefont {Abbasi} \emph {et~al.}}]{IceCube:2025tgp}%
  \BibitemOpen
  \bibfield  {author} {\bibinfo {author} {\bibfnamefont {R.}~\bibnamefont {Abbasi}} \emph {et~al.} (\bibinfo {collaboration} {IceCube}),\ }\bibfield  {title} {\bibinfo {title} {{Evidence for a spectral break or curvature in the spectrum of astrophysical neutrinos from 5 TeV to 10 PeV}},\ }\href {https://doi.org/10.1103/2gh9-d4q7} {\bibfield  {journal} {\bibinfo  {journal} {Phys. Rev. Lett.}\ }\textbf {\bibinfo {volume} {136}},\ \bibinfo {pages} {121002} (\bibinfo {year} {2026}{\natexlab{a}})},\ \Eprint {https://arxiv.org/abs/2507.22233} {arXiv:2507.22233 [astro-ph.HE]} \BibitemShut {NoStop}%
\bibitem [{\citenamefont {Abbasi}\ \emph {et~al.}(2026{\natexlab{b}})\citenamefont {Abbasi} \emph {et~al.}}]{IceCube:2025ewu}%
  \BibitemOpen
  \bibfield  {author} {\bibinfo {author} {\bibfnamefont {R.}~\bibnamefont {Abbasi}} \emph {et~al.} (\bibinfo {collaboration} {IceCube}),\ }\bibfield  {title} {\bibinfo {title} {{Improved measurements of the TeV--PeV extragalactic neutrino spectrum from joint analyses of IceCube tracks and cascades}},\ }\href {https://doi.org/10.1103/4n6v-r7n4} {\bibfield  {journal} {\bibinfo  {journal} {Phys. Rev. D}\ }\textbf {\bibinfo {volume} {113}},\ \bibinfo {pages} {062002} (\bibinfo {year} {2026}{\natexlab{b}})},\ \Eprint {https://arxiv.org/abs/2507.22234} {arXiv:2507.22234 [astro-ph.HE]} \BibitemShut {NoStop}%
\bibitem [{\citenamefont {Abbasi}\ \emph {et~al.}(2026{\natexlab{c}})\citenamefont {Abbasi} \emph {et~al.}}]{IceCube:2025ole}%
  \BibitemOpen
  \bibfield  {author} {\bibinfo {author} {\bibfnamefont {R.}~\bibnamefont {Abbasi}} \emph {et~al.} (\bibinfo {collaboration} {IceCube}),\ }\bibfield  {title} {\bibinfo {title} {{Characterization of the three-flavor composition of cosmic neutrinos with IceCube}},\ }\href {https://doi.org/10.1103/vntd-m133} {\bibfield  {journal} {\bibinfo  {journal} {Phys. Rev. Lett.}\ }\textbf {\bibinfo {volume} {137}},\ \bibinfo {pages} {081002} (\bibinfo {year} {2026}{\natexlab{c}})},\ \Eprint {https://arxiv.org/abs/2510.24957} {arXiv:2510.24957 [astro-ph.HE]} \BibitemShut {NoStop}%
\bibitem [{\citenamefont {Bustamante}\ and\ \citenamefont {Agarwalla}(2019)}]{Bustamante:2018mzu}%
  \BibitemOpen
  \bibfield  {author} {\bibinfo {author} {\bibfnamefont {M.}~\bibnamefont {Bustamante}}\ and\ \bibinfo {author} {\bibfnamefont {S.~K.}\ \bibnamefont {Agarwalla}},\ }\bibfield  {title} {\bibinfo {title} {{Universe's worth of electrons to probe long-range interactions of high-energy astrophysical neutrinos}},\ }\href {https://doi.org/10.1103/PhysRevLett.122.061103} {\bibfield  {journal} {\bibinfo  {journal} {Phys. Rev. Lett.}\ }\textbf {\bibinfo {volume} {122}},\ \bibinfo {pages} {061103} (\bibinfo {year} {2019})},\ \Eprint {https://arxiv.org/abs/1808.02042} {arXiv:1808.02042 [astro-ph.HE]} \BibitemShut {NoStop}%
\bibitem [{\citenamefont {Agarwalla}\ \emph {et~al.}(2023)\citenamefont {Agarwalla}, \citenamefont {Bustamante}, \citenamefont {Das},\ and\ \citenamefont {Narang}}]{Agarwalla:2023sng}%
  \BibitemOpen
  \bibfield  {author} {\bibinfo {author} {\bibfnamefont {S.~K.}\ \bibnamefont {Agarwalla}}, \bibinfo {author} {\bibfnamefont {M.}~\bibnamefont {Bustamante}}, \bibinfo {author} {\bibfnamefont {S.}~\bibnamefont {Das}},\ and\ \bibinfo {author} {\bibfnamefont {A.}~\bibnamefont {Narang}},\ }\bibfield  {title} {\bibinfo {title} {{Present and future constraints on flavor-dependent long-range interactions of high-energy astrophysical neutrinos}},\ }\href {https://doi.org/10.1007/JHEP08(2023)113} {\bibfield  {journal} {\bibinfo  {journal} {JHEP}\ }\textbf {\bibinfo {volume} {08}}\bibfield  {number} {\bibinfo  {number} { (2023)},\ \bibinfo {pages} {113}},\ }\Eprint {https://arxiv.org/abs/2305.03675} {arXiv:2305.03675 [hep-ph]} \BibitemShut {NoStop}%
\bibitem [{\citenamefont {Beacom}\ \emph {et~al.}(2003{\natexlab{a}})\citenamefont {Beacom}, \citenamefont {Bell}, \citenamefont {Hooper}, \citenamefont {Pakvasa},\ and\ \citenamefont {Weiler}}]{Beacom:2002vi}%
  \BibitemOpen
  \bibfield  {author} {\bibinfo {author} {\bibfnamefont {J.~F.}\ \bibnamefont {Beacom}}, \bibinfo {author} {\bibfnamefont {N.~F.}\ \bibnamefont {Bell}}, \bibinfo {author} {\bibfnamefont {D.}~\bibnamefont {Hooper}}, \bibinfo {author} {\bibfnamefont {S.}~\bibnamefont {Pakvasa}},\ and\ \bibinfo {author} {\bibfnamefont {T.~J.}\ \bibnamefont {Weiler}},\ }\bibfield  {title} {\bibinfo {title} {{Decay of high-energy astrophysical neutrinos}},\ }\href {https://doi.org/10.1103/PhysRevLett.90.181301} {\bibfield  {journal} {\bibinfo  {journal} {Phys. Rev. Lett.}\ }\textbf {\bibinfo {volume} {90}},\ \bibinfo {pages} {181301} (\bibinfo {year} {2003}{\natexlab{a}})},\ \Eprint {https://arxiv.org/abs/hep-ph/0211305} {arXiv:hep-ph/0211305} \BibitemShut {NoStop}%
\bibitem [{\citenamefont {Shoemaker}\ and\ \citenamefont {Murase}(2016)}]{Shoemaker:2015qul}%
  \BibitemOpen
  \bibfield  {author} {\bibinfo {author} {\bibfnamefont {I.~M.}\ \bibnamefont {Shoemaker}}\ and\ \bibinfo {author} {\bibfnamefont {K.}~\bibnamefont {Murase}},\ }\bibfield  {title} {\bibinfo {title} {{Probing BSM neutrino physics with flavor and spectral distortions: prospects for future high-energy neutrino telescopes}},\ }\href {https://doi.org/10.1103/PhysRevD.93.085004} {\bibfield  {journal} {\bibinfo  {journal} {Phys. Rev. D}\ }\textbf {\bibinfo {volume} {93}},\ \bibinfo {pages} {085004} (\bibinfo {year} {2016})},\ \Eprint {https://arxiv.org/abs/1512.07228} {arXiv:1512.07228 [astro-ph.HE]} \BibitemShut {NoStop}%
\bibitem [{\citenamefont {Bustamante}\ \emph {et~al.}(2017)\citenamefont {Bustamante}, \citenamefont {Beacom},\ and\ \citenamefont {Murase}}]{Bustamante:2016ciw}%
  \BibitemOpen
  \bibfield  {author} {\bibinfo {author} {\bibfnamefont {M.}~\bibnamefont {Bustamante}}, \bibinfo {author} {\bibfnamefont {J.~F.}\ \bibnamefont {Beacom}},\ and\ \bibinfo {author} {\bibfnamefont {K.}~\bibnamefont {Murase}},\ }\bibfield  {title} {\bibinfo {title} {{Testing decay of astrophysical neutrinos with incomplete information}},\ }\href {https://doi.org/10.1103/PhysRevD.95.063013} {\bibfield  {journal} {\bibinfo  {journal} {Phys. Rev. D}\ }\textbf {\bibinfo {volume} {95}},\ \bibinfo {pages} {063013} (\bibinfo {year} {2017})},\ \Eprint {https://arxiv.org/abs/1610.02096} {arXiv:1610.02096 [astro-ph.HE]} \BibitemShut {NoStop}%
\bibitem [{\citenamefont {Denton}\ and\ \citenamefont {Tamborra}(2018)}]{Denton:2018aml}%
  \BibitemOpen
  \bibfield  {author} {\bibinfo {author} {\bibfnamefont {P.~B.}\ \bibnamefont {Denton}}\ and\ \bibinfo {author} {\bibfnamefont {I.}~\bibnamefont {Tamborra}},\ }\bibfield  {title} {\bibinfo {title} {{Invisible neutrino decay could resolve IceCube{\textquoteright}s track and cascade tension}},\ }\href {https://doi.org/10.1103/PhysRevLett.121.121802} {\bibfield  {journal} {\bibinfo  {journal} {Phys. Rev. Lett.}\ }\textbf {\bibinfo {volume} {121}},\ \bibinfo {pages} {121802} (\bibinfo {year} {2018})},\ \Eprint {https://arxiv.org/abs/1805.05950} {arXiv:1805.05950 [hep-ph]} \BibitemShut {NoStop}%
\bibitem [{\citenamefont {Bustamante}(2020)}]{Bustamante:2020niz}%
  \BibitemOpen
  \bibfield  {author} {\bibinfo {author} {\bibfnamefont {M.}~\bibnamefont {Bustamante}},\ }\bibfield  {title} {\bibinfo {title} {{New limits on neutrino decay from the Glashow resonance of high-energy cosmic neutrinos}},\ }\href@noop {} {\  (\bibinfo {year} {2020})},\ \Eprint {https://arxiv.org/abs/2004.06844} {arXiv:2004.06844 [astro-ph.HE]} \BibitemShut {NoStop}%
\bibitem [{\citenamefont {Ng}\ and\ \citenamefont {Beacom}(2014)}]{Ng:2014pca}%
  \BibitemOpen
  \bibfield  {author} {\bibinfo {author} {\bibfnamefont {K.~C.~Y.}\ \bibnamefont {Ng}}\ and\ \bibinfo {author} {\bibfnamefont {J.~F.}\ \bibnamefont {Beacom}},\ }\bibfield  {title} {\bibinfo {title} {{Cosmic neutrino cascades from secret neutrino interactions}},\ }\href {https://doi.org/10.1103/PhysRevD.90.065035} {\bibfield  {journal} {\bibinfo  {journal} {Phys. Rev. D}\ }\textbf {\bibinfo {volume} {90}},\ \bibinfo {pages} {065035} (\bibinfo {year} {2014})},\ \bibinfo {note} {[Erratum: Phys.~Rev.~D 90, 089904 (2014)]},\ \Eprint {https://arxiv.org/abs/1404.2288} {arXiv:1404.2288 [astro-ph.HE]} \BibitemShut {NoStop}%
\bibitem [{\citenamefont {Ioka}\ and\ \citenamefont {Murase}(2014)}]{Ioka:2014kca}%
  \BibitemOpen
  \bibfield  {author} {\bibinfo {author} {\bibfnamefont {K.}~\bibnamefont {Ioka}}\ and\ \bibinfo {author} {\bibfnamefont {K.}~\bibnamefont {Murase}},\ }\bibfield  {title} {\bibinfo {title} {{IceCube PeV{\textendash}EeV neutrinos and secret interactions of neutrinos}},\ }\href {https://doi.org/10.1093/ptep/ptu090} {\bibfield  {journal} {\bibinfo  {journal} {PTEP}\ }\textbf {\bibinfo {volume} {2014}},\ \bibinfo {pages} {061E01} (\bibinfo {year} {2014})},\ \Eprint {https://arxiv.org/abs/1404.2279} {arXiv:1404.2279 [astro-ph.HE]} \BibitemShut {NoStop}%
\bibitem [{\citenamefont {Bustamante}\ \emph {et~al.}(2020)\citenamefont {Bustamante}, \citenamefont {Rosenstr{\o}m}, \citenamefont {Shalgar},\ and\ \citenamefont {Tamborra}}]{Bustamante:2020mep}%
  \BibitemOpen
  \bibfield  {author} {\bibinfo {author} {\bibfnamefont {M.}~\bibnamefont {Bustamante}}, \bibinfo {author} {\bibfnamefont {C.}~\bibnamefont {Rosenstr{\o}m}}, \bibinfo {author} {\bibfnamefont {S.}~\bibnamefont {Shalgar}},\ and\ \bibinfo {author} {\bibfnamefont {I.}~\bibnamefont {Tamborra}},\ }\bibfield  {title} {\bibinfo {title} {{Bounds on secret neutrino interactions from high-energy astrophysical neutrinos}},\ }\href {https://doi.org/10.1103/PhysRevD.101.123024} {\bibfield  {journal} {\bibinfo  {journal} {Phys. Rev. D}\ }\textbf {\bibinfo {volume} {101}},\ \bibinfo {pages} {123024} (\bibinfo {year} {2020})},\ \Eprint {https://arxiv.org/abs/2001.04994} {arXiv:2001.04994 [astro-ph.HE]} \BibitemShut {NoStop}%
\bibitem [{\citenamefont {Esteban}\ \emph {et~al.}(2021)\citenamefont {Esteban}, \citenamefont {Pandey}, \citenamefont {Brdar},\ and\ \citenamefont {Beacom}}]{Esteban:2021tub}%
  \BibitemOpen
  \bibfield  {author} {\bibinfo {author} {\bibfnamefont {I.}~\bibnamefont {Esteban}}, \bibinfo {author} {\bibfnamefont {S.}~\bibnamefont {Pandey}}, \bibinfo {author} {\bibfnamefont {V.}~\bibnamefont {Brdar}},\ and\ \bibinfo {author} {\bibfnamefont {J.~F.}\ \bibnamefont {Beacom}},\ }\bibfield  {title} {\bibinfo {title} {{Probing secret interactions of astrophysical neutrinos in the high-statistics era}},\ }\href {https://doi.org/10.1103/PhysRevD.104.123014} {\bibfield  {journal} {\bibinfo  {journal} {Phys. Rev. D}\ }\textbf {\bibinfo {volume} {104}},\ \bibinfo {pages} {123014} (\bibinfo {year} {2021})},\ \Eprint {https://arxiv.org/abs/2107.13568} {arXiv:2107.13568 [hep-ph]} \BibitemShut {NoStop}%
\bibitem [{\citenamefont {Bustamante}(2026{\natexlab{a}})}]{NuNewInteractionsCosmicRepo}%
  \BibitemOpen
  \bibfield  {author} {\bibinfo {author} {\bibfnamefont {M.}~\bibnamefont {Bustamante}},\ }\href@noop {} {\bibinfo {title} {{nu-new-interactions-cosmic}}},\ \bibinfo {howpublished} {\url{https://github.com/mbustama/nu-new-interactions-cosmic}} (\bibinfo {year} {2026}{\natexlab{a}})\BibitemShut {NoStop}%
\bibitem [{\citenamefont {Bertuzzo}\ \emph {et~al.}(2019)\citenamefont {Bertuzzo}, \citenamefont {Jana}, \citenamefont {Machado},\ and\ \citenamefont {Zukanovich~Funchal}}]{Bertuzzo:2018ftf}%
  \BibitemOpen
  \bibfield  {author} {\bibinfo {author} {\bibfnamefont {E.}~\bibnamefont {Bertuzzo}}, \bibinfo {author} {\bibfnamefont {S.}~\bibnamefont {Jana}}, \bibinfo {author} {\bibfnamefont {P.~A.~N.}\ \bibnamefont {Machado}},\ and\ \bibinfo {author} {\bibfnamefont {R.}~\bibnamefont {Zukanovich~Funchal}},\ }\bibfield  {title} {\bibinfo {title} {{Neutrino masses and mixings dynamically generated by a light dark sector}},\ }\href {https://doi.org/10.1016/j.physletb.2019.02.023} {\bibfield  {journal} {\bibinfo  {journal} {Phys. Lett. B}\ }\textbf {\bibinfo {volume} {791}},\ \bibinfo {pages} {210} (\bibinfo {year} {2019})},\ \Eprint {https://arxiv.org/abs/1808.02500} {arXiv:1808.02500 [hep-ph]} \BibitemShut {NoStop}%
\bibitem [{\citenamefont {Barenboim}\ \emph {et~al.}(2026)\citenamefont {Barenboim}, \citenamefont {Bustamante},\ and\ \citenamefont {Liu}}]{Barenboim:2026mvn}%
  \BibitemOpen
  \bibfield  {author} {\bibinfo {author} {\bibfnamefont {G.}~\bibnamefont {Barenboim}}, \bibinfo {author} {\bibfnamefont {M.}~\bibnamefont {Bustamante}},\ and\ \bibinfo {author} {\bibfnamefont {Q.}~\bibnamefont {Liu}},\ }\bibfield  {title} {\bibinfo {title} {{Are neutrinos Majorana? Fixed-target and high-energy astrophysical searches decide}},\ }\href@noop {} {\  (\bibinfo {year} {2026})},\ \Eprint {https://arxiv.org/abs/2606.17132} {arXiv:2606.17132 [hep-ph]} \BibitemShut {NoStop}%
\bibitem [{\citenamefont {Lee}\ and\ \citenamefont {Yang}(1955)}]{Lee:1955vk}%
  \BibitemOpen
  \bibfield  {author} {\bibinfo {author} {\bibfnamefont {T.~D.}\ \bibnamefont {Lee}}\ and\ \bibinfo {author} {\bibfnamefont {C.-N.}\ \bibnamefont {Yang}},\ }\bibfield  {title} {\bibinfo {title} {{Conservation of heavy particles and generalized gauge transformations}},\ }\href {https://doi.org/10.1103/PhysRev.98.1501} {\bibfield  {journal} {\bibinfo  {journal} {Phys. Rev.}\ }\textbf {\bibinfo {volume} {98}},\ \bibinfo {pages} {1501} (\bibinfo {year} {1955})}\BibitemShut {NoStop}%
\bibitem [{\citenamefont {Okun}(1996)}]{Okun:1995dn}%
  \BibitemOpen
  \bibfield  {author} {\bibinfo {author} {\bibfnamefont {L.}~\bibnamefont {Okun}},\ }\bibfield  {title} {\bibinfo {title} {{Leptons and photons}},\ }\href {https://doi.org/10.1016/0370-2693(96)00586-2} {\bibfield  {journal} {\bibinfo  {journal} {Phys. Lett. B}\ }\textbf {\bibinfo {volume} {382}},\ \bibinfo {pages} {389} (\bibinfo {year} {1996})},\ \Eprint {https://arxiv.org/abs/hep-ph/9512436} {arXiv:hep-ph/9512436} \BibitemShut {NoStop}%
\bibitem [{\citenamefont {Foot}\ \emph {et~al.}(1990)\citenamefont {Foot}, \citenamefont {Joshi}, \citenamefont {Lew},\ and\ \citenamefont {Volkas}}]{Foot:1990uf}%
  \BibitemOpen
  \bibfield  {author} {\bibinfo {author} {\bibfnamefont {R.}~\bibnamefont {Foot}}, \bibinfo {author} {\bibfnamefont {G.~C.}\ \bibnamefont {Joshi}}, \bibinfo {author} {\bibfnamefont {H.}~\bibnamefont {Lew}},\ and\ \bibinfo {author} {\bibfnamefont {R.~R.}\ \bibnamefont {Volkas}},\ }\bibfield  {title} {\bibinfo {title} {{Charge quantization in the standard model and some of its extensions}},\ }\href {https://doi.org/10.1142/S0217732390003176} {\bibfield  {journal} {\bibinfo  {journal} {Mod. Phys. Lett. A}\ }\textbf {\bibinfo {volume} {5}},\ \bibinfo {pages} {2721} (\bibinfo {year} {1990})}\BibitemShut {NoStop}%
\bibitem [{\citenamefont {Foot}\ \emph {et~al.}(1994)\citenamefont {Foot}, \citenamefont {He}, \citenamefont {Lew},\ and\ \citenamefont {Volkas}}]{Foot:1994vd}%
  \BibitemOpen
  \bibfield  {author} {\bibinfo {author} {\bibfnamefont {R.}~\bibnamefont {Foot}}, \bibinfo {author} {\bibfnamefont {X.~G.}\ \bibnamefont {He}}, \bibinfo {author} {\bibfnamefont {H.}~\bibnamefont {Lew}},\ and\ \bibinfo {author} {\bibfnamefont {R.~R.}\ \bibnamefont {Volkas}},\ }\bibfield  {title} {\bibinfo {title} {{Model for a light $Z'$ boson}},\ }\href {https://doi.org/10.1103/PhysRevD.50.4571} {\bibfield  {journal} {\bibinfo  {journal} {Phys. Rev. D}\ }\textbf {\bibinfo {volume} {50}},\ \bibinfo {pages} {4571} (\bibinfo {year} {1994})},\ \Eprint {https://arxiv.org/abs/hep-ph/9401250} {arXiv:hep-ph/9401250} \BibitemShut {NoStop}%
\bibitem [{\citenamefont {Joshipura}\ and\ \citenamefont {Mohanty}(2004)}]{Joshipura:2003jh}%
  \BibitemOpen
  \bibfield  {author} {\bibinfo {author} {\bibfnamefont {A.~S.}\ \bibnamefont {Joshipura}}\ and\ \bibinfo {author} {\bibfnamefont {S.}~\bibnamefont {Mohanty}},\ }\bibfield  {title} {\bibinfo {title} {{Constraints on flavour-dependent long-range forces from atmospheric neutrino observations at Super-Kamiokande}},\ }\href {https://doi.org/10.1016/j.physletb.2004.01.057} {\bibfield  {journal} {\bibinfo  {journal} {Phys. Lett. B}\ }\textbf {\bibinfo {volume} {584}},\ \bibinfo {pages} {103} (\bibinfo {year} {2004})},\ \Eprint {https://arxiv.org/abs/hep-ph/0310210} {arXiv:hep-ph/0310210} \BibitemShut {NoStop}%
\bibitem [{\citenamefont {Bandyopadhyay}\ \emph {et~al.}(2007)\citenamefont {Bandyopadhyay}, \citenamefont {Dighe},\ and\ \citenamefont {Joshipura}}]{Bandyopadhyay:2006uh}%
  \BibitemOpen
  \bibfield  {author} {\bibinfo {author} {\bibfnamefont {A.}~\bibnamefont {Bandyopadhyay}}, \bibinfo {author} {\bibfnamefont {A.}~\bibnamefont {Dighe}},\ and\ \bibinfo {author} {\bibfnamefont {A.~S.}\ \bibnamefont {Joshipura}},\ }\bibfield  {title} {\bibinfo {title} {{Constraints on flavor-dependent long range forces from solar neutrinos and KamLAND}},\ }\href {https://doi.org/10.1103/PhysRevD.75.093005} {\bibfield  {journal} {\bibinfo  {journal} {Phys. Rev. D}\ }\textbf {\bibinfo {volume} {75}},\ \bibinfo {pages} {093005} (\bibinfo {year} {2007})},\ \Eprint {https://arxiv.org/abs/hep-ph/0610263} {arXiv:hep-ph/0610263} \BibitemShut {NoStop}%
\bibitem [{\citenamefont {Grifols}\ and\ \citenamefont {Mass{\'o}}(2004)}]{Grifols:2003gy}%
  \BibitemOpen
  \bibfield  {author} {\bibinfo {author} {\bibfnamefont {J.~A.}\ \bibnamefont {Grifols}}\ and\ \bibinfo {author} {\bibfnamefont {E.}~\bibnamefont {Mass{\'o}}},\ }\bibfield  {title} {\bibinfo {title} {{Neutrino oscillations in the Sun probe long range leptonic forces}},\ }\href {https://doi.org/10.1016/j.physletb.2003.10.078} {\bibfield  {journal} {\bibinfo  {journal} {Phys. Lett. B}\ }\textbf {\bibinfo {volume} {579}},\ \bibinfo {pages} {123} (\bibinfo {year} {2004})},\ \Eprint {https://arxiv.org/abs/hep-ph/0311141} {arXiv:hep-ph/0311141} \BibitemShut {NoStop}%
\bibitem [{\citenamefont {Gonz{\'a}lez-Garc{\'\i}a}\ \emph {et~al.}(2007)\citenamefont {Gonz{\'a}lez-Garc{\'\i}a}, \citenamefont {de~Holanda}, \citenamefont {Mass{\'o}},\ and\ \citenamefont {Zukanovich~Funchal}}]{Gonzalez-Garcia:2006vic}%
  \BibitemOpen
  \bibfield  {author} {\bibinfo {author} {\bibfnamefont {M.~C.}\ \bibnamefont {Gonz{\'a}lez-Garc{\'\i}a}}, \bibinfo {author} {\bibfnamefont {P.~C.}\ \bibnamefont {de~Holanda}}, \bibinfo {author} {\bibfnamefont {E.}~\bibnamefont {Mass{\'o}}},\ and\ \bibinfo {author} {\bibfnamefont {R.}~\bibnamefont {Zukanovich~Funchal}},\ }\bibfield  {title} {\bibinfo {title} {{Probing long-range leptonic forces with solar and reactor neutrinos}},\ }\href {https://doi.org/10.1088/1475-7516/2007/01/005} {\bibfield  {journal} {\bibinfo  {journal} {JCAP}\ }\textbf {\bibinfo {volume} {01}}\bibfield  {number} {\bibinfo  {number} { (2007)},\ \bibinfo {pages} {005}},\ }\Eprint {https://arxiv.org/abs/hep-ph/0609094} {arXiv:hep-ph/0609094} \BibitemShut {NoStop}%
\bibitem [{\citenamefont {Samanta}(2011)}]{Samanta:2010zh}%
  \BibitemOpen
  \bibfield  {author} {\bibinfo {author} {\bibfnamefont {A.}~\bibnamefont {Samanta}},\ }\bibfield  {title} {\bibinfo {title} {{Long-range forces: atmospheric neutrino oscillation at a magnetized detector}},\ }\href {https://doi.org/10.1088/1475-7516/2011/09/010} {\bibfield  {journal} {\bibinfo  {journal} {JCAP}\ }\textbf {\bibinfo {volume} {09}}\bibfield  {number} {\bibinfo  {number} { (2011)},\ \bibinfo {pages} {010}},\ }\Eprint {https://arxiv.org/abs/1001.5344} {arXiv:1001.5344 [hep-ph]} \BibitemShut {NoStop}%
\bibitem [{\citenamefont {Khatun}\ \emph {et~al.}(2018)\citenamefont {Khatun}, \citenamefont {Thakore},\ and\ \citenamefont {Agarwalla}}]{Khatun:2018lzs}%
  \BibitemOpen
  \bibfield  {author} {\bibinfo {author} {\bibfnamefont {A.}~\bibnamefont {Khatun}}, \bibinfo {author} {\bibfnamefont {T.}~\bibnamefont {Thakore}},\ and\ \bibinfo {author} {\bibfnamefont {S.~K.}\ \bibnamefont {Agarwalla}},\ }\bibfield  {title} {\bibinfo {title} {{Can INO be sensitive to flavor-dependent long-range forces?}},\ }\href {https://doi.org/10.1007/JHEP04(2018)023} {\bibfield  {journal} {\bibinfo  {journal} {JHEP}\ }\textbf {\bibinfo {volume} {04}}\bibfield  {number} {\bibinfo  {number} { (2018)},\ \bibinfo {pages} {023}},\ }\Eprint {https://arxiv.org/abs/1801.00949} {arXiv:1801.00949 [hep-ph]} \BibitemShut {NoStop}%
\bibitem [{\citenamefont {Garg}\ \emph {et~al.}(2026{\natexlab{a}})\citenamefont {Garg}, \citenamefont {Krishnamoorthi}, \citenamefont {Kumar},\ and\ \citenamefont {Agarwalla}}]{Garg:2026gwx}%
  \BibitemOpen
  \bibfield  {author} {\bibinfo {author} {\bibfnamefont {G.}~\bibnamefont {Garg}}, \bibinfo {author} {\bibfnamefont {J.}~\bibnamefont {Krishnamoorthi}}, \bibinfo {author} {\bibfnamefont {A.}~\bibnamefont {Kumar}},\ and\ \bibinfo {author} {\bibfnamefont {S.~K.}\ \bibnamefont {Agarwalla}},\ }\bibfield  {title} {\bibinfo {title} {{First constraints on long-range neutrino interactions using IceCube DeepCore}},\ }\href {https://doi.org/10.1103/zx4x-89k6} {\bibfield  {journal} {\bibinfo  {journal} {Phys. Rev. D}\ }\textbf {\bibinfo {volume} {114}},\ \bibinfo {pages} {095042} (\bibinfo {year} {2026}{\natexlab{a}})},\ \Eprint {https://arxiv.org/abs/2601.01220} {arXiv:2601.01220 [hep-ph]} \BibitemShut {NoStop}%
\bibitem [{\citenamefont {Garg}\ \emph {et~al.}(2026{\natexlab{b}})\citenamefont {Garg}, \citenamefont {Krishnamoorthi}, \citenamefont {Kumar},\ and\ \citenamefont {Agarwalla}}]{Garg:2026rmy}%
  \BibitemOpen
  \bibfield  {author} {\bibinfo {author} {\bibfnamefont {G.}~\bibnamefont {Garg}}, \bibinfo {author} {\bibfnamefont {J.}~\bibnamefont {Krishnamoorthi}}, \bibinfo {author} {\bibfnamefont {A.}~\bibnamefont {Kumar}},\ and\ \bibinfo {author} {\bibfnamefont {S.~K.}\ \bibnamefont {Agarwalla}},\ }\bibfield  {title} {\bibinfo {title} {{Constraints on long-range neutrino interactions from a variety of $U(1)^\prime$ symmetries using atmospheric neutrinos at IceCube DeepCore}},\ }\href@noop {} {\  (\bibinfo {year} {2026}{\natexlab{b}})},\ \Eprint {https://arxiv.org/abs/2606.03443} {arXiv:2606.03443 [hep-ph]} \BibitemShut {NoStop}%
\bibitem [{\citenamefont {Cardenas}\ and\ \citenamefont {Bustamante}(2026)}]{Cardenas:2026vop}%
  \BibitemOpen
  \bibfield  {author} {\bibinfo {author} {\bibfnamefont {D.~F.}\ \bibnamefont {Cardenas}}\ and\ \bibinfo {author} {\bibfnamefont {M.}~\bibnamefont {Bustamante}},\ }\bibfield  {title} {\bibinfo {title} {{Earth-sized tests of long-range neutrino interactions}},\ }\href@noop {} {\  (\bibinfo {year} {2026})},\ \Eprint {https://arxiv.org/abs/2611.14642} {arXiv:2611.14642 [hep-ph]} \BibitemShut {NoStop}%
\bibitem [{\citenamefont {Heeck}\ and\ \citenamefont {Rodejohann}(2011)}]{Heeck:2010pg}%
  \BibitemOpen
  \bibfield  {author} {\bibinfo {author} {\bibfnamefont {J.}~\bibnamefont {Heeck}}\ and\ \bibinfo {author} {\bibfnamefont {W.}~\bibnamefont {Rodejohann}},\ }\bibfield  {title} {\bibinfo {title} {{Gauged $L_\mu - L_\tau$ and different muon neutrino and anti-neutrino oscillations: MINOS and beyond}},\ }\href {https://doi.org/10.1088/0954-3899/38/8/085005} {\bibfield  {journal} {\bibinfo  {journal} {J. Phys. G}\ }\textbf {\bibinfo {volume} {38}},\ \bibinfo {pages} {085005} (\bibinfo {year} {2011})},\ \Eprint {https://arxiv.org/abs/1007.2655} {arXiv:1007.2655 [hep-ph]} \BibitemShut {NoStop}%
\bibitem [{\citenamefont {Davoudiasl}\ \emph {et~al.}(2011)\citenamefont {Davoudiasl}, \citenamefont {Lee},\ and\ \citenamefont {Marciano}}]{Davoudiasl:2011sz}%
  \BibitemOpen
  \bibfield  {author} {\bibinfo {author} {\bibfnamefont {H.}~\bibnamefont {Davoudiasl}}, \bibinfo {author} {\bibfnamefont {H.-S.}\ \bibnamefont {Lee}},\ and\ \bibinfo {author} {\bibfnamefont {W.~J.}\ \bibnamefont {Marciano}},\ }\bibfield  {title} {\bibinfo {title} {{Long-range lepton flavor interactions and neutrino oscillations}},\ }\href {https://doi.org/10.1103/PhysRevD.84.013009} {\bibfield  {journal} {\bibinfo  {journal} {Phys. Rev. D}\ }\textbf {\bibinfo {volume} {84}},\ \bibinfo {pages} {013009} (\bibinfo {year} {2011})},\ \Eprint {https://arxiv.org/abs/1102.5352} {arXiv:1102.5352 [hep-ph]} \BibitemShut {NoStop}%
\bibitem [{\citenamefont {Chatterjee}\ \emph {et~al.}(2015)\citenamefont {Chatterjee}, \citenamefont {Dasgupta},\ and\ \citenamefont {Agarwalla}}]{Chatterjee:2015gta}%
  \BibitemOpen
  \bibfield  {author} {\bibinfo {author} {\bibfnamefont {S.~S.}\ \bibnamefont {Chatterjee}}, \bibinfo {author} {\bibfnamefont {A.}~\bibnamefont {Dasgupta}},\ and\ \bibinfo {author} {\bibfnamefont {S.~K.}\ \bibnamefont {Agarwalla}},\ }\bibfield  {title} {\bibinfo {title} {{Exploring flavor-dependent long-range forces in long-baseline neutrino oscillation experiments}},\ }\href {https://doi.org/10.1007/JHEP12(2015)167} {\bibfield  {journal} {\bibinfo  {journal} {JHEP}\ }\textbf {\bibinfo {volume} {12}}\bibfield  {number} {\bibinfo  {number} { (2015)},\ \bibinfo {pages} {167}},\ }\Eprint {https://arxiv.org/abs/1509.03517} {arXiv:1509.03517 [hep-ph]} \BibitemShut {NoStop}%
\bibitem [{\citenamefont {Singh}\ \emph {et~al.}(2023)\citenamefont {Singh}, \citenamefont {Bustamante},\ and\ \citenamefont {Agarwalla}}]{Singh:2023nek}%
  \BibitemOpen
  \bibfield  {author} {\bibinfo {author} {\bibfnamefont {M.}~\bibnamefont {Singh}}, \bibinfo {author} {\bibfnamefont {M.}~\bibnamefont {Bustamante}},\ and\ \bibinfo {author} {\bibfnamefont {S.~K.}\ \bibnamefont {Agarwalla}},\ }\bibfield  {title} {\bibinfo {title} {{Flavor-dependent long-range neutrino interactions in DUNE {\&} T2HK: alone they constrain, together they discover}},\ }\href {https://doi.org/10.1007/JHEP08(2023)101} {\bibfield  {journal} {\bibinfo  {journal} {JHEP}\ }\textbf {\bibinfo {volume} {08}}\bibfield  {number} {\bibinfo  {number} { (2023)},\ \bibinfo {pages} {101}},\ }\Eprint {https://arxiv.org/abs/2305.05184} {arXiv:2305.05184 [hep-ph]} \BibitemShut {NoStop}%
\bibitem [{\citenamefont {Agarwalla}\ \emph {et~al.}(2024)\citenamefont {Agarwalla}, \citenamefont {Bustamante}, \citenamefont {Singh},\ and\ \citenamefont {Swain}}]{Agarwalla:2024ylc}%
  \BibitemOpen
  \bibfield  {author} {\bibinfo {author} {\bibfnamefont {S.~K.}\ \bibnamefont {Agarwalla}}, \bibinfo {author} {\bibfnamefont {M.}~\bibnamefont {Bustamante}}, \bibinfo {author} {\bibfnamefont {M.}~\bibnamefont {Singh}},\ and\ \bibinfo {author} {\bibfnamefont {P.}~\bibnamefont {Swain}},\ }\bibfield  {title} {\bibinfo {title} {{A plethora of long-range neutrino interactions probed by DUNE and T2HK}},\ }\href {https://doi.org/10.1007/JHEP09(2024)055} {\bibfield  {journal} {\bibinfo  {journal} {JHEP}\ }\textbf {\bibinfo {volume} {09}}\bibfield  {number} {\bibinfo  {number} { (2024)},\ \bibinfo {pages} {055}},\ }\Eprint {https://arxiv.org/abs/2404.02775} {arXiv:2404.02775 [hep-ph]} \BibitemShut {NoStop}%
\bibitem [{\citenamefont {Giarnetti}\ \emph {et~al.}(2024)\citenamefont {Giarnetti}, \citenamefont {Marciano},\ and\ \citenamefont {Meloni}}]{Giarnetti:2024mdt}%
  \BibitemOpen
  \bibfield  {author} {\bibinfo {author} {\bibfnamefont {A.}~\bibnamefont {Giarnetti}}, \bibinfo {author} {\bibfnamefont {S.}~\bibnamefont {Marciano}},\ and\ \bibinfo {author} {\bibfnamefont {D.}~\bibnamefont {Meloni}},\ }\bibfield  {title} {\bibinfo {title} {{Exploring new physics with Deep Underground Neutrino Experiment high-energy flux: the case of Lorentz invariance violation, large extra dimensions and long-range forces}},\ }\href {https://doi.org/10.3390/universe10090357} {\bibfield  {journal} {\bibinfo  {journal} {Universe}\ }\textbf {\bibinfo {volume} {10}},\ \bibinfo {pages} {357} (\bibinfo {year} {2024})},\ \Eprint {https://arxiv.org/abs/2407.17247} {arXiv:2407.17247 [hep-ph]} \BibitemShut {NoStop}%
\bibitem [{\citenamefont {Aguilar}\ \emph {et~al.}(2025)\citenamefont {Aguilar} \emph {et~al.}}]{ESSnuSB:2025shd}%
  \BibitemOpen
  \bibfield  {author} {\bibinfo {author} {\bibfnamefont {J.}~\bibnamefont {Aguilar}} \emph {et~al.} (\bibinfo {collaboration} {ESSnuSB}),\ }\bibfield  {title} {\bibinfo {title} {{Probing long-range forces in neutrino oscillations at the ESSnuSB experiment}},\ }\href {https://doi.org/10.1007/JHEP07(2025)186} {\bibfield  {journal} {\bibinfo  {journal} {JHEP}\ }\textbf {\bibinfo {volume} {07}}\bibfield  {number} {\bibinfo  {number} { (2025)},\ \bibinfo {pages} {186}},\ }\Eprint {https://arxiv.org/abs/2504.10480} {arXiv:2504.10480 [hep-ph]} \BibitemShut {NoStop}%
\bibitem [{\citenamefont {Dighe}\ \emph {et~al.}(2026)\citenamefont {Dighe}, \citenamefont {Sahoo},\ and\ \citenamefont {Sen}}]{Dighe:2026mxk}%
  \BibitemOpen
  \bibfield  {author} {\bibinfo {author} {\bibfnamefont {A.}~\bibnamefont {Dighe}}, \bibinfo {author} {\bibfnamefont {S.}~\bibnamefont {Sahoo}},\ and\ \bibinfo {author} {\bibfnamefont {M.}~\bibnamefont {Sen}},\ }\bibfield  {title} {\bibinfo {title} {{Probing long-range $L_e-L_\mu$ forces with supernova neutronization burst neutrinos}},\ }\href@noop {} {\  (\bibinfo {year} {2026})},\ \Eprint {https://arxiv.org/abs/2607.24918} {arXiv:2607.24918 [hep-ph]} \BibitemShut {NoStop}%
\bibitem [{\citenamefont {Wise}\ and\ \citenamefont {Zhang}(2018)}]{Wise:2018rnb}%
  \BibitemOpen
  \bibfield  {author} {\bibinfo {author} {\bibfnamefont {M.~B.}\ \bibnamefont {Wise}}\ and\ \bibinfo {author} {\bibfnamefont {Y.}~\bibnamefont {Zhang}},\ }\bibfield  {title} {\bibinfo {title} {{Lepton flavorful fifth force and depth-dependent neutrino matter interactions}},\ }\href {https://doi.org/10.1007/JHEP06(2018)053} {\bibfield  {journal} {\bibinfo  {journal} {JHEP}\ }\textbf {\bibinfo {volume} {06}}\bibfield  {number} {\bibinfo  {number} { (2018)},\ \bibinfo {pages} {053}},\ }\Eprint {https://arxiv.org/abs/1803.00591} {arXiv:1803.00591 [hep-ph]} \BibitemShut {NoStop}%
\bibitem [{\citenamefont {Smirnov}\ and\ \citenamefont {Xu}(2019)}]{Smirnov:2019cae}%
  \BibitemOpen
  \bibfield  {author} {\bibinfo {author} {\bibfnamefont {A.~Y.}\ \bibnamefont {Smirnov}}\ and\ \bibinfo {author} {\bibfnamefont {X.-J.}\ \bibnamefont {Xu}},\ }\bibfield  {title} {\bibinfo {title} {{Wolfenstein potentials for neutrinos induced by ultra-light mediators}},\ }\href {https://doi.org/10.1007/JHEP12(2019)046} {\bibfield  {journal} {\bibinfo  {journal} {JHEP}\ }\textbf {\bibinfo {volume} {12}}\bibfield  {number} {\bibinfo  {number} { (2019)},\ \bibinfo {pages} {046}},\ }\Eprint {https://arxiv.org/abs/1909.07505} {arXiv:1909.07505 [hep-ph]} \BibitemShut {NoStop}%
\bibitem [{\citenamefont {Ballett}\ \emph {et~al.}(2019)\citenamefont {Ballett}, \citenamefont {Pascoli},\ and\ \citenamefont {Ross-Lonergan}}]{Ballett:2018ynz}%
  \BibitemOpen
  \bibfield  {author} {\bibinfo {author} {\bibfnamefont {P.}~\bibnamefont {Ballett}}, \bibinfo {author} {\bibfnamefont {S.}~\bibnamefont {Pascoli}},\ and\ \bibinfo {author} {\bibfnamefont {M.}~\bibnamefont {Ross-Lonergan}},\ }\bibfield  {title} {\bibinfo {title} {{U(1)' mediated decays of heavy sterile neutrinos in MiniBooNE}},\ }\href {https://doi.org/10.1103/PhysRevD.99.071701} {\bibfield  {journal} {\bibinfo  {journal} {Phys. Rev. D}\ }\textbf {\bibinfo {volume} {99}},\ \bibinfo {pages} {071701} (\bibinfo {year} {2019})},\ \Eprint {https://arxiv.org/abs/1808.02915} {arXiv:1808.02915 [hep-ph]} \BibitemShut {NoStop}%
\bibitem [{\citenamefont {Berbig}\ \emph {et~al.}(2020)\citenamefont {Berbig}, \citenamefont {Jana},\ and\ \citenamefont {Trautner}}]{Berbig:2020wve}%
  \BibitemOpen
  \bibfield  {author} {\bibinfo {author} {\bibfnamefont {M.}~\bibnamefont {Berbig}}, \bibinfo {author} {\bibfnamefont {S.}~\bibnamefont {Jana}},\ and\ \bibinfo {author} {\bibfnamefont {A.}~\bibnamefont {Trautner}},\ }\bibfield  {title} {\bibinfo {title} {{The Hubble tension and a renormalizable model of gauged neutrino self-interactions}},\ }\href {https://doi.org/10.1103/PhysRevD.102.115008} {\bibfield  {journal} {\bibinfo  {journal} {Phys. Rev. D}\ }\textbf {\bibinfo {volume} {102}},\ \bibinfo {pages} {115008} (\bibinfo {year} {2020})},\ \Eprint {https://arxiv.org/abs/2004.13039} {arXiv:2004.13039 [hep-ph]} \BibitemShut {NoStop}%
\bibitem [{\citenamefont {Chikashige}\ \emph {et~al.}(1981)\citenamefont {Chikashige}, \citenamefont {Mohapatra},\ and\ \citenamefont {Peccei}}]{Chikashige:1980ui}%
  \BibitemOpen
  \bibfield  {author} {\bibinfo {author} {\bibfnamefont {Y.}~\bibnamefont {Chikashige}}, \bibinfo {author} {\bibfnamefont {R.~N.}\ \bibnamefont {Mohapatra}},\ and\ \bibinfo {author} {\bibfnamefont {R.~D.}\ \bibnamefont {Peccei}},\ }\bibfield  {title} {\bibinfo {title} {{Are there real Goldstone bosons associated with broken lepton number?}},\ }\href {https://doi.org/10.1016/0370-2693(81)90011-3} {\bibfield  {journal} {\bibinfo  {journal} {Phys. Lett. B}\ }\textbf {\bibinfo {volume} {98}},\ \bibinfo {pages} {265} (\bibinfo {year} {1981})}\BibitemShut {NoStop}%
\bibitem [{\citenamefont {Gelmini}\ and\ \citenamefont {Roncadelli}(1981)}]{Gelmini:1980re}%
  \BibitemOpen
  \bibfield  {author} {\bibinfo {author} {\bibfnamefont {G.~B.}\ \bibnamefont {Gelmini}}\ and\ \bibinfo {author} {\bibfnamefont {M.}~\bibnamefont {Roncadelli}},\ }\bibfield  {title} {\bibinfo {title} {{Left-handed neutrino mass scale and spontaneously broken lepton number}},\ }\href {https://doi.org/10.1016/0370-2693(81)90559-1} {\bibfield  {journal} {\bibinfo  {journal} {Phys. Lett. B}\ }\textbf {\bibinfo {volume} {99}},\ \bibinfo {pages} {411} (\bibinfo {year} {1981})}\BibitemShut {NoStop}%
\bibitem [{\citenamefont {Kreisch}\ \emph {et~al.}(2020)\citenamefont {Kreisch}, \citenamefont {Cyr-Racine},\ and\ \citenamefont {Dor{\'e}}}]{Kreisch:2019yzn}%
  \BibitemOpen
  \bibfield  {author} {\bibinfo {author} {\bibfnamefont {C.~D.}\ \bibnamefont {Kreisch}}, \bibinfo {author} {\bibfnamefont {F.-Y.}\ \bibnamefont {Cyr-Racine}},\ and\ \bibinfo {author} {\bibfnamefont {O.}~\bibnamefont {Dor{\'e}}},\ }\bibfield  {title} {\bibinfo {title} {{Neutrino puzzle: anomalies, interactions, and cosmological tensions}},\ }\href {https://doi.org/10.1103/PhysRevD.101.123505} {\bibfield  {journal} {\bibinfo  {journal} {Phys. Rev. D}\ }\textbf {\bibinfo {volume} {101}},\ \bibinfo {pages} {123505} (\bibinfo {year} {2020})},\ \Eprint {https://arxiv.org/abs/1902.00534} {arXiv:1902.00534 [astro-ph.CO]} \BibitemShut {NoStop}%
\bibitem [{\citenamefont {Brdar}\ \emph {et~al.}(2020)\citenamefont {Brdar}, \citenamefont {Lindner}, \citenamefont {Vogl},\ and\ \citenamefont {Xu}}]{Brdar:2020nbj}%
  \BibitemOpen
  \bibfield  {author} {\bibinfo {author} {\bibfnamefont {V.}~\bibnamefont {Brdar}}, \bibinfo {author} {\bibfnamefont {M.}~\bibnamefont {Lindner}}, \bibinfo {author} {\bibfnamefont {S.}~\bibnamefont {Vogl}},\ and\ \bibinfo {author} {\bibfnamefont {X.-J.}\ \bibnamefont {Xu}},\ }\bibfield  {title} {\bibinfo {title} {{Revisiting neutrino self-interaction constraints from $Z$ and $\tau$ decays}},\ }\href {https://doi.org/10.1103/PhysRevD.101.115001} {\bibfield  {journal} {\bibinfo  {journal} {Phys. Rev. D}\ }\textbf {\bibinfo {volume} {101}},\ \bibinfo {pages} {115001} (\bibinfo {year} {2020})},\ \Eprint {https://arxiv.org/abs/2003.05339} {arXiv:2003.05339 [hep-ph]} \BibitemShut {NoStop}%
\bibitem [{\citenamefont {Kolb}\ and\ \citenamefont {Turner}(1987)}]{Kolb:1987qy}%
  \BibitemOpen
  \bibfield  {author} {\bibinfo {author} {\bibfnamefont {E.~W.}\ \bibnamefont {Kolb}}\ and\ \bibinfo {author} {\bibfnamefont {M.~S.}\ \bibnamefont {Turner}},\ }\bibfield  {title} {\bibinfo {title} {{Supernova 1987A and the secret interactions of neutrinos}},\ }\href {https://doi.org/10.1103/PhysRevD.36.2895} {\bibfield  {journal} {\bibinfo  {journal} {Phys. Rev. D}\ }\textbf {\bibinfo {volume} {36}},\ \bibinfo {pages} {2895} (\bibinfo {year} {1987})}\BibitemShut {NoStop}%
\bibitem [{\citenamefont {Shalgar}\ \emph {et~al.}(2021)\citenamefont {Shalgar}, \citenamefont {Tamborra},\ and\ \citenamefont {Bustamante}}]{Shalgar:2019rqe}%
  \BibitemOpen
  \bibfield  {author} {\bibinfo {author} {\bibfnamefont {S.}~\bibnamefont {Shalgar}}, \bibinfo {author} {\bibfnamefont {I.}~\bibnamefont {Tamborra}},\ and\ \bibinfo {author} {\bibfnamefont {M.}~\bibnamefont {Bustamante}},\ }\bibfield  {title} {\bibinfo {title} {{Core-collapse supernovae stymie secret neutrino interactions}},\ }\href {https://doi.org/10.1103/PhysRevD.103.123008} {\bibfield  {journal} {\bibinfo  {journal} {Phys. Rev. D}\ }\textbf {\bibinfo {volume} {103}},\ \bibinfo {pages} {123008} (\bibinfo {year} {2021})},\ \Eprint {https://arxiv.org/abs/1912.09115} {arXiv:1912.09115 [astro-ph.HE]} \BibitemShut {NoStop}%
\bibitem [{\citenamefont {Wang}\ \emph {et~al.}(2025)\citenamefont {Wang}, \citenamefont {Xu},\ and\ \citenamefont {Zhou}}]{Wang:2025qap}%
  \BibitemOpen
  \bibfield  {author} {\bibinfo {author} {\bibfnamefont {I.~R.}\ \bibnamefont {Wang}}, \bibinfo {author} {\bibfnamefont {X.-J.}\ \bibnamefont {Xu}},\ and\ \bibinfo {author} {\bibfnamefont {B.}~\bibnamefont {Zhou}},\ }\bibfield  {title} {\bibinfo {title} {{Probing a new regime of neutrino self-interactions with astrophysical neutrinos and the relativistic cosmic neutrino background}},\ }\href {https://doi.org/10.1103/9ddp-j1z9} {\bibfield  {journal} {\bibinfo  {journal} {Phys. Rev. Lett.}\ }\textbf {\bibinfo {volume} {135}},\ \bibinfo {pages} {181002} (\bibinfo {year} {2025})},\ \Eprint {https://arxiv.org/abs/2501.07624} {arXiv:2501.07624 [hep-ph]} \BibitemShut {NoStop}%
\bibitem [{\citenamefont {Ibe}\ and\ \citenamefont {Kaneta}(2014)}]{Ibe:2014pja}%
  \BibitemOpen
  \bibfield  {author} {\bibinfo {author} {\bibfnamefont {M.}~\bibnamefont {Ibe}}\ and\ \bibinfo {author} {\bibfnamefont {K.}~\bibnamefont {Kaneta}},\ }\bibfield  {title} {\bibinfo {title} {{Cosmic neutrino background absorption line in the neutrino spectrum at IceCube}},\ }\href {https://doi.org/10.1103/PhysRevD.90.053011} {\bibfield  {journal} {\bibinfo  {journal} {Phys. Rev. D}\ }\textbf {\bibinfo {volume} {90}},\ \bibinfo {pages} {053011} (\bibinfo {year} {2014})},\ \Eprint {https://arxiv.org/abs/1407.2848} {arXiv:1407.2848 [hep-ph]} \BibitemShut {NoStop}%
\bibitem [{\citenamefont {Blum}\ \emph {et~al.}(2014)\citenamefont {Blum}, \citenamefont {Hook},\ and\ \citenamefont {Murase}}]{Blum:2014ewa}%
  \BibitemOpen
  \bibfield  {author} {\bibinfo {author} {\bibfnamefont {K.}~\bibnamefont {Blum}}, \bibinfo {author} {\bibfnamefont {A.}~\bibnamefont {Hook}},\ and\ \bibinfo {author} {\bibfnamefont {K.}~\bibnamefont {Murase}},\ }\bibfield  {title} {\bibinfo {title} {{High energy neutrino telescopes as a probe of the neutrino mass mechanism}},\ }\href@noop {} {\  (\bibinfo {year} {2014})},\ \Eprint {https://arxiv.org/abs/1408.3799} {arXiv:1408.3799 [hep-ph]} \BibitemShut {NoStop}%
\bibitem [{\citenamefont {DiFranzo}\ and\ \citenamefont {Hooper}(2015)}]{DiFranzo:2015qea}%
  \BibitemOpen
  \bibfield  {author} {\bibinfo {author} {\bibfnamefont {A.}~\bibnamefont {DiFranzo}}\ and\ \bibinfo {author} {\bibfnamefont {D.}~\bibnamefont {Hooper}},\ }\bibfield  {title} {\bibinfo {title} {{Searching for MeV-scale gauge bosons with IceCube}},\ }\href {https://doi.org/10.1103/PhysRevD.92.095007} {\bibfield  {journal} {\bibinfo  {journal} {Phys. Rev. D}\ }\textbf {\bibinfo {volume} {92}},\ \bibinfo {pages} {095007} (\bibinfo {year} {2015})},\ \Eprint {https://arxiv.org/abs/1507.03015} {arXiv:1507.03015 [hep-ph]} \BibitemShut {NoStop}%
\bibitem [{\citenamefont {Kelly}\ and\ \citenamefont {Machado}(2018)}]{Kelly:2018tyg}%
  \BibitemOpen
  \bibfield  {author} {\bibinfo {author} {\bibfnamefont {K.~J.}\ \bibnamefont {Kelly}}\ and\ \bibinfo {author} {\bibfnamefont {P.~A.~N.}\ \bibnamefont {Machado}},\ }\bibfield  {title} {\bibinfo {title} {{Multimessenger astronomy and new neutrino physics}},\ }\href {https://doi.org/10.1088/1475-7516/2018/10/048} {\bibfield  {journal} {\bibinfo  {journal} {JCAP}\ }\textbf {\bibinfo {volume} {10}}\bibfield  {number} {\bibinfo  {number} { (2018)},\ \bibinfo {pages} {048}},\ }\Eprint {https://arxiv.org/abs/1808.02889} {arXiv:1808.02889 [hep-ph]} \BibitemShut {NoStop}%
\bibitem [{\citenamefont {Murase}\ and\ \citenamefont {Shoemaker}(2019)}]{Murase:2019xqi}%
  \BibitemOpen
  \bibfield  {author} {\bibinfo {author} {\bibfnamefont {K.}~\bibnamefont {Murase}}\ and\ \bibinfo {author} {\bibfnamefont {I.~M.}\ \bibnamefont {Shoemaker}},\ }\bibfield  {title} {\bibinfo {title} {{Neutrino echoes from multimessenger transient sources}},\ }\href {https://doi.org/10.1103/PhysRevLett.123.241102} {\bibfield  {journal} {\bibinfo  {journal} {Phys. Rev. Lett.}\ }\textbf {\bibinfo {volume} {123}},\ \bibinfo {pages} {241102} (\bibinfo {year} {2019})},\ \Eprint {https://arxiv.org/abs/1903.08607} {arXiv:1903.08607 [hep-ph]} \BibitemShut {NoStop}%
\bibitem [{\citenamefont {Creque-Sarbinowski}\ \emph {et~al.}(2021)\citenamefont {Creque-Sarbinowski}, \citenamefont {Hyde},\ and\ \citenamefont {Kamionkowski}}]{Creque-Sarbinowski:2020qhz}%
  \BibitemOpen
  \bibfield  {author} {\bibinfo {author} {\bibfnamefont {C.}~\bibnamefont {Creque-Sarbinowski}}, \bibinfo {author} {\bibfnamefont {J.}~\bibnamefont {Hyde}},\ and\ \bibinfo {author} {\bibfnamefont {M.}~\bibnamefont {Kamionkowski}},\ }\bibfield  {title} {\bibinfo {title} {{Resonant neutrino self-interactions}},\ }\href {https://doi.org/10.1103/PhysRevD.103.023527} {\bibfield  {journal} {\bibinfo  {journal} {Phys. Rev. D}\ }\textbf {\bibinfo {volume} {103}},\ \bibinfo {pages} {023527} (\bibinfo {year} {2021})},\ \Eprint {https://arxiv.org/abs/2005.05332} {arXiv:2005.05332 [hep-ph]} \BibitemShut {NoStop}%
\bibitem [{\citenamefont {Mazumdar}\ \emph {et~al.}(2022)\citenamefont {Mazumdar}, \citenamefont {Mohanty},\ and\ \citenamefont {Parashari}}]{Mazumdar:2020ibx}%
  \BibitemOpen
  \bibfield  {author} {\bibinfo {author} {\bibfnamefont {A.}~\bibnamefont {Mazumdar}}, \bibinfo {author} {\bibfnamefont {S.}~\bibnamefont {Mohanty}},\ and\ \bibinfo {author} {\bibfnamefont {P.}~\bibnamefont {Parashari}},\ }\bibfield  {title} {\bibinfo {title} {{Flavour specific neutrino self-interaction: $H_0$ tension and IceCube}},\ }\href {https://doi.org/10.1088/1475-7516/2022/10/011} {\bibfield  {journal} {\bibinfo  {journal} {JCAP}\ }\textbf {\bibinfo {volume} {10}}\bibfield  {number} {\bibinfo  {number} { (2022)},\ \bibinfo {pages} {011}},\ }\Eprint {https://arxiv.org/abs/2011.13685} {arXiv:2011.13685 [hep-ph]} \BibitemShut {NoStop}%
\bibitem [{\citenamefont {Carpio}\ \emph {et~al.}(2023)\citenamefont {Carpio}, \citenamefont {Murase}, \citenamefont {Shoemaker},\ and\ \citenamefont {Tabrizi}}]{Carpio:2021jhu}%
  \BibitemOpen
  \bibfield  {author} {\bibinfo {author} {\bibfnamefont {J.~A.}\ \bibnamefont {Carpio}}, \bibinfo {author} {\bibfnamefont {K.}~\bibnamefont {Murase}}, \bibinfo {author} {\bibfnamefont {I.~M.}\ \bibnamefont {Shoemaker}},\ and\ \bibinfo {author} {\bibfnamefont {Z.}~\bibnamefont {Tabrizi}},\ }\bibfield  {title} {\bibinfo {title} {{High-energy cosmic neutrinos as a probe of the vector mediator scenario in light of the muon $g-2$ anomaly and Hubble tension}},\ }\href {https://doi.org/10.1103/PhysRevD.107.103057} {\bibfield  {journal} {\bibinfo  {journal} {Phys. Rev. D}\ }\textbf {\bibinfo {volume} {107}},\ \bibinfo {pages} {103057} (\bibinfo {year} {2023})},\ \Eprint {https://arxiv.org/abs/2104.15136} {arXiv:2104.15136 [hep-ph]} \BibitemShut {NoStop}%
\bibitem [{\citenamefont {Hyde}(2023)}]{Hyde:2023eph}%
  \BibitemOpen
  \bibfield  {author} {\bibinfo {author} {\bibfnamefont {J.~M.}\ \bibnamefont {Hyde}},\ }\bibfield  {title} {\bibinfo {title} {{Constraints on neutrino self-interactions from IceCube observation of NGC 1068}},\ }\href@noop {} {\  (\bibinfo {year} {2023})},\ \Eprint {https://arxiv.org/abs/2307.02361} {arXiv:2307.02361 [hep-ph]} \BibitemShut {NoStop}%
\bibitem [{\citenamefont {D{\"o}ring}\ and\ \citenamefont {Vogl}(2024)}]{Doring:2023vmk}%
  \BibitemOpen
  \bibfield  {author} {\bibinfo {author} {\bibfnamefont {C.}~\bibnamefont {D{\"o}ring}}\ and\ \bibinfo {author} {\bibfnamefont {S.}~\bibnamefont {Vogl}},\ }\bibfield  {title} {\bibinfo {title} {{Testing secret interaction with astrophysical neutrino point sources}},\ }\href {https://doi.org/10.1088/1475-7516/2024/07/015} {\bibfield  {journal} {\bibinfo  {journal} {JCAP}\ }\textbf {\bibinfo {volume} {07}}\bibfield  {number} {\bibinfo  {number} { (2024)},\ \bibinfo {pages} {015}},\ }\Eprint {https://arxiv.org/abs/2304.08533} {arXiv:2304.08533 [hep-ph]} \BibitemShut {NoStop}%
\bibitem [{\citenamefont {Franklin}\ \emph {et~al.}(2025)\citenamefont {Franklin}, \citenamefont {Martinez-Soler}, \citenamefont {Perez-Gonzalez},\ and\ \citenamefont {Turner}}]{Franklin:2024amy}%
  \BibitemOpen
  \bibfield  {author} {\bibinfo {author} {\bibfnamefont {J.}~\bibnamefont {Franklin}}, \bibinfo {author} {\bibfnamefont {I.}~\bibnamefont {Martinez-Soler}}, \bibinfo {author} {\bibfnamefont {Y.~F.}\ \bibnamefont {Perez-Gonzalez}},\ and\ \bibinfo {author} {\bibfnamefont {J.}~\bibnamefont {Turner}},\ }\bibfield  {title} {\bibinfo {title} {{Probing the cosmic neutrino background and new physics with TeV-scale astrophysical neutrinos}},\ }\href {https://doi.org/10.1016/j.physletb.2025.139615} {\bibfield  {journal} {\bibinfo  {journal} {Phys. Lett. B}\ }\textbf {\bibinfo {volume} {867}},\ \bibinfo {pages} {139615} (\bibinfo {year} {2025})},\ \Eprint {https://arxiv.org/abs/2404.02202} {arXiv:2404.02202 [hep-ph]} \BibitemShut {NoStop}%
\bibitem [{\citenamefont {Machado}\ \emph {et~al.}(2026)\citenamefont {Machado}, \citenamefont {Wang}, \citenamefont {Xu},\ and\ \citenamefont {Zhou}}]{Machado:2025ltu}%
  \BibitemOpen
  \bibfield  {author} {\bibinfo {author} {\bibfnamefont {P.~A.~N.}\ \bibnamefont {Machado}}, \bibinfo {author} {\bibfnamefont {I.~R.}\ \bibnamefont {Wang}}, \bibinfo {author} {\bibfnamefont {X.-J.}\ \bibnamefont {Xu}},\ and\ \bibinfo {author} {\bibfnamefont {B.}~\bibnamefont {Zhou}},\ }\bibfield  {title} {\bibinfo {title} {{Widen the resonance at ultra-high energies: novel probes of neutrino self-interactions in the high-mass regime}},\ }\href {https://doi.org/10.1088/1475-7516/2026/07/064} {\bibfield  {journal} {\bibinfo  {journal} {JCAP}\ }\textbf {\bibinfo {volume} {07}}\bibfield  {number} {\bibinfo  {number} { (2026)},\ \bibinfo {pages} {064}},\ }\Eprint {https://arxiv.org/abs/2512.00165} {arXiv:2512.00165 [hep-ph]} \BibitemShut {NoStop}%
\bibitem [{\citenamefont {Esteban}\ \emph {et~al.}(2024)\citenamefont {Esteban}, \citenamefont {Gonz{\'a}lez-Garc{\'\i}a}, \citenamefont {Maltoni}, \citenamefont {Mart{\'\i}nez-Soler}, \citenamefont {Pinheiro},\ and\ \citenamefont {Schwetz}}]{Esteban:2024eli}%
  \BibitemOpen
  \bibfield  {author} {\bibinfo {author} {\bibfnamefont {I.}~\bibnamefont {Esteban}}, \bibinfo {author} {\bibfnamefont {M.~C.}\ \bibnamefont {Gonz{\'a}lez-Garc{\'\i}a}}, \bibinfo {author} {\bibfnamefont {M.}~\bibnamefont {Maltoni}}, \bibinfo {author} {\bibfnamefont {I.}~\bibnamefont {Mart{\'\i}nez-Soler}}, \bibinfo {author} {\bibfnamefont {J.~P.}\ \bibnamefont {Pinheiro}},\ and\ \bibinfo {author} {\bibfnamefont {T.}~\bibnamefont {Schwetz}},\ }\bibfield  {title} {\bibinfo {title} {{NuFit-6.0: updated global analysis of three-flavor neutrino oscillations}},\ }\href {https://doi.org/10.1007/JHEP12(2024)216} {\bibfield  {journal} {\bibinfo  {journal} {JHEP}\ }\textbf {\bibinfo {volume} {12}}\bibfield  {number} {\bibinfo  {number} { (2024)},\ \bibinfo {pages} {216}},\ }\Eprint {https://arxiv.org/abs/2410.05380} {arXiv:2410.05380 [hep-ph]} \BibitemShut {NoStop}%
\bibitem [{NuF(2025)}]{NuFIT61}%
  \BibitemOpen
  \href@noop {} {\bibinfo {title} {{NuFIT 6.1}}},\ \bibinfo {howpublished} {\url{http://www.nu-fit.org}} (\bibinfo {year} {2025})\BibitemShut {NoStop}%
\bibitem [{\citenamefont {Chen}\ \emph {et~al.}(2022)\citenamefont {Chen}, \citenamefont {Oldengott}, \citenamefont {Pierobon},\ and\ \citenamefont {Wong}}]{Chen:2022idm}%
  \BibitemOpen
  \bibfield  {author} {\bibinfo {author} {\bibfnamefont {J.~Z.}\ \bibnamefont {Chen}}, \bibinfo {author} {\bibfnamefont {I.~M.}\ \bibnamefont {Oldengott}}, \bibinfo {author} {\bibfnamefont {G.}~\bibnamefont {Pierobon}},\ and\ \bibinfo {author} {\bibfnamefont {Y.~Y.~Y.}\ \bibnamefont {Wong}},\ }\bibfield  {title} {\bibinfo {title} {{Weaker yet again: mass spectrum-consistent cosmological constraints on the neutrino lifetime}},\ }\href {https://doi.org/10.1140/epjc/s10052-022-10518-3} {\bibfield  {journal} {\bibinfo  {journal} {Eur. Phys. J. C}\ }\textbf {\bibinfo {volume} {82}},\ \bibinfo {pages} {640} (\bibinfo {year} {2022})},\ \Eprint {https://arxiv.org/abs/2203.09075} {arXiv:2203.09075 [hep-ph]} \BibitemShut {NoStop}%
\bibitem [{\citenamefont {Allwicher}\ \emph {et~al.}(2021)\citenamefont {Allwicher}, \citenamefont {Arnan}, \citenamefont {Barducci},\ and\ \citenamefont {Nardecchia}}]{Allwicher:2021rtd}%
  \BibitemOpen
  \bibfield  {author} {\bibinfo {author} {\bibfnamefont {L.}~\bibnamefont {Allwicher}}, \bibinfo {author} {\bibfnamefont {P.}~\bibnamefont {Arnan}}, \bibinfo {author} {\bibfnamefont {D.}~\bibnamefont {Barducci}},\ and\ \bibinfo {author} {\bibfnamefont {M.}~\bibnamefont {Nardecchia}},\ }\bibfield  {title} {\bibinfo {title} {{Perturbative unitarity constraints on generic Yukawa interactions}},\ }\href {https://doi.org/10.1007/JHEP10(2021)129} {\bibfield  {journal} {\bibinfo  {journal} {JHEP}\ }\textbf {\bibinfo {volume} {10}}\bibfield  {number} {\bibinfo  {number} { (2021)},\ \bibinfo {pages} {129}},\ }\Eprint {https://arxiv.org/abs/2108.00013} {arXiv:2108.00013 [hep-ph]} \BibitemShut {NoStop}%
\bibitem [{\citenamefont {Stecker}(1979)}]{Stecker:1978ah}%
  \BibitemOpen
  \bibfield  {author} {\bibinfo {author} {\bibfnamefont {F.~W.}\ \bibnamefont {Stecker}},\ }\bibfield  {title} {\bibinfo {title} {{Diffuse fluxes of cosmic high-energy neutrinos}},\ }\href {https://doi.org/10.1086/156919} {\bibfield  {journal} {\bibinfo  {journal} {Astrophys. J.}\ }\textbf {\bibinfo {volume} {228}},\ \bibinfo {pages} {919} (\bibinfo {year} {1979})}\BibitemShut {NoStop}%
\bibitem [{\citenamefont {Kelner}\ \emph {et~al.}(2006)\citenamefont {Kelner}, \citenamefont {Aharonian},\ and\ \citenamefont {Bugayov}}]{Kelner:2006tc}%
  \BibitemOpen
  \bibfield  {author} {\bibinfo {author} {\bibfnamefont {S.~R.}\ \bibnamefont {Kelner}}, \bibinfo {author} {\bibfnamefont {F.~A.}\ \bibnamefont {Aharonian}},\ and\ \bibinfo {author} {\bibfnamefont {V.~V.}\ \bibnamefont {Bugayov}},\ }\bibfield  {title} {\bibinfo {title} {{Energy spectra of gamma-rays, electrons and neutrinos produced at proton-proton interactions in the very high energy regime}},\ }\href {https://doi.org/10.1103/PhysRevD.74.034018} {\bibfield  {journal} {\bibinfo  {journal} {Phys. Rev. D}\ }\textbf {\bibinfo {volume} {74}},\ \bibinfo {pages} {034018} (\bibinfo {year} {2006})},\ \bibinfo {note} {[Erratum: Phys.~Rev.~D 79, 039901 (2009)]},\ \Eprint {https://arxiv.org/abs/astro-ph/0606058} {arXiv:astro-ph/0606058} \BibitemShut {NoStop}%
\bibitem [{\citenamefont {Kelner}\ and\ \citenamefont {Aharonian}(2008)}]{Kelner:2008ke}%
  \BibitemOpen
  \bibfield  {author} {\bibinfo {author} {\bibfnamefont {S.~R.}\ \bibnamefont {Kelner}}\ and\ \bibinfo {author} {\bibfnamefont {F.~A.}\ \bibnamefont {Aharonian}},\ }\bibfield  {title} {\bibinfo {title} {{Energy spectra of gamma rays, electrons, and neutrinos produced at interactions of relativistic protons with low energy radiation}},\ }\href {https://doi.org/10.1103/PhysRevD.78.034013} {\bibfield  {journal} {\bibinfo  {journal} {Phys. Rev. D}\ }\textbf {\bibinfo {volume} {78}},\ \bibinfo {pages} {034013} (\bibinfo {year} {2008})},\ \bibinfo {note} {[Erratum: Phys.~Rev.~D 82, 099901 (2010)]},\ \Eprint {https://arxiv.org/abs/0803.0688} {arXiv:0803.0688 [astro-ph]} \BibitemShut {NoStop}%
\bibitem [{\citenamefont {H{\"u}mmer}\ \emph {et~al.}(2010)\citenamefont {H{\"u}mmer}, \citenamefont {R{\"u}ger}, \citenamefont {Spanier},\ and\ \citenamefont {Winter}}]{Hummer:2010vx}%
  \BibitemOpen
  \bibfield  {author} {\bibinfo {author} {\bibfnamefont {S.}~\bibnamefont {H{\"u}mmer}}, \bibinfo {author} {\bibfnamefont {M.}~\bibnamefont {R{\"u}ger}}, \bibinfo {author} {\bibfnamefont {F.}~\bibnamefont {Spanier}},\ and\ \bibinfo {author} {\bibfnamefont {W.}~\bibnamefont {Winter}},\ }\bibfield  {title} {\bibinfo {title} {{Simplified models for photohadronic interactions in cosmic accelerators}},\ }\href {https://doi.org/10.1088/0004-637X/721/1/630} {\bibfield  {journal} {\bibinfo  {journal} {Astrophys. J.}\ }\textbf {\bibinfo {volume} {721}},\ \bibinfo {pages} {630} (\bibinfo {year} {2010})},\ \Eprint {https://arxiv.org/abs/1002.1310} {arXiv:1002.1310 [astro-ph.HE]} \BibitemShut {NoStop}%
\bibitem [{\citenamefont {Learned}\ and\ \citenamefont {Pakvasa}(1995)}]{Learned:1994wg}%
  \BibitemOpen
  \bibfield  {author} {\bibinfo {author} {\bibfnamefont {J.~G.}\ \bibnamefont {Learned}}\ and\ \bibinfo {author} {\bibfnamefont {S.}~\bibnamefont {Pakvasa}},\ }\bibfield  {title} {\bibinfo {title} {{Detecting $\nu_\tau$ oscillations at PeV energies}},\ }\href {https://doi.org/10.1016/0927-6505(94)00043-3} {\bibfield  {journal} {\bibinfo  {journal} {Astropart. Phys.}\ }\textbf {\bibinfo {volume} {3}},\ \bibinfo {pages} {267} (\bibinfo {year} {1995})},\ \Eprint {https://arxiv.org/abs/hep-ph/9405296} {arXiv:hep-ph/9405296} \BibitemShut {NoStop}%
\bibitem [{\citenamefont {Lipari}\ \emph {et~al.}(2007)\citenamefont {Lipari}, \citenamefont {Lusignoli},\ and\ \citenamefont {Meloni}}]{Lipari:2007su}%
  \BibitemOpen
  \bibfield  {author} {\bibinfo {author} {\bibfnamefont {P.}~\bibnamefont {Lipari}}, \bibinfo {author} {\bibfnamefont {M.}~\bibnamefont {Lusignoli}},\ and\ \bibinfo {author} {\bibfnamefont {D.}~\bibnamefont {Meloni}},\ }\bibfield  {title} {\bibinfo {title} {{Flavor composition and energy spectrum of astrophysical neutrinos}},\ }\href {https://doi.org/10.1103/PhysRevD.75.123005} {\bibfield  {journal} {\bibinfo  {journal} {Phys. Rev. D}\ }\textbf {\bibinfo {volume} {75}},\ \bibinfo {pages} {123005} (\bibinfo {year} {2007})},\ \Eprint {https://arxiv.org/abs/0704.0718} {arXiv:0704.0718 [astro-ph]} \BibitemShut {NoStop}%
\bibitem [{\citenamefont {Y{\"u}ksel}\ \emph {et~al.}(2008)\citenamefont {Y{\"u}ksel}, \citenamefont {Kistler}, \citenamefont {Beacom},\ and\ \citenamefont {Hopkins}}]{Yuksel:2008cu}%
  \BibitemOpen
  \bibfield  {author} {\bibinfo {author} {\bibfnamefont {H.}~\bibnamefont {Y{\"u}ksel}}, \bibinfo {author} {\bibfnamefont {M.~D.}\ \bibnamefont {Kistler}}, \bibinfo {author} {\bibfnamefont {J.~F.}\ \bibnamefont {Beacom}},\ and\ \bibinfo {author} {\bibfnamefont {A.~M.}\ \bibnamefont {Hopkins}},\ }\bibfield  {title} {\bibinfo {title} {{Revealing the high-redshift star formation rate with gamma-ray bursts}},\ }\href {https://doi.org/10.1086/591449} {\bibfield  {journal} {\bibinfo  {journal} {Astrophys. J. Lett.}\ }\textbf {\bibinfo {volume} {683}},\ \bibinfo {pages} {L5} (\bibinfo {year} {2008})},\ \Eprint {https://arxiv.org/abs/0804.4008} {arXiv:0804.4008 [astro-ph]} \BibitemShut {NoStop}%
\bibitem [{\citenamefont {Abdul~Karim}\ \emph {et~al.}(2025)\citenamefont {Abdul~Karim} \emph {et~al.}}]{DESI:2025zgx}%
  \BibitemOpen
  \bibfield  {author} {\bibinfo {author} {\bibfnamefont {M.}~\bibnamefont {Abdul~Karim}} \emph {et~al.} (\bibinfo {collaboration} {DESI}),\ }\bibfield  {title} {\bibinfo {title} {{DESI DR2 results. II. Measurements of baryon acoustic oscillations and cosmological constraints}},\ }\href {https://doi.org/10.1103/tr6y-kpc6} {\bibfield  {journal} {\bibinfo  {journal} {Phys. Rev. D}\ }\textbf {\bibinfo {volume} {112}},\ \bibinfo {pages} {083515} (\bibinfo {year} {2025})},\ \Eprint {https://arxiv.org/abs/2503.14738} {arXiv:2503.14738 [astro-ph.CO]} \BibitemShut {NoStop}%
\bibitem [{\citenamefont {Bustamante}\ \emph {et~al.}(2015)\citenamefont {Bustamante}, \citenamefont {Beacom},\ and\ \citenamefont {Winter}}]{Bustamante:2015waa}%
  \BibitemOpen
  \bibfield  {author} {\bibinfo {author} {\bibfnamefont {M.}~\bibnamefont {Bustamante}}, \bibinfo {author} {\bibfnamefont {J.~F.}\ \bibnamefont {Beacom}},\ and\ \bibinfo {author} {\bibfnamefont {W.}~\bibnamefont {Winter}},\ }\bibfield  {title} {\bibinfo {title} {{Theoretically palatable flavor combinations of astrophysical neutrinos}},\ }\href {https://doi.org/10.1103/PhysRevLett.115.161302} {\bibfield  {journal} {\bibinfo  {journal} {Phys. Rev. Lett.}\ }\textbf {\bibinfo {volume} {115}},\ \bibinfo {pages} {161302} (\bibinfo {year} {2015})},\ \Eprint {https://arxiv.org/abs/1506.02645} {arXiv:1506.02645 [astro-ph.HE]} \BibitemShut {NoStop}%
\bibitem [{\citenamefont {Song}\ \emph {et~al.}(2021)\citenamefont {Song}, \citenamefont {Li}, \citenamefont {Arg{\"u}elles}, \citenamefont {Bustamante},\ and\ \citenamefont {Vincent}}]{Song:2020nfh}%
  \BibitemOpen
  \bibfield  {author} {\bibinfo {author} {\bibfnamefont {N.}~\bibnamefont {Song}}, \bibinfo {author} {\bibfnamefont {S.~W.}\ \bibnamefont {Li}}, \bibinfo {author} {\bibfnamefont {C.~A.}\ \bibnamefont {Arg{\"u}elles}}, \bibinfo {author} {\bibfnamefont {M.}~\bibnamefont {Bustamante}},\ and\ \bibinfo {author} {\bibfnamefont {A.~C.}\ \bibnamefont {Vincent}},\ }\bibfield  {title} {\bibinfo {title} {{The future of high-energy astrophysical neutrino flavor measurements}},\ }\href {https://doi.org/10.1088/1475-7516/2021/04/054} {\bibfield  {journal} {\bibinfo  {journal} {JCAP}\ }\textbf {\bibinfo {volume} {04}}\bibfield  {number} {\bibinfo  {number} { (2021)},\ \bibinfo {pages} {054}},\ }\Eprint {https://arxiv.org/abs/2012.12893} {arXiv:2012.12893 [hep-ph]} \BibitemShut {NoStop}%
\bibitem [{\citenamefont {Aghanim}\ \emph {et~al.}(2020)\citenamefont {Aghanim} \emph {et~al.}}]{Planck:2018vyg}%
  \BibitemOpen
  \bibfield  {author} {\bibinfo {author} {\bibfnamefont {N.}~\bibnamefont {Aghanim}} \emph {et~al.} (\bibinfo {collaboration} {Planck}),\ }\bibfield  {title} {\bibinfo {title} {{Planck 2018 results. VI. Cosmological parameters}},\ }\href {https://doi.org/10.1051/0004-6361/201833910} {\bibfield  {journal} {\bibinfo  {journal} {Astron. Astrophys.}\ }\textbf {\bibinfo {volume} {641}},\ \bibinfo {pages} {A6} (\bibinfo {year} {2020})},\ \bibinfo {note} {[Erratum: Astron.~Astrophys. 652, C4 (2021)]},\ \Eprint {https://arxiv.org/abs/1807.06209} {arXiv:1807.06209 [astro-ph.CO]} \BibitemShut {NoStop}%
\bibitem [{\citenamefont {McMillan}(2016)}]{McMillan:2016jtx}%
  \BibitemOpen
  \bibfield  {author} {\bibinfo {author} {\bibfnamefont {P.~J.}\ \bibnamefont {McMillan}},\ }\bibfield  {title} {\bibinfo {title} {{The mass distribution and gravitational potential of the Milky Way}},\ }\href {https://doi.org/10.1093/mnras/stw2759} {\bibfield  {journal} {\bibinfo  {journal} {Mon. Not. Roy. Astron. Soc.}\ }\textbf {\bibinfo {volume} {465}},\ \bibinfo {pages} {76} (\bibinfo {year} {2016})},\ \Eprint {https://arxiv.org/abs/1608.00971} {arXiv:1608.00971 [astro-ph.GA]} \BibitemShut {NoStop}%
\bibitem [{\citenamefont {Schwefer}\ \emph {et~al.}(2023)\citenamefont {Schwefer}, \citenamefont {Mertsch},\ and\ \citenamefont {Wiebusch}}]{Schwefer:2022zly}%
  \BibitemOpen
  \bibfield  {author} {\bibinfo {author} {\bibfnamefont {G.}~\bibnamefont {Schwefer}}, \bibinfo {author} {\bibfnamefont {P.}~\bibnamefont {Mertsch}},\ and\ \bibinfo {author} {\bibfnamefont {C.}~\bibnamefont {Wiebusch}},\ }\bibfield  {title} {\bibinfo {title} {{Diffuse emission of Galactic high-energy neutrinos from a global fit of cosmic rays}},\ }\href {https://doi.org/10.3847/1538-4357/acc1e2} {\bibfield  {journal} {\bibinfo  {journal} {Astrophys. J.}\ }\textbf {\bibinfo {volume} {949}},\ \bibinfo {pages} {16} (\bibinfo {year} {2023})},\ \Eprint {https://arxiv.org/abs/2211.15607} {arXiv:2211.15607 [astro-ph.HE]} \BibitemShut {NoStop}%
\bibitem [{\citenamefont {Bustamante}(2024)}]{Bustamante:2023iyn}%
  \BibitemOpen
  \bibfield  {author} {\bibinfo {author} {\bibfnamefont {M.}~\bibnamefont {Bustamante}},\ }\bibfield  {title} {\bibinfo {title} {{The Milky Way shines in high-energy neutrinos}},\ }\href {https://doi.org/10.1038/s42254-023-00679-9} {\bibfield  {journal} {\bibinfo  {journal} {Nature Rev. Phys.}\ }\textbf {\bibinfo {volume} {6}},\ \bibinfo {pages} {8} (\bibinfo {year} {2024})},\ \Eprint {https://arxiv.org/abs/2312.08102} {arXiv:2312.08102 [astro-ph.HE]} \BibitemShut {NoStop}%
\bibitem [{\citenamefont {Abbasi}\ \emph {et~al.}(2023)\citenamefont {Abbasi} \emph {et~al.}}]{IceCube:2023ame}%
  \BibitemOpen
  \bibfield  {author} {\bibinfo {author} {\bibfnamefont {R.}~\bibnamefont {Abbasi}} \emph {et~al.} (\bibinfo {collaboration} {IceCube}),\ }\bibfield  {title} {\bibinfo {title} {{Observation of high-energy neutrinos from the Galactic plane}},\ }\href {https://doi.org/10.1126/science.adc9818} {\bibfield  {journal} {\bibinfo  {journal} {Science}\ }\textbf {\bibinfo {volume} {380}},\ \bibinfo {pages} {1338} (\bibinfo {year} {2023})},\ \Eprint {https://arxiv.org/abs/2307.04427} {arXiv:2307.04427 [astro-ph.HE]} \BibitemShut {NoStop}%
\bibitem [{\citenamefont {Abbasi}\ \emph {et~al.}(2026{\natexlab{d}})\citenamefont {Abbasi} \emph {et~al.}}]{IceCube:2026plr}%
  \BibitemOpen
  \bibfield  {author} {\bibinfo {author} {\bibfnamefont {R.}~\bibnamefont {Abbasi}} \emph {et~al.} (\bibinfo {collaboration} {IceCube}),\ }\bibfield  {title} {\bibinfo {title} {{High-energy neutrino emission from the Milky Way}},\ }\href@noop {} {\  (\bibinfo {year} {2026}{\natexlab{d}})},\ \Eprint {https://arxiv.org/abs/2607.25966} {arXiv:2607.25966 [astro-ph.HE]} \BibitemShut {NoStop}%
\bibitem [{\citenamefont {Abbasi}\ \emph {et~al.}(2026{\natexlab{e}})\citenamefont {Abbasi} \emph {et~al.}}]{IceCube:2026hqk}%
  \BibitemOpen
  \bibfield  {author} {\bibinfo {author} {\bibfnamefont {R.}~\bibnamefont {Abbasi}} \emph {et~al.} (\bibinfo {collaboration} {IceCube}),\ }\bibfield  {title} {\bibinfo {title} {{Measurement of the neutrino spectrum along the Galactic Plane with IceCube}},\ }\href@noop {} {\  (\bibinfo {year} {2026}{\natexlab{e}})},\ \Eprint {https://arxiv.org/abs/2611.12220} {arXiv:2611.12220 [astro-ph.HE]} \BibitemShut {NoStop}%
\bibitem [{\citenamefont {Bustamante}(2026{\natexlab{b}})}]{Bustamante:2026kbl}%
  \BibitemOpen
  \bibfield  {author} {\bibinfo {author} {\bibfnamefont {M.}~\bibnamefont {Bustamante}},\ }\bibfield  {title} {\bibinfo {title} {{Measuring the flavor composition of high-energy astrophysical neutrino sources}},\ }\href@noop {} {\  (\bibinfo {year} {2026}{\natexlab{b}})},\ \Eprint {https://arxiv.org/abs/2612.02406} {arXiv:2612.02406 [astro-ph.HE]} \BibitemShut {NoStop}%
\bibitem [{\citenamefont {Dziewo{\'n}ski}\ and\ \citenamefont {Anderson}(1981)}]{Dziewonski:1981xy}%
  \BibitemOpen
  \bibfield  {author} {\bibinfo {author} {\bibfnamefont {A.~M.}\ \bibnamefont {Dziewo{\'n}ski}}\ and\ \bibinfo {author} {\bibfnamefont {D.~L.}\ \bibnamefont {Anderson}},\ }\bibfield  {title} {\bibinfo {title} {{Preliminary reference Earth model}},\ }\href {https://doi.org/10.1016/0031-9201(81)90046-7} {\bibfield  {journal} {\bibinfo  {journal} {Phys. Earth Planet. Interiors}\ }\textbf {\bibinfo {volume} {25}},\ \bibinfo {pages} {297} (\bibinfo {year} {1981})}\BibitemShut {NoStop}%
\bibitem [{\citenamefont {Aartsen}\ \emph {et~al.}(2021)\citenamefont {Aartsen} \emph {et~al.}}]{IceCube-Gen2:2020qha}%
  \BibitemOpen
  \bibfield  {author} {\bibinfo {author} {\bibfnamefont {M.~G.}\ \bibnamefont {Aartsen}} \emph {et~al.} (\bibinfo {collaboration} {IceCube-Gen2}),\ }\bibfield  {title} {\bibinfo {title} {{IceCube-Gen2: the window to the extreme Universe}},\ }\href {https://doi.org/10.1088/1361-6471/abbd48} {\bibfield  {journal} {\bibinfo  {journal} {J. Phys. G}\ }\textbf {\bibinfo {volume} {48}},\ \bibinfo {pages} {060501} (\bibinfo {year} {2021})},\ \Eprint {https://arxiv.org/abs/2008.04323} {arXiv:2008.04323 [astro-ph.HE]} \BibitemShut {NoStop}%
\bibitem [{\citenamefont {Adri{\'a}n-Mart{\'\i}nez}\ \emph {et~al.}(2016)\citenamefont {Adri{\'a}n-Mart{\'\i}nez} \emph {et~al.}}]{KM3Net:2016zxf}%
  \BibitemOpen
  \bibfield  {author} {\bibinfo {author} {\bibfnamefont {S.}~\bibnamefont {Adri{\'a}n-Mart{\'\i}nez}} \emph {et~al.} (\bibinfo {collaboration} {KM3NeT}),\ }\bibfield  {title} {\bibinfo {title} {{Letter of intent for KM3NeT 2.0}},\ }\href {https://doi.org/10.1088/0954-3899/43/8/084001} {\bibfield  {journal} {\bibinfo  {journal} {J. Phys. G}\ }\textbf {\bibinfo {volume} {43}},\ \bibinfo {pages} {084001} (\bibinfo {year} {2016})},\ \Eprint {https://arxiv.org/abs/1601.07459} {arXiv:1601.07459 [astro-ph.IM]} \BibitemShut {NoStop}%
\bibitem [{\citenamefont {Avrorin}\ \emph {et~al.}(2021)\citenamefont {Avrorin} \emph {et~al.}}]{Baikal-GVD:2020irv}%
  \BibitemOpen
  \bibfield  {author} {\bibinfo {author} {\bibfnamefont {A.~D.}\ \bibnamefont {Avrorin}} \emph {et~al.} (\bibinfo {collaboration} {Baikal-GVD}),\ }\bibfield  {title} {\bibinfo {title} {{High-energy neutrino astronomy and the Baikal-GVD neutrino telescope}},\ }\href {https://doi.org/10.1134/S1063778821040062} {\bibfield  {journal} {\bibinfo  {journal} {Phys. Atom. Nucl.}\ }\textbf {\bibinfo {volume} {84}},\ \bibinfo {pages} {513} (\bibinfo {year} {2021})},\ \Eprint {https://arxiv.org/abs/2011.09209} {arXiv:2011.09209 [astro-ph.HE]} \BibitemShut {NoStop}%
\bibitem [{\citenamefont {Agostini}\ \emph {et~al.}(2020)\citenamefont {Agostini} \emph {et~al.}}]{P-ONE:2020ljt}%
  \BibitemOpen
  \bibfield  {author} {\bibinfo {author} {\bibfnamefont {M.}~\bibnamefont {Agostini}} \emph {et~al.} (\bibinfo {collaboration} {P-ONE}),\ }\bibfield  {title} {\bibinfo {title} {{The Pacific Ocean Neutrino Experiment}},\ }\href {https://doi.org/10.1038/s41550-020-1182-4} {\bibfield  {journal} {\bibinfo  {journal} {Nature Astron.}\ }\textbf {\bibinfo {volume} {4}},\ \bibinfo {pages} {913} (\bibinfo {year} {2020})},\ \Eprint {https://arxiv.org/abs/2005.09493} {arXiv:2005.09493 [astro-ph.HE]} \BibitemShut {NoStop}%
\bibitem [{\citenamefont {Ye}\ \emph {et~al.}(2023)\citenamefont {Ye} \emph {et~al.}}]{TRIDENT:2022hql}%
  \BibitemOpen
  \bibfield  {author} {\bibinfo {author} {\bibfnamefont {Z.~P.}\ \bibnamefont {Ye}} \emph {et~al.} (\bibinfo {collaboration} {TRIDENT}),\ }\bibfield  {title} {\bibinfo {title} {{A multi-cubic-kilometre neutrino telescope in the western Pacific Ocean}},\ }\href {https://doi.org/10.1038/s41550-023-02087-6} {\bibfield  {journal} {\bibinfo  {journal} {Nature Astron.}\ }\textbf {\bibinfo {volume} {7}},\ \bibinfo {pages} {1497} (\bibinfo {year} {2023})},\ \Eprint {https://arxiv.org/abs/2207.04519} {arXiv:2207.04519 [astro-ph.HE]} \BibitemShut {NoStop}%
\bibitem [{\citenamefont {Zhang}\ \emph {et~al.}(2025)\citenamefont {Zhang}, \citenamefont {Cui}, \citenamefont {Huang}, \citenamefont {Lin}, \citenamefont {Liu}, \citenamefont {Qiu}, \citenamefont {Shao}, \citenamefont {Shi}, \citenamefont {Xie},\ and\ \citenamefont {Yang}}]{Zhang:2024slv}%
  \BibitemOpen
  \bibfield  {author} {\bibinfo {author} {\bibfnamefont {H.}~\bibnamefont {Zhang}}, \bibinfo {author} {\bibfnamefont {Y.}~\bibnamefont {Cui}}, \bibinfo {author} {\bibfnamefont {Y.}~\bibnamefont {Huang}}, \bibinfo {author} {\bibfnamefont {S.}~\bibnamefont {Lin}}, \bibinfo {author} {\bibfnamefont {Y.}~\bibnamefont {Liu}}, \bibinfo {author} {\bibfnamefont {Z.}~\bibnamefont {Qiu}}, \bibinfo {author} {\bibfnamefont {C.}~\bibnamefont {Shao}}, \bibinfo {author} {\bibfnamefont {Y.}~\bibnamefont {Shi}}, \bibinfo {author} {\bibfnamefont {C.}~\bibnamefont {Xie}},\ and\ \bibinfo {author} {\bibfnamefont {L.}~\bibnamefont {Yang}},\ }\bibfield  {title} {\bibinfo {title} {{A proposed deep sea neutrino observatory in the Nanhai}},\ }\href {https://doi.org/10.1016/j.astropartphys.2025.103123} {\bibfield  {journal} {\bibinfo  {journal} {Astropart. Phys.}\ }\textbf {\bibinfo {volume} {171}},\ \bibinfo {pages} {103123} (\bibinfo {year} {2025})},\ \Eprint {https://arxiv.org/abs/2408.05122} {arXiv:2408.05122 [astro-ph.HE]}
  \BibitemShut {NoStop}%
\bibitem [{\citenamefont {Huang}\ \emph {et~al.}(2023)\citenamefont {Huang}, \citenamefont {Cao}, \citenamefont {Chen}, \citenamefont {Liu}, \citenamefont {Wang}, \citenamefont {You},\ and\ \citenamefont {Qi}}]{Huang:2023mzt}%
  \BibitemOpen
  \bibfield  {author} {\bibinfo {author} {\bibfnamefont {T.-Q.}\ \bibnamefont {Huang}}, \bibinfo {author} {\bibfnamefont {Z.}~\bibnamefont {Cao}}, \bibinfo {author} {\bibfnamefont {M.}~\bibnamefont {Chen}}, \bibinfo {author} {\bibfnamefont {J.}~\bibnamefont {Liu}}, \bibinfo {author} {\bibfnamefont {Z.}~\bibnamefont {Wang}}, \bibinfo {author} {\bibfnamefont {X.}~\bibnamefont {You}},\ and\ \bibinfo {author} {\bibfnamefont {Y.}~\bibnamefont {Qi}},\ }\bibfield  {title} {\bibinfo {title} {{Proposal for the High Energy Neutrino Telescope}},\ }\href {https://doi.org/10.22323/1.444.1080} {\bibfield  {journal} {\bibinfo  {journal} {PoS}\ }\textbf {\bibinfo {volume} {ICRC2023}},\ \bibinfo {pages} {1080} (\bibinfo {year} {2023})}\BibitemShut {NoStop}%
\bibitem [{\citenamefont {Beacom}\ \emph {et~al.}(2003{\natexlab{b}})\citenamefont {Beacom}, \citenamefont {Bell}, \citenamefont {Hooper}, \citenamefont {Pakvasa},\ and\ \citenamefont {Weiler}}]{Beacom:2003nh}%
  \BibitemOpen
  \bibfield  {author} {\bibinfo {author} {\bibfnamefont {J.~F.}\ \bibnamefont {Beacom}}, \bibinfo {author} {\bibfnamefont {N.~F.}\ \bibnamefont {Bell}}, \bibinfo {author} {\bibfnamefont {D.}~\bibnamefont {Hooper}}, \bibinfo {author} {\bibfnamefont {S.}~\bibnamefont {Pakvasa}},\ and\ \bibinfo {author} {\bibfnamefont {T.~J.}\ \bibnamefont {Weiler}},\ }\bibfield  {title} {\bibinfo {title} {{Measuring flavor ratios of high-energy astrophysical neutrinos}},\ }\href {https://doi.org/10.1103/PhysRevD.68.093005} {\bibfield  {journal} {\bibinfo  {journal} {Phys. Rev. D}\ }\textbf {\bibinfo {volume} {68}},\ \bibinfo {pages} {093005} (\bibinfo {year} {2003}{\natexlab{b}})},\ \bibinfo {note} {[Erratum: Phys.~Rev.~D 72, 019901 (2005)]},\ \Eprint {https://arxiv.org/abs/hep-ph/0307025} {arXiv:hep-ph/0307025} \BibitemShut {NoStop}%
\bibitem [{\citenamefont {{IceCube Collaboration}}(2026)}]{IceCube:IceTracksDR2}%
  \BibitemOpen
  \bibfield  {author} {\bibinfo {author} {\bibnamefont {{IceCube Collaboration}}},\ }\href {https://doi.org/10.7910/DVN/MMIIZA} {\bibinfo {title} {{IceCube second track data release IceTracks-DR2: data from 2008--2022 for neutrino source searches}}},\ \bibinfo {howpublished} {Harvard Dataverse, version 3.1} (\bibinfo {year} {2026})\BibitemShut {NoStop}%
\bibitem [{\citenamefont {Bustamante}(2026{\natexlab{c}})}]{Bustamante:2026knw}%
  \BibitemOpen
  \bibfield  {author} {\bibinfo {author} {\bibfnamefont {M.}~\bibnamefont {Bustamante}},\ }\bibfield  {title} {\bibinfo {title} {{Measuring the flavor composition of high-energy neutrinos from the Milky Way}},\ }\href@noop {} {\  (\bibinfo {year} {2026}{\natexlab{c}})},\ \Eprint {https://arxiv.org/abs/2611.34797} {arXiv:2611.34797 [astro-ph.HE]} \BibitemShut {NoStop}%
\bibitem [{\citenamefont {Bustamante}\ and\ \citenamefont {Ahlers}(2019)}]{Bustamante:2019sdb}%
  \BibitemOpen
  \bibfield  {author} {\bibinfo {author} {\bibfnamefont {M.}~\bibnamefont {Bustamante}}\ and\ \bibinfo {author} {\bibfnamefont {M.}~\bibnamefont {Ahlers}},\ }\bibfield  {title} {\bibinfo {title} {{Inferring the flavor of high-energy astrophysical neutrinos at their sources}},\ }\href {https://doi.org/10.1103/PhysRevLett.122.241101} {\bibfield  {journal} {\bibinfo  {journal} {Phys. Rev. Lett.}\ }\textbf {\bibinfo {volume} {122}},\ \bibinfo {pages} {241101} (\bibinfo {year} {2019})},\ \Eprint {https://arxiv.org/abs/1901.10087} {arXiv:1901.10087 [astro-ph.HE]} \BibitemShut {NoStop}%
\bibitem [{\citenamefont {Bustamante}\ \emph {et~al.}(2026{\natexlab{a}})\citenamefont {Bustamante}, \citenamefont {Liu},\ and\ \citenamefont {Barenboim}}]{Bustamante:2026aur}%
  \BibitemOpen
  \bibfield  {author} {\bibinfo {author} {\bibfnamefont {M.}~\bibnamefont {Bustamante}}, \bibinfo {author} {\bibfnamefont {Q.}~\bibnamefont {Liu}},\ and\ \bibinfo {author} {\bibfnamefont {G.}~\bibnamefont {Barenboim}},\ }\bibfield  {title} {\bibinfo {title} {{Measuring neutrino mixing above 1~TeV with astrophysical neutrinos}},\ }\href {https://doi.org/10.1103/76bd-86sg} {\bibfield  {journal} {\bibinfo  {journal} {Phys. Rev. D}\ }\textbf {\bibinfo {volume} {114}},\ \bibinfo {pages} {083005} (\bibinfo {year} {2026}{\natexlab{a}})},\ \Eprint {https://arxiv.org/abs/2602.14308} {arXiv:2602.14308 [hep-ph]} \BibitemShut {NoStop}%
\bibitem [{\citenamefont {Bustamante}\ \emph {et~al.}(2026{\natexlab{b}})\citenamefont {Bustamante}, \citenamefont {Liu},\ and\ \citenamefont {Barenboim}}]{Bustamante:2026zst}%
  \BibitemOpen
  \bibfield  {author} {\bibinfo {author} {\bibfnamefont {M.}~\bibnamefont {Bustamante}}, \bibinfo {author} {\bibfnamefont {Q.}~\bibnamefont {Liu}},\ and\ \bibinfo {author} {\bibfnamefont {G.}~\bibnamefont {Barenboim}},\ }\bibfield  {title} {\bibinfo {title} {{Astrophysical bounds on the high-energy evolution of neutrino mixing}},\ }\href {https://doi.org/10.1103/gvgb-x2pr} {\bibfield  {journal} {\bibinfo  {journal} {Phys. Rev. D}\ }\textbf {\bibinfo {volume} {114}},\ \bibinfo {pages} {055057} (\bibinfo {year} {2026}{\natexlab{b}})},\ \Eprint {https://arxiv.org/abs/2604.14409} {arXiv:2604.14409 [hep-ph]} \BibitemShut {NoStop}%
\bibitem [{\citenamefont {Fedynitch}\ \emph {et~al.}(2015)\citenamefont {Fedynitch}, \citenamefont {Engel}, \citenamefont {Gaisser}, \citenamefont {Riehn},\ and\ \citenamefont {Stanev}}]{Fedynitch:2015zma}%
  \BibitemOpen
  \bibfield  {author} {\bibinfo {author} {\bibfnamefont {A.}~\bibnamefont {Fedynitch}}, \bibinfo {author} {\bibfnamefont {R.}~\bibnamefont {Engel}}, \bibinfo {author} {\bibfnamefont {T.~K.}\ \bibnamefont {Gaisser}}, \bibinfo {author} {\bibfnamefont {F.}~\bibnamefont {Riehn}},\ and\ \bibinfo {author} {\bibfnamefont {T.}~\bibnamefont {Stanev}},\ }\bibfield  {title} {\bibinfo {title} {{Calculation of conventional and prompt lepton fluxes at very high energy}},\ }\href {https://doi.org/10.1051/epjconf/20159908001} {\bibfield  {journal} {\bibinfo  {journal} {EPJ Web Conf.}\ }\textbf {\bibinfo {volume} {99}},\ \bibinfo {pages} {08001} (\bibinfo {year} {2015})},\ \Eprint {https://arxiv.org/abs/1503.00544} {arXiv:1503.00544 [hep-ph]} \BibitemShut {NoStop}%
\bibitem [{\citenamefont {Riehn}\ \emph {et~al.}(2020)\citenamefont {Riehn}, \citenamefont {Engel}, \citenamefont {Fedynitch}, \citenamefont {Gaisser},\ and\ \citenamefont {Stanev}}]{Riehn:2019jet}%
  \BibitemOpen
  \bibfield  {author} {\bibinfo {author} {\bibfnamefont {F.}~\bibnamefont {Riehn}}, \bibinfo {author} {\bibfnamefont {R.}~\bibnamefont {Engel}}, \bibinfo {author} {\bibfnamefont {A.}~\bibnamefont {Fedynitch}}, \bibinfo {author} {\bibfnamefont {T.~K.}\ \bibnamefont {Gaisser}},\ and\ \bibinfo {author} {\bibfnamefont {T.}~\bibnamefont {Stanev}},\ }\bibfield  {title} {\bibinfo {title} {{Hadronic interaction model Sibyll 2.3d and extensive air showers}},\ }\href {https://doi.org/10.1103/PhysRevD.102.063002} {\bibfield  {journal} {\bibinfo  {journal} {Phys. Rev. D}\ }\textbf {\bibinfo {volume} {102}},\ \bibinfo {pages} {063002} (\bibinfo {year} {2020})},\ \Eprint {https://arxiv.org/abs/1912.03300} {arXiv:1912.03300 [hep-ph]} \BibitemShut {NoStop}%
\bibitem [{\citenamefont {Gaisser}(2012)}]{Gaisser:2011klf}%
  \BibitemOpen
  \bibfield  {author} {\bibinfo {author} {\bibfnamefont {T.~K.}\ \bibnamefont {Gaisser}},\ }\bibfield  {title} {\bibinfo {title} {{Spectrum of cosmic-ray nucleons, kaon production, and the atmospheric muon charge ratio}},\ }\href {https://doi.org/10.1016/j.astropartphys.2012.02.010} {\bibfield  {journal} {\bibinfo  {journal} {Astropart. Phys.}\ }\textbf {\bibinfo {volume} {35}},\ \bibinfo {pages} {801} (\bibinfo {year} {2012})},\ \Eprint {https://arxiv.org/abs/1111.6675} {arXiv:1111.6675 [astro-ph.HE]} \BibitemShut {NoStop}%
\bibitem [{\citenamefont {Cowan}\ \emph {et~al.}(2011)\citenamefont {Cowan}, \citenamefont {Cranmer}, \citenamefont {Gross},\ and\ \citenamefont {Vitells}}]{Cowan:2010js}%
  \BibitemOpen
  \bibfield  {author} {\bibinfo {author} {\bibfnamefont {G.}~\bibnamefont {Cowan}}, \bibinfo {author} {\bibfnamefont {K.}~\bibnamefont {Cranmer}}, \bibinfo {author} {\bibfnamefont {E.}~\bibnamefont {Gross}},\ and\ \bibinfo {author} {\bibfnamefont {O.}~\bibnamefont {Vitells}},\ }\bibfield  {title} {\bibinfo {title} {{Asymptotic formulae for likelihood-based tests of new physics}},\ }\href {https://doi.org/10.1140/epjc/s10052-011-1554-0} {\bibfield  {journal} {\bibinfo  {journal} {Eur. Phys. J. C}\ }\textbf {\bibinfo {volume} {71}},\ \bibinfo {pages} {1554} (\bibinfo {year} {2011})},\ \bibinfo {note} {[Erratum: Eur.~Phys.~J.~C 73, 2501 (2013)]},\ \Eprint {https://arxiv.org/abs/1007.1727} {arXiv:1007.1727 [physics.data-an]} \BibitemShut {NoStop}%
\bibitem [{\citenamefont {Wilks}(1938)}]{Wilks:1938dza}%
  \BibitemOpen
  \bibfield  {author} {\bibinfo {author} {\bibfnamefont {S.~S.}\ \bibnamefont {Wilks}},\ }\bibfield  {title} {\bibinfo {title} {{The large-sample distribution of the likelihood ratio for testing composite hypotheses}},\ }\href {https://doi.org/10.1214/aoms/1177732360} {\bibfield  {journal} {\bibinfo  {journal} {Annals Math. Statist.}\ }\textbf {\bibinfo {volume} {9}},\ \bibinfo {pages} {60} (\bibinfo {year} {1938})}\BibitemShut {NoStop}%
\bibitem [{\citenamefont {Baryakhtar}\ \emph {et~al.}(2017)\citenamefont {Baryakhtar}, \citenamefont {Lasenby},\ and\ \citenamefont {Teo}}]{Baryakhtar:2017ngi}%
  \BibitemOpen
  \bibfield  {author} {\bibinfo {author} {\bibfnamefont {M.}~\bibnamefont {Baryakhtar}}, \bibinfo {author} {\bibfnamefont {R.}~\bibnamefont {Lasenby}},\ and\ \bibinfo {author} {\bibfnamefont {M.}~\bibnamefont {Teo}},\ }\bibfield  {title} {\bibinfo {title} {{Black hole superradiance signatures of ultralight vectors}},\ }\href {https://doi.org/10.1103/PhysRevD.96.035019} {\bibfield  {journal} {\bibinfo  {journal} {Phys. Rev. D}\ }\textbf {\bibinfo {volume} {96}},\ \bibinfo {pages} {035019} (\bibinfo {year} {2017})},\ \Eprint {https://arxiv.org/abs/1704.05081} {arXiv:1704.05081 [hep-ph]} \BibitemShut {NoStop}%
\bibitem [{\citenamefont {He}\ \emph {et~al.}(2026)\citenamefont {He}, \citenamefont {Liu}, \citenamefont {Wang},\ and\ \citenamefont {Zhong}}]{He:2025bex}%
  \BibitemOpen
  \bibfield  {author} {\bibinfo {author} {\bibfnamefont {Y.}~\bibnamefont {He}}, \bibinfo {author} {\bibfnamefont {J.}~\bibnamefont {Liu}}, \bibinfo {author} {\bibfnamefont {X.-P.}\ \bibnamefont {Wang}},\ and\ \bibinfo {author} {\bibfnamefont {Y.-M.}\ \bibnamefont {Zhong}},\ }\bibfield  {title} {\bibinfo {title} {{Implications of the KM3NeT ultrahigh-energy event on neutrino self-interactions}},\ }\href {https://doi.org/10.1103/bb85-7kyf} {\bibfield  {journal} {\bibinfo  {journal} {Phys. Rev. D}\ }\textbf {\bibinfo {volume} {113}},\ \bibinfo {pages} {043022} (\bibinfo {year} {2026})},\ \Eprint {https://arxiv.org/abs/2504.20163} {arXiv:2504.20163 [hep-ph]} \BibitemShut {NoStop}%
\bibitem [{\citenamefont {Testagrossa}\ \emph {et~al.}(2024)\citenamefont {Testagrossa}, \citenamefont {Fiorillo},\ and\ \citenamefont {Bustamante}}]{Testagrossa:2023ukh}%
  \BibitemOpen
  \bibfield  {author} {\bibinfo {author} {\bibfnamefont {F.}~\bibnamefont {Testagrossa}}, \bibinfo {author} {\bibfnamefont {D.~F.~G.}\ \bibnamefont {Fiorillo}},\ and\ \bibinfo {author} {\bibfnamefont {M.}~\bibnamefont {Bustamante}},\ }\bibfield  {title} {\bibinfo {title} {{Two-detector flavor sensitivity to ultrahigh-energy cosmic neutrinos}},\ }\href {https://doi.org/10.1103/PhysRevD.110.083026} {\bibfield  {journal} {\bibinfo  {journal} {Phys. Rev. D}\ }\textbf {\bibinfo {volume} {110}},\ \bibinfo {pages} {083026} (\bibinfo {year} {2024})},\ \Eprint {https://arxiv.org/abs/2310.12215} {arXiv:2310.12215 [astro-ph.HE]} \BibitemShut {NoStop}%
\bibitem [{\citenamefont {Coleman}\ \emph {et~al.}(2024)\citenamefont {Coleman}, \citenamefont {Ericsson}, \citenamefont {Glaser},\ and\ \citenamefont {Bustamante}}]{Coleman:2024scd}%
  \BibitemOpen
  \bibfield  {author} {\bibinfo {author} {\bibfnamefont {A.}~\bibnamefont {Coleman}}, \bibinfo {author} {\bibfnamefont {O.}~\bibnamefont {Ericsson}}, \bibinfo {author} {\bibfnamefont {C.}~\bibnamefont {Glaser}},\ and\ \bibinfo {author} {\bibfnamefont {M.}~\bibnamefont {Bustamante}},\ }\bibfield  {title} {\bibinfo {title} {{Flavor composition of ultrahigh-energy cosmic neutrinos: measurement forecasts for in-ice radio-based EeV neutrino telescopes}},\ }\href {https://doi.org/10.1103/PhysRevD.110.023044} {\bibfield  {journal} {\bibinfo  {journal} {Phys. Rev. D}\ }\textbf {\bibinfo {volume} {110}},\ \bibinfo {pages} {023044} (\bibinfo {year} {2024})},\ \Eprint {https://arxiv.org/abs/2402.02432} {arXiv:2402.02432 [astro-ph.HE]} \BibitemShut {NoStop}%
\bibitem [{\citenamefont {Burgos-Mond{\'e}jar}\ \emph {et~al.}(2026)\citenamefont {Burgos-Mond{\'e}jar}, \citenamefont {Thompson},\ and\ \citenamefont {Arg{\"u}elles}}]{Burgos-Mondejar:2026ikk}%
  \BibitemOpen
  \bibfield  {author} {\bibinfo {author} {\bibfnamefont {A.}~\bibnamefont {Burgos-Mond{\'e}jar}}, \bibinfo {author} {\bibfnamefont {W.~G.}\ \bibnamefont {Thompson}},\ and\ \bibinfo {author} {\bibfnamefont {C.~A.}\ \bibnamefont {Arg{\"u}elles}},\ }\bibfield  {title} {\bibinfo {title} {{Three-technology ultra-high-energy neutrino flavor measurement}},\ }\href@noop {} {\  (\bibinfo {year} {2026})},\ \Eprint {https://arxiv.org/abs/2608.22556} {arXiv:2608.22556 [hep-ph]} \BibitemShut {NoStop}%
\bibitem [{\citenamefont {Li}\ \emph {et~al.}(2019)\citenamefont {Li}, \citenamefont {Bustamante},\ and\ \citenamefont {Beacom}}]{Li:2016kra}%
  \BibitemOpen
  \bibfield  {author} {\bibinfo {author} {\bibfnamefont {S.~W.}\ \bibnamefont {Li}}, \bibinfo {author} {\bibfnamefont {M.}~\bibnamefont {Bustamante}},\ and\ \bibinfo {author} {\bibfnamefont {J.~F.}\ \bibnamefont {Beacom}},\ }\bibfield  {title} {\bibinfo {title} {{Echo technique to distinguish flavors of astrophysical neutrinos}},\ }\href {https://doi.org/10.1103/PhysRevLett.122.151101} {\bibfield  {journal} {\bibinfo  {journal} {Phys. Rev. Lett.}\ }\textbf {\bibinfo {volume} {122}},\ \bibinfo {pages} {151101} (\bibinfo {year} {2019})},\ \Eprint {https://arxiv.org/abs/1606.06290} {arXiv:1606.06290 [astro-ph.HE]} \BibitemShut {NoStop}%
\bibitem [{\citenamefont {Steuer}\ and\ \citenamefont {K{\"o}pke}(2018)}]{Steuer:2017tca}%
  \BibitemOpen
  \bibfield  {author} {\bibinfo {author} {\bibfnamefont {A.}~\bibnamefont {Steuer}}\ and\ \bibinfo {author} {\bibfnamefont {L.}~\bibnamefont {K{\"o}pke}} (\bibinfo {collaboration} {IceCube}),\ }\bibfield  {title} {\bibinfo {title} {{Delayed light emission to distinguish astrophysical neutrino flavors in IceCube}},\ }\href {https://doi.org/10.22323/1.301.1008} {\bibfield  {journal} {\bibinfo  {journal} {PoS}\ }\textbf {\bibinfo {volume} {ICRC2017}},\ \bibinfo {pages} {1008} (\bibinfo {year} {2018})}\BibitemShut {NoStop}%
\bibitem [{\citenamefont {Farrag}\ \emph {et~al.}(2023)\citenamefont {Farrag} \emph {et~al.}}]{Farrag:2023jut}%
  \BibitemOpen
  \bibfield  {author} {\bibinfo {author} {\bibfnamefont {K.}~\bibnamefont {Farrag}} \emph {et~al.},\ }\bibfield  {title} {\bibinfo {title} {{Distinguishing $\nu_\tau$ neutrinos using the neutron echo technique with next generation ice Cherenkov telescopes}},\ }\href {https://doi.org/10.22323/1.444.1211} {\bibfield  {journal} {\bibinfo  {journal} {PoS}\ }\textbf {\bibinfo {volume} {ICRC2023}},\ \bibinfo {pages} {1211} (\bibinfo {year} {2023})}\BibitemShut {NoStop}%
\bibitem [{\citenamefont {Dutta}\ \emph {et~al.}(2025)\citenamefont {Dutta} \emph {et~al.}}]{IceCube:2025paj}%
  \BibitemOpen
  \bibfield  {author} {\bibinfo {author} {\bibfnamefont {K.}~\bibnamefont {Dutta}} \emph {et~al.} (\bibinfo {collaboration} {IceCube}),\ }\bibfield  {title} {\bibinfo {title} {{Very late afterpulses and search for the neutron echo in IceCube}},\ }\href {https://doi.org/10.22323/1.501.1030} {\bibfield  {journal} {\bibinfo  {journal} {PoS}\ }\textbf {\bibinfo {volume} {ICRC2025}},\ \bibinfo {pages} {1030} (\bibinfo {year} {2025})},\ \Eprint {https://arxiv.org/abs/2507.07042} {arXiv:2507.07042 [astro-ph.HE]} \BibitemShut {NoStop}%
\bibitem [{\citenamefont {Wen}\ \emph {et~al.}(2026)\citenamefont {Wen}, \citenamefont {Arg{\"u}elles},\ and\ \citenamefont {Palomares-Ruiz}}]{Wen:2026ngx}%
  \BibitemOpen
  \bibfield  {author} {\bibinfo {author} {\bibfnamefont {A.~Y.}\ \bibnamefont {Wen}}, \bibinfo {author} {\bibfnamefont {C.~A.}\ \bibnamefont {Arg{\"u}elles}},\ and\ \bibinfo {author} {\bibfnamefont {S.}~\bibnamefont {Palomares-Ruiz}},\ }\bibfield  {title} {\bibinfo {title} {{Visible inelasticity as a probe of tau flavor content of astrophysical neutrinos}},\ }\href@noop {} {\  (\bibinfo {year} {2026})},\ \Eprint {https://arxiv.org/abs/2605.29105} {arXiv:2605.29105 [hep-ph]} \BibitemShut {NoStop}%
\bibitem [{\citenamefont {Denner}\ \emph {et~al.}(1992)\citenamefont {Denner}, \citenamefont {Eck}, \citenamefont {Hahn},\ and\ \citenamefont {K{\"u}blbeck}}]{Denner:1992me}%
  \BibitemOpen
  \bibfield  {author} {\bibinfo {author} {\bibfnamefont {A.}~\bibnamefont {Denner}}, \bibinfo {author} {\bibfnamefont {H.}~\bibnamefont {Eck}}, \bibinfo {author} {\bibfnamefont {O.}~\bibnamefont {Hahn}},\ and\ \bibinfo {author} {\bibfnamefont {J.}~\bibnamefont {K{\"u}blbeck}},\ }\bibfield  {title} {\bibinfo {title} {{Compact Feynman rules for Majorana fermions}},\ }\href {https://doi.org/10.1016/0370-2693(92)91045-B} {\bibfield  {journal} {\bibinfo  {journal} {Phys. Lett. B}\ }\textbf {\bibinfo {volume} {291}},\ \bibinfo {pages} {278} (\bibinfo {year} {1992})}\BibitemShut {NoStop}%
\bibitem [{\citenamefont {Ringwald}\ and\ \citenamefont {Wong}(2004)}]{Ringwald:2004np}%
  \BibitemOpen
  \bibfield  {author} {\bibinfo {author} {\bibfnamefont {A.}~\bibnamefont {Ringwald}}\ and\ \bibinfo {author} {\bibfnamefont {Y.~Y.~Y.}\ \bibnamefont {Wong}},\ }\bibfield  {title} {\bibinfo {title} {{Gravitational clustering of relic neutrinos and implications for their detection}},\ }\href {https://doi.org/10.1088/1475-7516/2004/12/005} {\bibfield  {journal} {\bibinfo  {journal} {JCAP}\ }\textbf {\bibinfo {volume} {12}}\bibfield  {number} {\bibinfo  {number} { (2004)},\ \bibinfo {pages} {005}},\ }\Eprint {https://arxiv.org/abs/hep-ph/0408241} {arXiv:hep-ph/0408241} \BibitemShut {NoStop}%
\bibitem [{\citenamefont {de~Salas}\ \emph {et~al.}(2017)\citenamefont {de~Salas}, \citenamefont {Gariazzo}, \citenamefont {Lesgourgues},\ and\ \citenamefont {Pastor}}]{deSalas:2017wtt}%
  \BibitemOpen
  \bibfield  {author} {\bibinfo {author} {\bibfnamefont {P.~F.}\ \bibnamefont {de~Salas}}, \bibinfo {author} {\bibfnamefont {S.}~\bibnamefont {Gariazzo}}, \bibinfo {author} {\bibfnamefont {J.}~\bibnamefont {Lesgourgues}},\ and\ \bibinfo {author} {\bibfnamefont {S.}~\bibnamefont {Pastor}},\ }\bibfield  {title} {\bibinfo {title} {{Calculation of the local density of relic neutrinos}},\ }\href {https://doi.org/10.1088/1475-7516/2017/09/034} {\bibfield  {journal} {\bibinfo  {journal} {JCAP}\ }\textbf {\bibinfo {volume} {09}}\bibfield  {number} {\bibinfo  {number} { (2017)},\ \bibinfo {pages} {034}},\ }\Eprint {https://arxiv.org/abs/1706.09850} {arXiv:1706.09850 [astro-ph.CO]} \BibitemShut {NoStop}%
\bibitem [{\citenamefont {Mertsch}\ \emph {et~al.}(2020)\citenamefont {Mertsch}, \citenamefont {Parimbelli}, \citenamefont {de~Salas}, \citenamefont {Gariazzo}, \citenamefont {Lesgourgues},\ and\ \citenamefont {Pastor}}]{Mertsch:2019qjv}%
  \BibitemOpen
  \bibfield  {author} {\bibinfo {author} {\bibfnamefont {P.}~\bibnamefont {Mertsch}}, \bibinfo {author} {\bibfnamefont {G.}~\bibnamefont {Parimbelli}}, \bibinfo {author} {\bibfnamefont {P.~F.}\ \bibnamefont {de~Salas}}, \bibinfo {author} {\bibfnamefont {S.}~\bibnamefont {Gariazzo}}, \bibinfo {author} {\bibfnamefont {J.}~\bibnamefont {Lesgourgues}},\ and\ \bibinfo {author} {\bibfnamefont {S.}~\bibnamefont {Pastor}},\ }\bibfield  {title} {\bibinfo {title} {{Neutrino clustering in the Milky Way and beyond}},\ }\href {https://doi.org/10.1088/1475-7516/2020/01/015} {\bibfield  {journal} {\bibinfo  {journal} {JCAP}\ }\textbf {\bibinfo {volume} {01}}\bibfield  {number} {\bibinfo  {number} { (2020)},\ \bibinfo {pages} {015}},\ }\Eprint {https://arxiv.org/abs/1910.13388} {arXiv:1910.13388 [astro-ph.CO]} \BibitemShut {NoStop}%
\bibitem [{\citenamefont {G{\'o}rski}\ \emph {et~al.}(2005)\citenamefont {G{\'o}rski}, \citenamefont {Hivon}, \citenamefont {Banday}, \citenamefont {Wandelt}, \citenamefont {Hansen}, \citenamefont {Reinecke},\ and\ \citenamefont {Bartelmann}}]{Gorski:2004by}%
  \BibitemOpen
  \bibfield  {author} {\bibinfo {author} {\bibfnamefont {K.~M.}\ \bibnamefont {G{\'o}rski}}, \bibinfo {author} {\bibfnamefont {E.}~\bibnamefont {Hivon}}, \bibinfo {author} {\bibfnamefont {A.~J.}\ \bibnamefont {Banday}}, \bibinfo {author} {\bibfnamefont {B.~D.}\ \bibnamefont {Wandelt}}, \bibinfo {author} {\bibfnamefont {F.~K.}\ \bibnamefont {Hansen}}, \bibinfo {author} {\bibfnamefont {M.}~\bibnamefont {Reinecke}},\ and\ \bibinfo {author} {\bibfnamefont {M.}~\bibnamefont {Bartelmann}},\ }\bibfield  {title} {\bibinfo {title} {{HEALPix: a framework for high-resolution discretization and fast analysis of data distributed on the sphere}},\ }\href {https://doi.org/10.1086/427976} {\bibfield  {journal} {\bibinfo  {journal} {Astrophys. J.}\ }\textbf {\bibinfo {volume} {622}},\ \bibinfo {pages} {759} (\bibinfo {year} {2005})},\ \Eprint {https://arxiv.org/abs/astro-ph/0409513} {arXiv:astro-ph/0409513} \BibitemShut {NoStop}%
\bibitem [{\citenamefont {Petropavlova}(2026)}]{Petropavlova:2025baq}%
  \BibitemOpen
  \bibfield  {author} {\bibinfo {author} {\bibfnamefont {M.}~\bibnamefont {Petropavlova}},\ }\bibfield  {title} {\bibinfo {title} {{Left-chiral neutrino secret interactions probed by high-energy neutrinos surviving the cosmic neutrino background}},\ }\href {https://doi.org/10.3390/universe12110320} {\bibfield  {journal} {\bibinfo  {journal} {Universe}\ }\textbf {\bibinfo {volume} {12}},\ \bibinfo {pages} {320} (\bibinfo {year} {2026})},\ \Eprint {https://arxiv.org/abs/2505.14332} {arXiv:2505.14332 [hep-ph]} \BibitemShut {NoStop}%
\bibitem [{\citenamefont {Barr}\ \emph {et~al.}(2006)\citenamefont {Barr}, \citenamefont {Gaisser}, \citenamefont {Robbins},\ and\ \citenamefont {Stanev}}]{Barr:2006it}%
  \BibitemOpen
  \bibfield  {author} {\bibinfo {author} {\bibfnamefont {G.~D.}\ \bibnamefont {Barr}}, \bibinfo {author} {\bibfnamefont {T.~K.}\ \bibnamefont {Gaisser}}, \bibinfo {author} {\bibfnamefont {S.}~\bibnamefont {Robbins}},\ and\ \bibinfo {author} {\bibfnamefont {T.}~\bibnamefont {Stanev}},\ }\bibfield  {title} {\bibinfo {title} {{Uncertainties in atmospheric neutrino fluxes}},\ }\href {https://doi.org/10.1103/PhysRevD.74.094009} {\bibfield  {journal} {\bibinfo  {journal} {Phys. Rev. D}\ }\textbf {\bibinfo {volume} {74}},\ \bibinfo {pages} {094009} (\bibinfo {year} {2006})},\ \Eprint {https://arxiv.org/abs/astro-ph/0611266} {arXiv:astro-ph/0611266} \BibitemShut {NoStop}%
\bibitem [{\citenamefont {Bustamante}\ and\ \citenamefont {Liu}(2026)}]{Bustamante:2026fxa}%
  \BibitemOpen
  \bibfield  {author} {\bibinfo {author} {\bibfnamefont {M.}~\bibnamefont {Bustamante}}\ and\ \bibinfo {author} {\bibfnamefont {Q.}~\bibnamefont {Liu}},\ }\bibfield  {title} {\bibinfo {title} {{Constraining tau-sterile neutrino mixing with high-energy astrophysical neutrinos}},\ }\href@noop {} {\  (\bibinfo {year} {2026})},\ \Eprint {https://arxiv.org/abs/2611.05170} {arXiv:2611.05170 [hep-ph]} \BibitemShut {NoStop}%
\bibitem [{\citenamefont {Kumar~Poddar}\ \emph {et~al.}(2021)\citenamefont {Kumar~Poddar}, \citenamefont {Mohanty},\ and\ \citenamefont {Jana}}]{KumarPoddar:2020kdz}%
  \BibitemOpen
  \bibfield  {author} {\bibinfo {author} {\bibfnamefont {T.}~\bibnamefont {Kumar~Poddar}}, \bibinfo {author} {\bibfnamefont {S.}~\bibnamefont {Mohanty}},\ and\ \bibinfo {author} {\bibfnamefont {S.}~\bibnamefont {Jana}},\ }\bibfield  {title} {\bibinfo {title} {{Constraints on long range force from perihelion precession of planets in a gauged $L_e-L_{\mu,\tau}$ scenario}},\ }\href {https://doi.org/10.1140/epjc/s10052-021-09078-9} {\bibfield  {journal} {\bibinfo  {journal} {Eur. Phys. J. C}\ }\textbf {\bibinfo {volume} {81}},\ \bibinfo {pages} {286} (\bibinfo {year} {2021})},\ \Eprint {https://arxiv.org/abs/2002.02935} {arXiv:2002.02935 [hep-ph]} \BibitemShut {NoStop}%
\bibitem [{\citenamefont {Li}\ and\ \citenamefont {Xu}(2023{\natexlab{a}})}]{Li:2023vpv}%
  \BibitemOpen
  \bibfield  {author} {\bibinfo {author} {\bibfnamefont {S.-P.}\ \bibnamefont {Li}}\ and\ \bibinfo {author} {\bibfnamefont {X.-J.}\ \bibnamefont {Xu}},\ }\bibfield  {title} {\bibinfo {title} {{Production rates of dark photons and $Z'$ in the Sun and stellar cooling bounds}},\ }\href {https://doi.org/10.1088/1475-7516/2023/09/009} {\bibfield  {journal} {\bibinfo  {journal} {JCAP}\ }\textbf {\bibinfo {volume} {09}}\bibfield  {number} {\bibinfo  {number} { (2023)},\ \bibinfo {pages} {009}},\ }\Eprint {https://arxiv.org/abs/2304.12907} {arXiv:2304.12907 [hep-ph]} \BibitemShut {NoStop}%
\bibitem [{\citenamefont {Coloma}\ \emph {et~al.}(2022)\citenamefont {Coloma}, \citenamefont {Gonz{\'a}lez-Garc{\'\i}a}, \citenamefont {Maltoni}, \citenamefont {Pinheiro},\ and\ \citenamefont {Urrea}}]{Coloma:2022umy}%
  \BibitemOpen
  \bibfield  {author} {\bibinfo {author} {\bibfnamefont {P.}~\bibnamefont {Coloma}}, \bibinfo {author} {\bibfnamefont {M.~C.}\ \bibnamefont {Gonz{\'a}lez-Garc{\'\i}a}}, \bibinfo {author} {\bibfnamefont {M.}~\bibnamefont {Maltoni}}, \bibinfo {author} {\bibfnamefont {J.~P.}\ \bibnamefont {Pinheiro}},\ and\ \bibinfo {author} {\bibfnamefont {S.}~\bibnamefont {Urrea}},\ }\bibfield  {title} {\bibinfo {title} {{Constraining new physics with Borexino Phase-II spectral data}},\ }\href {https://doi.org/10.1007/JHEP07(2022)138} {\bibfield  {journal} {\bibinfo  {journal} {JHEP}\ }\textbf {\bibinfo {volume} {07}}\bibfield  {number} {\bibinfo  {number} { (2022)},\ \bibinfo {pages} {138}},\ }\bibinfo {note} {[Erratum: JHEP 11, 138 (2022)]},\ \Eprint {https://arxiv.org/abs/2204.03011} {arXiv:2204.03011 [hep-ph]} \BibitemShut {NoStop}%
\bibitem [{\citenamefont {Ilten}\ \emph {et~al.}(2018)\citenamefont {Ilten}, \citenamefont {Soreq}, \citenamefont {Williams},\ and\ \citenamefont {Xue}}]{Ilten:2018crw}%
  \BibitemOpen
  \bibfield  {author} {\bibinfo {author} {\bibfnamefont {P.}~\bibnamefont {Ilten}}, \bibinfo {author} {\bibfnamefont {Y.}~\bibnamefont {Soreq}}, \bibinfo {author} {\bibfnamefont {M.}~\bibnamefont {Williams}},\ and\ \bibinfo {author} {\bibfnamefont {W.}~\bibnamefont {Xue}},\ }\bibfield  {title} {\bibinfo {title} {{Serendipity in dark photon searches}},\ }\href {https://doi.org/10.1007/JHEP06(2018)004} {\bibfield  {journal} {\bibinfo  {journal} {JHEP}\ }\textbf {\bibinfo {volume} {06}}\bibfield  {number} {\bibinfo  {number} { (2018)},\ \bibinfo {pages} {004}},\ }\Eprint {https://arxiv.org/abs/1801.04847} {arXiv:1801.04847 [hep-ph]} \BibitemShut {NoStop}%
\bibitem [{\citenamefont {Baruch}\ \emph {et~al.}(2022)\citenamefont {Baruch}, \citenamefont {Ilten}, \citenamefont {Soreq},\ and\ \citenamefont {Williams}}]{Baruch:2022esd}%
  \BibitemOpen
  \bibfield  {author} {\bibinfo {author} {\bibfnamefont {C.}~\bibnamefont {Baruch}}, \bibinfo {author} {\bibfnamefont {P.}~\bibnamefont {Ilten}}, \bibinfo {author} {\bibfnamefont {Y.}~\bibnamefont {Soreq}},\ and\ \bibinfo {author} {\bibfnamefont {M.}~\bibnamefont {Williams}},\ }\bibfield  {title} {\bibinfo {title} {{Axial vectors in DarkCast}},\ }\href {https://doi.org/10.1007/JHEP11(2022)124} {\bibfield  {journal} {\bibinfo  {journal} {JHEP}\ }\textbf {\bibinfo {volume} {11}}\bibfield  {number} {\bibinfo  {number} { (2022)},\ \bibinfo {pages} {124}},\ }\Eprint {https://arxiv.org/abs/2206.08563} {arXiv:2206.08563 [hep-ph]} \BibitemShut {NoStop}%
\bibitem [{\citenamefont {Sabti}\ \emph {et~al.}(2020)\citenamefont {Sabti}, \citenamefont {Alvey}, \citenamefont {Escudero}, \citenamefont {Fairbairn},\ and\ \citenamefont {Blas}}]{Sabti:2019mhn}%
  \BibitemOpen
  \bibfield  {author} {\bibinfo {author} {\bibfnamefont {N.}~\bibnamefont {Sabti}}, \bibinfo {author} {\bibfnamefont {J.}~\bibnamefont {Alvey}}, \bibinfo {author} {\bibfnamefont {M.}~\bibnamefont {Escudero}}, \bibinfo {author} {\bibfnamefont {M.}~\bibnamefont {Fairbairn}},\ and\ \bibinfo {author} {\bibfnamefont {D.}~\bibnamefont {Blas}},\ }\bibfield  {title} {\bibinfo {title} {{Refined bounds on MeV-scale thermal dark sectors from BBN and the CMB}},\ }\href {https://doi.org/10.1088/1475-7516/2020/01/004} {\bibfield  {journal} {\bibinfo  {journal} {JCAP}\ }\textbf {\bibinfo {volume} {01}}\bibfield  {number} {\bibinfo  {number} { (2020)},\ \bibinfo {pages} {004}},\ }\Eprint {https://arxiv.org/abs/1910.01649} {arXiv:1910.01649 [hep-ph]} \BibitemShut {NoStop}%
\bibitem [{\citenamefont {Brune}\ and\ \citenamefont {P{\"a}s}(2019)}]{Brune:2018sab}%
  \BibitemOpen
  \bibfield  {author} {\bibinfo {author} {\bibfnamefont {T.}~\bibnamefont {Brune}}\ and\ \bibinfo {author} {\bibfnamefont {H.}~\bibnamefont {P{\"a}s}},\ }\bibfield  {title} {\bibinfo {title} {{Massive Majorons and constraints on the Majoron-neutrino coupling}},\ }\href {https://doi.org/10.1103/PhysRevD.99.096005} {\bibfield  {journal} {\bibinfo  {journal} {Phys. Rev. D}\ }\textbf {\bibinfo {volume} {99}},\ \bibinfo {pages} {096005} (\bibinfo {year} {2019})},\ \Eprint {https://arxiv.org/abs/1808.08158} {arXiv:1808.08158 [hep-ph]} \BibitemShut {NoStop}%
\bibitem [{\citenamefont {Laha}\ \emph {et~al.}(2014)\citenamefont {Laha}, \citenamefont {Dasgupta},\ and\ \citenamefont {Beacom}}]{Laha:2013xua}%
  \BibitemOpen
  \bibfield  {author} {\bibinfo {author} {\bibfnamefont {R.}~\bibnamefont {Laha}}, \bibinfo {author} {\bibfnamefont {B.}~\bibnamefont {Dasgupta}},\ and\ \bibinfo {author} {\bibfnamefont {J.~F.}\ \bibnamefont {Beacom}},\ }\bibfield  {title} {\bibinfo {title} {{Constraints on new neutrino interactions via light Abelian vector bosons}},\ }\href {https://doi.org/10.1103/PhysRevD.89.093025} {\bibfield  {journal} {\bibinfo  {journal} {Phys. Rev. D}\ }\textbf {\bibinfo {volume} {89}},\ \bibinfo {pages} {093025} (\bibinfo {year} {2014})},\ \Eprint {https://arxiv.org/abs/1304.3460} {arXiv:1304.3460 [hep-ph]} \BibitemShut {NoStop}%
\bibitem [{\citenamefont {Fiorillo}\ \emph {et~al.}(2023)\citenamefont {Fiorillo}, \citenamefont {Raffelt},\ and\ \citenamefont {Vitagliano}}]{Fiorillo:2022cdq}%
  \BibitemOpen
  \bibfield  {author} {\bibinfo {author} {\bibfnamefont {D.~F.~G.}\ \bibnamefont {Fiorillo}}, \bibinfo {author} {\bibfnamefont {G.~G.}\ \bibnamefont {Raffelt}},\ and\ \bibinfo {author} {\bibfnamefont {E.}~\bibnamefont {Vitagliano}},\ }\bibfield  {title} {\bibinfo {title} {{Strong Supernova 1987A constraints on bosons decaying to neutrinos}},\ }\href {https://doi.org/10.1103/PhysRevLett.131.021001} {\bibfield  {journal} {\bibinfo  {journal} {Phys. Rev. Lett.}\ }\textbf {\bibinfo {volume} {131}},\ \bibinfo {pages} {021001} (\bibinfo {year} {2023})},\ \Eprint {https://arxiv.org/abs/2209.11773} {arXiv:2209.11773 [hep-ph]} \BibitemShut {NoStop}%
\bibitem [{\citenamefont {Akita}\ \emph {et~al.}(2024)\citenamefont {Akita}, \citenamefont {Im}, \citenamefont {Masud},\ and\ \citenamefont {Yun}}]{Akita:2023iwq}%
  \BibitemOpen
  \bibfield  {author} {\bibinfo {author} {\bibfnamefont {K.}~\bibnamefont {Akita}}, \bibinfo {author} {\bibfnamefont {S.~H.}\ \bibnamefont {Im}}, \bibinfo {author} {\bibfnamefont {M.}~\bibnamefont {Masud}},\ and\ \bibinfo {author} {\bibfnamefont {S.}~\bibnamefont {Yun}},\ }\bibfield  {title} {\bibinfo {title} {{Limits on heavy neutral leptons, $Z'$ bosons and majorons from high-energy supernova neutrinos}},\ }\href {https://doi.org/10.1007/JHEP07(2024)057} {\bibfield  {journal} {\bibinfo  {journal} {JHEP}\ }\textbf {\bibinfo {volume} {07}}\bibfield  {number} {\bibinfo  {number} { (2024)},\ \bibinfo {pages} {057}},\ }\Eprint {https://arxiv.org/abs/2312.13627} {arXiv:2312.13627 [hep-ph]} \BibitemShut {NoStop}%
\bibitem [{\citenamefont {Li}\ and\ \citenamefont {Xu}(2023{\natexlab{b}})}]{Li:2023puz}%
  \BibitemOpen
  \bibfield  {author} {\bibinfo {author} {\bibfnamefont {S.-P.}\ \bibnamefont {Li}}\ and\ \bibinfo {author} {\bibfnamefont {X.-J.}\ \bibnamefont {Xu}},\ }\bibfield  {title} {\bibinfo {title} {{$N_{\rm eff}$ constraints on light mediators coupled to neutrinos: the dilution-resistant effect}},\ }\href {https://doi.org/10.1007/JHEP10(2023)012} {\bibfield  {journal} {\bibinfo  {journal} {JHEP}\ }\textbf {\bibinfo {volume} {10}}\bibfield  {number} {\bibinfo  {number} { (2023)},\ \bibinfo {pages} {012}},\ }\Eprint {https://arxiv.org/abs/2307.13967} {arXiv:2307.13967 [hep-ph]} \BibitemShut {NoStop}%
\bibitem [{\citenamefont {Sandner}\ \emph {et~al.}(2023)\citenamefont {Sandner}, \citenamefont {Escudero},\ and\ \citenamefont {Witte}}]{Sandner:2023ptm}%
  \BibitemOpen
  \bibfield  {author} {\bibinfo {author} {\bibfnamefont {S.}~\bibnamefont {Sandner}}, \bibinfo {author} {\bibfnamefont {M.}~\bibnamefont {Escudero}},\ and\ \bibinfo {author} {\bibfnamefont {S.~J.}\ \bibnamefont {Witte}},\ }\bibfield  {title} {\bibinfo {title} {{Precision CMB constraints on eV-scale bosons coupled to neutrinos}},\ }\href {https://doi.org/10.1140/epjc/s10052-023-11864-6} {\bibfield  {journal} {\bibinfo  {journal} {Eur. Phys. J. C}\ }\textbf {\bibinfo {volume} {83}},\ \bibinfo {pages} {709} (\bibinfo {year} {2023})},\ \Eprint {https://arxiv.org/abs/2305.01692} {arXiv:2305.01692 [hep-ph]} \BibitemShut {NoStop}%
\bibitem [{\citenamefont {Venzor}\ \emph {et~al.}(2022)\citenamefont {Venzor}, \citenamefont {Garc{\'\i}a-Arroyo}, \citenamefont {P{\'e}rez-Lorenzana},\ and\ \citenamefont {De-Santiago}}]{Venzor:2022hql}%
  \BibitemOpen
  \bibfield  {author} {\bibinfo {author} {\bibfnamefont {J.}~\bibnamefont {Venzor}}, \bibinfo {author} {\bibfnamefont {G.}~\bibnamefont {Garc{\'\i}a-Arroyo}}, \bibinfo {author} {\bibfnamefont {A.}~\bibnamefont {P{\'e}rez-Lorenzana}},\ and\ \bibinfo {author} {\bibfnamefont {J.}~\bibnamefont {De-Santiago}},\ }\bibfield  {title} {\bibinfo {title} {{Massive neutrino self-interactions with a light mediator in cosmology}},\ }\href {https://doi.org/10.1103/PhysRevD.105.123539} {\bibfield  {journal} {\bibinfo  {journal} {Phys. Rev. D}\ }\textbf {\bibinfo {volume} {105}},\ \bibinfo {pages} {123539} (\bibinfo {year} {2022})},\ \Eprint {https://arxiv.org/abs/2202.09310} {arXiv:2202.09310 [astro-ph.CO]} \BibitemShut {NoStop}%
\bibitem [{\citenamefont {Forastieri}\ \emph {et~al.}(2019)\citenamefont {Forastieri}, \citenamefont {Lattanzi},\ and\ \citenamefont {Natoli}}]{Forastieri:2019cuf}%
  \BibitemOpen
  \bibfield  {author} {\bibinfo {author} {\bibfnamefont {F.}~\bibnamefont {Forastieri}}, \bibinfo {author} {\bibfnamefont {M.}~\bibnamefont {Lattanzi}},\ and\ \bibinfo {author} {\bibfnamefont {P.}~\bibnamefont {Natoli}},\ }\bibfield  {title} {\bibinfo {title} {{Cosmological constraints on neutrino self-interactions with a light mediator}},\ }\href {https://doi.org/10.1103/PhysRevD.100.103526} {\bibfield  {journal} {\bibinfo  {journal} {Phys. Rev. D}\ }\textbf {\bibinfo {volume} {100}},\ \bibinfo {pages} {103526} (\bibinfo {year} {2019})},\ \Eprint {https://arxiv.org/abs/1904.07810} {arXiv:1904.07810 [astro-ph.CO]} \BibitemShut {NoStop}%
\bibitem [{\citenamefont {Archidiacono}\ and\ \citenamefont {Hannestad}(2014)}]{Archidiacono:2013dua}%
  \BibitemOpen
  \bibfield  {author} {\bibinfo {author} {\bibfnamefont {M.}~\bibnamefont {Archidiacono}}\ and\ \bibinfo {author} {\bibfnamefont {S.}~\bibnamefont {Hannestad}},\ }\bibfield  {title} {\bibinfo {title} {{Updated constraints on non-standard neutrino interactions from Planck}},\ }\href {https://doi.org/10.1088/1475-7516/2014/07/046} {\bibfield  {journal} {\bibinfo  {journal} {JCAP}\ }\textbf {\bibinfo {volume} {07}}\bibfield  {number} {\bibinfo  {number} { (2014)},\ \bibinfo {pages} {046}},\ }\Eprint {https://arxiv.org/abs/1311.3873} {arXiv:1311.3873 [astro-ph.CO]} \BibitemShut {NoStop}%
\bibitem [{\citenamefont {Luo}\ \emph {et~al.}(2021)\citenamefont {Luo}, \citenamefont {Rodejohann},\ and\ \citenamefont {Xu}}]{Luo:2020fdt}%
  \BibitemOpen
  \bibfield  {author} {\bibinfo {author} {\bibfnamefont {X.}~\bibnamefont {Luo}}, \bibinfo {author} {\bibfnamefont {W.}~\bibnamefont {Rodejohann}},\ and\ \bibinfo {author} {\bibfnamefont {X.-J.}\ \bibnamefont {Xu}},\ }\bibfield  {title} {\bibinfo {title} {{Dirac neutrinos and $N_{\rm eff}$. Part II. The freeze-in case}},\ }\href {https://doi.org/10.1088/1475-7516/2021/03/082} {\bibfield  {journal} {\bibinfo  {journal} {JCAP}\ }\textbf {\bibinfo {volume} {03}}\bibfield  {number} {\bibinfo  {number} { (2021)},\ \bibinfo {pages} {082}},\ }\Eprint {https://arxiv.org/abs/2011.13059} {arXiv:2011.13059 [hep-ph]} \BibitemShut {NoStop}%
\bibitem [{\citenamefont {Kaplan}\ \emph {et~al.}(2025)\citenamefont {Kaplan}, \citenamefont {Luo},\ and\ \citenamefont {Rajendran}}]{Kaplan:2024ydw}%
  \BibitemOpen
  \bibfield  {author} {\bibinfo {author} {\bibfnamefont {D.~E.}\ \bibnamefont {Kaplan}}, \bibinfo {author} {\bibfnamefont {X.}~\bibnamefont {Luo}},\ and\ \bibinfo {author} {\bibfnamefont {S.}~\bibnamefont {Rajendran}},\ }\bibfield  {title} {\bibinfo {title} {{Probing long-range forces between neutrinos with cosmic structures}},\ }\href {https://doi.org/10.1103/PhysRevD.111.055019} {\bibfield  {journal} {\bibinfo  {journal} {Phys. Rev. D}\ }\textbf {\bibinfo {volume} {111}},\ \bibinfo {pages} {055019} (\bibinfo {year} {2025})},\ \Eprint {https://arxiv.org/abs/2412.20766} {arXiv:2412.20766 [hep-ph]} \BibitemShut {NoStop}%
\bibitem [{\citenamefont {Barenboim}\ \emph {et~al.}(2021)\citenamefont {Barenboim}, \citenamefont {Chen}, \citenamefont {Hannestad}, \citenamefont {Oldengott}, \citenamefont {Tram},\ and\ \citenamefont {Wong}}]{Barenboim:2020vrr}%
  \BibitemOpen
  \bibfield  {author} {\bibinfo {author} {\bibfnamefont {G.}~\bibnamefont {Barenboim}}, \bibinfo {author} {\bibfnamefont {J.~Z.}\ \bibnamefont {Chen}}, \bibinfo {author} {\bibfnamefont {S.}~\bibnamefont {Hannestad}}, \bibinfo {author} {\bibfnamefont {I.~M.}\ \bibnamefont {Oldengott}}, \bibinfo {author} {\bibfnamefont {T.}~\bibnamefont {Tram}},\ and\ \bibinfo {author} {\bibfnamefont {Y.~Y.~Y.}\ \bibnamefont {Wong}},\ }\bibfield  {title} {\bibinfo {title} {{Invisible neutrino decay in precision cosmology}},\ }\href {https://doi.org/10.1088/1475-7516/2021/03/087} {\bibfield  {journal} {\bibinfo  {journal} {JCAP}\ }\textbf {\bibinfo {volume} {03}}\bibfield  {number} {\bibinfo  {number} { (2021)},\ \bibinfo {pages} {087}},\ }\Eprint {https://arxiv.org/abs/2011.01502} {arXiv:2011.01502 [astro-ph.CO]} \BibitemShut {NoStop}%
\bibitem [{\citenamefont {Huang}\ \emph {et~al.}(2018)\citenamefont {Huang}, \citenamefont {Ohlsson},\ and\ \citenamefont {Zhou}}]{Huang:2017egl}%
  \BibitemOpen
  \bibfield  {author} {\bibinfo {author} {\bibfnamefont {G.-y.}\ \bibnamefont {Huang}}, \bibinfo {author} {\bibfnamefont {T.}~\bibnamefont {Ohlsson}},\ and\ \bibinfo {author} {\bibfnamefont {S.}~\bibnamefont {Zhou}},\ }\bibfield  {title} {\bibinfo {title} {{Observational constraints on secret neutrino interactions from big bang nucleosynthesis}},\ }\href {https://doi.org/10.1103/PhysRevD.97.075009} {\bibfield  {journal} {\bibinfo  {journal} {Phys. Rev. D}\ }\textbf {\bibinfo {volume} {97}},\ \bibinfo {pages} {075009} (\bibinfo {year} {2018})},\ \Eprint {https://arxiv.org/abs/1712.04792} {arXiv:1712.04792 [hep-ph]} \BibitemShut {NoStop}%
\bibitem [{\citenamefont {Kelly}\ \emph {et~al.}(2020)\citenamefont {Kelly}, \citenamefont {Sen}, \citenamefont {Tangarife},\ and\ \citenamefont {Zhang}}]{Kelly:2020pcy}%
  \BibitemOpen
  \bibfield  {author} {\bibinfo {author} {\bibfnamefont {K.~J.}\ \bibnamefont {Kelly}}, \bibinfo {author} {\bibfnamefont {M.}~\bibnamefont {Sen}}, \bibinfo {author} {\bibfnamefont {W.}~\bibnamefont {Tangarife}},\ and\ \bibinfo {author} {\bibfnamefont {Y.}~\bibnamefont {Zhang}},\ }\bibfield  {title} {\bibinfo {title} {{Origin of sterile neutrino dark matter via secret neutrino interactions with vector bosons}},\ }\href {https://doi.org/10.1103/PhysRevD.101.115031} {\bibfield  {journal} {\bibinfo  {journal} {Phys. Rev. D}\ }\textbf {\bibinfo {volume} {101}},\ \bibinfo {pages} {115031} (\bibinfo {year} {2020})},\ \Eprint {https://arxiv.org/abs/2005.03681} {arXiv:2005.03681 [hep-ph]} \BibitemShut {NoStop}%
\bibitem [{\citenamefont {Bakhti}\ and\ \citenamefont {Farzan}(2017)}]{Bakhti:2017jhm}%
  \BibitemOpen
  \bibfield  {author} {\bibinfo {author} {\bibfnamefont {P.}~\bibnamefont {Bakhti}}\ and\ \bibinfo {author} {\bibfnamefont {Y.}~\bibnamefont {Farzan}},\ }\bibfield  {title} {\bibinfo {title} {{Constraining secret gauge interactions of neutrinos by meson decays}},\ }\href {https://doi.org/10.1103/PhysRevD.95.095008} {\bibfield  {journal} {\bibinfo  {journal} {Phys. Rev. D}\ }\textbf {\bibinfo {volume} {95}},\ \bibinfo {pages} {095008} (\bibinfo {year} {2017})},\ \Eprint {https://arxiv.org/abs/1702.04187} {arXiv:1702.04187 [hep-ph]} \BibitemShut {NoStop}%
\bibitem [{\citenamefont {Mass{\'o}}\ and\ \citenamefont {Toldr{\`a}}(1994)}]{Masso:1994ww}%
  \BibitemOpen
  \bibfield  {author} {\bibinfo {author} {\bibfnamefont {E.}~\bibnamefont {Mass{\'o}}}\ and\ \bibinfo {author} {\bibfnamefont {R.}~\bibnamefont {Toldr{\`a}}},\ }\bibfield  {title} {\bibinfo {title} {{Large constraints on neutrino-neutrino interactions from primordial nucleosynthesis}},\ }\href {https://doi.org/10.1016/0370-2693(94)91018-9} {\bibfield  {journal} {\bibinfo  {journal} {Phys. Lett. B}\ }\textbf {\bibinfo {volume} {333}},\ \bibinfo {pages} {132} (\bibinfo {year} {1994})},\ \Eprint {https://arxiv.org/abs/hep-ph/9404339} {arXiv:hep-ph/9404339} \BibitemShut {NoStop}%
\bibitem [{\citenamefont {Babu}\ \emph {et~al.}(2020)\citenamefont {Babu}, \citenamefont {Chauhan},\ and\ \citenamefont {Bhupal~Dev}}]{Babu:2019iml}%
  \BibitemOpen
  \bibfield  {author} {\bibinfo {author} {\bibfnamefont {K.~S.}\ \bibnamefont {Babu}}, \bibinfo {author} {\bibfnamefont {G.}~\bibnamefont {Chauhan}},\ and\ \bibinfo {author} {\bibfnamefont {P.~S.}\ \bibnamefont {Bhupal~Dev}},\ }\bibfield  {title} {\bibinfo {title} {{Neutrino nonstandard interactions via light scalars in the Earth, Sun, supernovae, and the early Universe}},\ }\href {https://doi.org/10.1103/PhysRevD.101.095029} {\bibfield  {journal} {\bibinfo  {journal} {Phys. Rev. D}\ }\textbf {\bibinfo {volume} {101}},\ \bibinfo {pages} {095029} (\bibinfo {year} {2020})},\ \Eprint {https://arxiv.org/abs/1912.13488} {arXiv:1912.13488 [hep-ph]} \BibitemShut {NoStop}%
\bibitem [{\citenamefont {Dror}\ \emph {et~al.}(2017)\citenamefont {Dror}, \citenamefont {Lasenby},\ and\ \citenamefont {Pospelov}}]{Dror:2017nsg}%
  \BibitemOpen
  \bibfield  {author} {\bibinfo {author} {\bibfnamefont {J.~A.}\ \bibnamefont {Dror}}, \bibinfo {author} {\bibfnamefont {R.}~\bibnamefont {Lasenby}},\ and\ \bibinfo {author} {\bibfnamefont {M.}~\bibnamefont {Pospelov}},\ }\bibfield  {title} {\bibinfo {title} {{Dark forces coupled to nonconserved currents}},\ }\href {https://doi.org/10.1103/PhysRevD.96.075036} {\bibfield  {journal} {\bibinfo  {journal} {Phys. Rev. D}\ }\textbf {\bibinfo {volume} {96}},\ \bibinfo {pages} {075036} (\bibinfo {year} {2017})},\ \Eprint {https://arxiv.org/abs/1707.01503} {arXiv:1707.01503 [hep-ph]} \BibitemShut {NoStop}%
\bibitem [{\citenamefont {Foroughi-Abari}\ \emph {et~al.}(2026)\citenamefont {Foroughi-Abari}, \citenamefont {Kelly},\ and\ \citenamefont {Zhang}}]{Foroughi-Abari:2025mhj}%
  \BibitemOpen
  \bibfield  {author} {\bibinfo {author} {\bibfnamefont {S.}~\bibnamefont {Foroughi-Abari}}, \bibinfo {author} {\bibfnamefont {K.~J.}\ \bibnamefont {Kelly}},\ and\ \bibinfo {author} {\bibfnamefont {Y.}~\bibnamefont {Zhang}},\ }\bibfield  {title} {\bibinfo {title} {{Radiative correction from secret neutrino interactions and implications for neutrino-scattering experiments}},\ }\href {https://doi.org/10.1103/9lrf-pw2b} {\bibfield  {journal} {\bibinfo  {journal} {Phys. Rev. D}\ }\textbf {\bibinfo {volume} {113}},\ \bibinfo {pages} {075030} (\bibinfo {year} {2026})},\ \Eprint {https://arxiv.org/abs/2510.15023} {arXiv:2510.15023 [hep-ph]} \BibitemShut {NoStop}%
\bibitem [{\citenamefont {Luo}\ \emph {et~al.}(2020)\citenamefont {Luo}, \citenamefont {Rodejohann},\ and\ \citenamefont {Xu}}]{Luo:2020sho}%
  \BibitemOpen
  \bibfield  {author} {\bibinfo {author} {\bibfnamefont {X.}~\bibnamefont {Luo}}, \bibinfo {author} {\bibfnamefont {W.}~\bibnamefont {Rodejohann}},\ and\ \bibinfo {author} {\bibfnamefont {X.-J.}\ \bibnamefont {Xu}},\ }\bibfield  {title} {\bibinfo {title} {{Dirac neutrinos and $N_{\rm eff}$}},\ }\href {https://doi.org/10.1088/1475-7516/2020/06/058} {\bibfield  {journal} {\bibinfo  {journal} {JCAP}\ }\textbf {\bibinfo {volume} {06}}\bibfield  {number} {\bibinfo  {number} { (2020)},\ \bibinfo {pages} {058}},\ }\Eprint {https://arxiv.org/abs/2005.01629} {arXiv:2005.01629 [hep-ph]} \BibitemShut {NoStop}%
\bibitem [{\citenamefont {Noriega}\ \emph {et~al.}(2025)\citenamefont {Noriega}, \citenamefont {De-Santiago}, \citenamefont {Garc{\'\i}a-Arroyo}, \citenamefont {Venzor},\ and\ \citenamefont {P{\'e}rez-Lorenzana}}]{Noriega:2025ulc}%
  \BibitemOpen
  \bibfield  {author} {\bibinfo {author} {\bibfnamefont {H.~E.}\ \bibnamefont {Noriega}}, \bibinfo {author} {\bibfnamefont {J.}~\bibnamefont {De-Santiago}}, \bibinfo {author} {\bibfnamefont {G.}~\bibnamefont {Garc{\'\i}a-Arroyo}}, \bibinfo {author} {\bibfnamefont {J.}~\bibnamefont {Venzor}},\ and\ \bibinfo {author} {\bibfnamefont {A.}~\bibnamefont {P{\'e}rez-Lorenzana}},\ }\bibfield  {title} {\bibinfo {title} {{Resonant neutrino self-interactions: insights from the full shape galaxy power spectrum}},\ }\href {https://doi.org/10.1103/b9x4-hnqn} {\bibfield  {journal} {\bibinfo  {journal} {Phys. Rev. D}\ }\textbf {\bibinfo {volume} {112}},\ \bibinfo {pages} {063509} (\bibinfo {year} {2025})},\ \Eprint {https://arxiv.org/abs/2506.07994} {arXiv:2506.07994 [astro-ph.CO]} \BibitemShut {NoStop}%
\end{thebibliography}
